\documentclass[11pt]{article}
 
\usepackage[
  top=1in,
  bottom=1in,
  left=1in,
  right=1in
]{geometry}

\usepackage[T1]{fontenc}
\usepackage{lmodern}
\usepackage{amsmath,amssymb,amsfonts,amsthm,mathtools}
\usepackage{bbm,mathrsfs,bm}
\usepackage{comment,graphicx,booktabs,array}
\usepackage{microtype,enumitem}
\usepackage[numbers]{natbib}
\usepackage{algorithm}
\usepackage{algpseudocode}
\usepackage[dvipsnames]{xcolor}
\usepackage[
    linktoc=page,
    colorlinks=true,
    linkcolor=blue,
    citecolor=red,
    urlcolor=blue
]{hyperref}

\allowdisplaybreaks[2]
\setlist{topsep=4pt,itemsep=3pt,leftmargin=*}
\numberwithin{equation}{section}

\theoremstyle{plain}
\newtheorem{theorem}{Theorem}[section]
\newtheorem*{informaltheorem}{Theorem}

\newtheorem{lemma}[theorem]{Lemma}

\theoremstyle{definition}

\newtheorem{assumption}[theorem]{Assumption}
\theoremstyle{remark}
\newtheorem{remark}[theorem]{Remark}

\newcommand{\R}{\mathbb R}
\newcommand{\E}{\mathbb E}
\newcommand{\rank}{\mathrm{rank}}
\newcommand{\PP}{\mathbb P}
\newcommand{\cA}{\mathcal A}
\newcommand{\cS}{\mathcal S}
\newcommand{\cX}{\mathcal X}
\newcommand{\cT}{\mathcal T}

\newcommand{\one}{\mathbf 1}
\newcommand{\tr}{\operatorname{tr}}
\newcommand{\diag}{\operatorname{diag}}
\newcommand{\dvec}{\operatorname{diagvec}}
\newcommand{\op}{\mathrm{op}}
\newcommand{\Fr}{\mathrm F}
\newcommand{\Ps}{\mathcal P_{\cS}}
\newcommand{\Psg}{\mathcal P_{\cS}^{\bG}}
\newcommand{\gbar}{\bar{\bg}_{\cA}}
\newcommand{\taustar}{\tau_\star}

\DeclareMathOperator*{\argmin}{arg\,min}

\newcommand{\calS}{\mathcal{S}}

\newcommand{\ba}{\mathbf{a}}
\newcommand{\bA}{\mathbf{A}}

\newcommand{\bB}{\mathbf{B}}

\newcommand{\bC}{\mathbf{C}}

\newcommand{\bD}{\mathbf{D}}
\newcommand{\be}{\mathbf{e}}

\newcommand{\bg}{\mathbf{g}}
\newcommand{\bG}{\mathbf{G}}
\newcommand{\bh}{\mathbf{h}}
\newcommand{\bH}{\mathbf{H}}

\newcommand{\bI}{\mathbf{I}}

\newcommand{\bJ}{\mathbf{J}}

\newcommand{\bK}{\mathbf{K}}

\newcommand{\bM}{\mathbf{M}}

\newcommand{\bN}{\mathbf{N}}

\newcommand{\bO}{\mathbf{O}}

\newcommand{\bP}{\mathbf{P}}

\newcommand{\bQ}{\mathbf{Q}}

\newcommand{\bs}{\mathbf{s}}

\newcommand{\bt}{\mathbf{t}}
\newcommand{\bT}{\mathbf{T}}
\newcommand{\bu}{\mathbf{u}}

\newcommand{\bv}{\mathbf{v}}
\newcommand{\bV}{\mathbf{V}}
\newcommand{\bw}{\mathbf{w}}

\newcommand{\bx}{\mathbf{x}}

\newcommand{\by}{\mathbf{y}}

\newcommand{\bz}{\mathbf{z}}
\newcommand{\bZ}{\mathbf{Z}}

\title{Minimax Optimal Coherent Imaging via Preconditioned \\ Gradient Descent}

\author{%
  Junren Chen\thanks{Department of Statistics, Columbia University.}%
  \qquad\quad 
  Hanyu Yang\thanks{Department of Statistics and Data Science,
    School of Management, Fudan University.}%
  \qquad\quad 
  Songbin Liu\thanks{Department of Electrical Engineering,
    Columbia University.}%
  \\[0.6em]
  Shirin Jalali\thanks{Department of Electrical and Computer Engineering,
    Rutgers University.}%
  \qquad\quad 
  Arian Maleki\textsuperscript{\textasteriskcentered,\textdaggerdbl}%
}

\date{December 9, 2026}

\begin{document}
\maketitle

\begin{abstract}
We study the signal estimation problem in  coherent imaging models with speckle noise and (possibly) multiple looks, where the signal is allowed to live in low-dimensional set. While it was recently shown \cite{xing} that the constrained maximum likelihood estimator is minimax optimal  in general, its nonconvexity leaves open the question of whether the statistical limits can be attained by some practical computational procedure. 
In this paper, we propose preconditioned (projected) gradient descent algorithms with computationally cheap preconditioners. Under \emph{tall} Gaussian sensing matrices with aspect ratios exceeding a large enough constant, or \emph{fat} Gaussian matrices with aspect ratios below a small enough constant, our algorithms converge linearly from any initialization and attain the minimax optimal estimation error rates. In fact, our results are valid as long  as the sensing matrices satisfy some deterministic conditions, particularly a near-isometry condition for tall  matrices and two uniform concentration bounds for fat matrices. Numerical results are provided to validate our theoretical findings and show some interesting empirical observations, such as (i) a much faster convergence enabled by the proposed preconditioners and (ii) similar estimation performance under  structured sensing matrices (which are not covered by our theory). 
\end{abstract}

\section{Introduction}
Coherent illumination is used in imaging modalities such as digital holography and  synthetic aperture imaging \cite{javidi2021roadmap,holloway2017savi}. A central challenge in these systems is speckle, which arises from interference among waves scattered by variations in an object's surface and produces granular fluctuations that obscure the underlying image. Unlike additive noise, speckle is in general signal-dependent and should be separately accounted for in a model, which has motivated some statistical models and likelihood estimation methods \cite{pellizzari2017optically}. To mitigate the effects of speckle noise, coherent imaging systems often acquire multiple measurements, referred to as looks, by varying the illumination conditions, for instance, by changing the frequency or position of the illumination source (e.g., \cite{chen2026multilook}).

In this paper, we study the following multilook coherent imaging model: 
\begin{equation}\label{eq:model}
 \by_\ell=\bA_\ell\diag(\bx^\star)\bw_\ell+\bz_\ell,
 \qquad \ell \in [L]:= \{1,2,\cdots,L\}.
\end{equation}
where $\bA_\ell\in \mathbb{R}^{m\times n}$ are the sensing matrices, $\bx^\star\in \mathbb{R}^n$ is the desired signal with positive entries bounded away from $0$ and $\infty$,   $\bw_\ell\stackrel{\rm iid}{\sim} N(0,\bI_n)$ and $\bz_\ell\stackrel{\rm iid}{\sim} N(0,\sigma_z^2\bI_m)$ capture the speckle noise and additive noise, respectively. In a spirit similar to compressed sensing \cite{Foucart2013AMI} and high-dimensional statistics \cite{wainwright2019high}, we shall assume $\bx\in\cX$ where $\cX$ captures the potential low-dimensional structure of $\bx$. Our goal is to recover $\bx^\star$ from $(\bA_\ell,\by_\ell)_{\ell=1}^L$.

Theoretical analysis of (\ref{eq:model}) with Gaussian matrices has received much attention in the past few years. Zhou, Jalali and Maleki \cite{zhou2022compressed}  showed that accurate recovery can be achieved by constrained maximum likelihood estimation (MLE), but their result is restricted to single look (i.e., $L=1$) and the error rate is suboptimal. More recently, the authors of \cite{chen2026multilook} (built upon the conference version of their paper \cite{chen2024bagged}) studied (\ref{eq:model}) with $L>1$ looks using a shared \emph{fat} Gaussian matrix (i.e., $m\le n$) and without additive noise, showing that constrained MLE achieves, with high probability (w.h.p.),\footnote{We follow the standard convention to use $\lesssim,\,\gtrsim$ to hide universal leading constants.} 
\begin{align}
    \frac{\|\hat{\bx}_{\rm MLE}-\bx^\star\|_2^2}{n}\lesssim \frac{nk\log n}{m^2L}+\frac{\sqrt{k\log n}}{m}.\label{chenanalyze}
\end{align}
Here and hereafter, $k$ captures the ``effective dimension'' of $\cX$ and may be defined in  slightly different ways in these papers. The authors of  \cite{chen2026multilook} also proposed to use projected gradient descent in practice, and the subsequent work \cite{chen2026monte} further proposed  matrix-free Monte Carlo approach to reduce the computational cost. We note in passing that nonparametric regression under speckle noise has  also been analyzed \cite{malekian2025speckle,jana2026minimax}.

The work closest to the present paper is \cite{xing} which extends (\ref{chenanalyze}) in several ways. Specifically, the authors of   \cite{xing} studied (\ref{eq:model}) with $(\bA_\ell)_{\ell=1}^L$ being the same   Gaussian matrix, referred to as {\it fixed-Gaussian-matrix model} henceforth, and showed \cite[Theorem 2.14]{xing} that the constrained MLE achieves 
\begin{align}
    \label{shared-rate}
     \mathbb{E}\bigg[\frac{\|\hat{\bx}_{\rm MLE}-\bx^\star\|_2^2}{n}\bigg]\lesssim \frac{(m+n+\sigma_z^2)^2k\log n}{m^2nL} + \frac{k\log m\log n}{m^2},
\end{align}
which (essentially) recovers (\ref{chenanalyze}) under $\sigma_z=0$ and $m\le n$. Moreover, \cite[Theorem 2.7]{xing} also analyzed constrained MLE in (\ref{eq:model}) with $(\bA_\ell)_{\ell=1}^L$ being independent   Gaussian matrices, referred to as {\it independent-Gaussian-matrix model} hereafter, and established 
\begin{align}
    \label{fixed-rate}
     \mathbb{E}\bigg[\frac{\|\hat{\bx}_{\rm MLE}-\bx^\star\|_2^2}{n}\bigg]\lesssim \frac{(m+n+\sigma_z^2)^2k\log n}{m^2nL}. 
\end{align}
Conversely, \cite{xing} also established minimax lower bounds $\Omega\big(\frac{(m+n+\sigma_z^2)^2k\log n}{m^2nL}\big)$ for both models, indicating that (\ref{shared-rate}) and (\ref{fixed-rate}) are in general sharp. Finally, \cite{liu2026fundamental} extended some of these results to a more challenging coherent model with phase turbulence.

However, the above-reviewed recovery guarantees are for constrained MLE, which  is in general highly nonconvex and computationally intractable in our coherent imaging model. A natural question is that whether one can use a computationally efficient procedure to attain the fundamental  limits of coherent imaging systems. To simultaneously minimize negative log-likelihood loss and leverage the signal prior $\bx\in\cX$, it is natural to consider projected gradient descent (PGD) as in \cite{chen2026multilook}. The main question we ask in this paper is the following: 
\[\boxed{\textit{Do PGD-type algorithms provably attain statistical limits for the coherent imaging model (\ref{eq:model})?}}\]
A theoretical analysis of these algorithms is practically relevant since approximate projections onto the signal prior set $\cX$ are typically available  in imaging applications \cite{chen2024bagged,chen2026multilook, beygi2019efficient, bakhshizadeh2020using}.

Our main contribution is to provide the first affirmative answer to the above question. Instead of analyzing the vanilla PGD, we propose new PGD algorithms with suitable \emph{preconditioners}, simply referred to as preconditioned gradient descent (preconditioned GD) henceforth, under  tall sensing matrices ($m\ge n$) and a fat sensing matrices ($m\le n$). Below, we informally summarize some of our key theoretical results

\begin{informaltheorem}[(Informal) outcome of Theorem \ref{thm:tall}] 
In both the fixed-Gaussian-matrix model and independent-Gaussian-matrix model, if $m\gtrsim n$, then w.h.p., our preconditioned GD algorithm (Algorithm \ref{alg:tall}) with arbitrary initialization yields $\{\bx^t\}_{t\ge 0}$ satisfying 
\[\frac{\|\bx^t-\bx^\star\|_2^2}{n}\lesssim 4^{-t} + \frac{(m+\sigma_z^2)^2k\log n}{m^2nL},\qquad \forall t\ge 0.\]
\end{informaltheorem}

\begin{informaltheorem}[(Informal) outcome of Theorems \ref{thm:fat}--\ref{thm:fat-gaussian}] In both the fixed-Gaussian-matrix model and independent-Gaussian-matrix model, if $k\log n \lesssim m\lesssim n$, then w.h.p., our preconditioned GD algorithm (Algorithm \ref{alg:fat}) with arbitrary initialization yields $\{\bx^t\}_{t\ge 0}$ satisfying 
\[\frac{\|\bx^t-\bx^\star\|_2^2}{n}\lesssim 4^{-t} + \frac{(n+\sigma_z^2)^2k\log n}{m^2nL},\qquad \forall t\ge 0.\]
\end{informaltheorem}

Notably, our proposed preconditioned GD algorithms enjoy global linear convergence and achieve the minimax optimal rate. See further discussions in Remarks \ref{rem:global} and \ref{rem:optimal}.

While such ``algorithmic'' upper bounds are our major contributions, we note that our results have some  other implications that are of independent interest. First, our results for the fixed-Gaussian-matrix model improve on \cite{chen2026multilook} and \cite{xing} by removing the $L$-independent terms in (\ref{chenanalyze}) and (\ref{shared-rate}). This answers a question in \cite{xing} and suggests that such $L$-independent term is simply proof artifact in previous MLE analysis; see Remark \ref{rem:improved}. Moreover, while prior results of \cite{zhou2022compressed,chen2026multilook,xing} are for Gaussian matrices only, our results are indeed valid for any sensing ensemble $(\bA_\ell)_{\ell=1}^L$ obeying some deterministic conditions; see Assumption \ref{assump:tall} for the tall regime and Assumptions \ref{assump:fat1}, \ref{assump:fat} for the fat regime. These conditions are interpretable and satisfied by Gaussian matrices, therefore enabling a simultaneous analysis of both the fixed-matrix and independent-matrix models. It is also evident that the tall-regime condition goes far beyond Gaussian matrix; see Remark \ref{rem:matrixAgram}.

Technically, our approach to establishing the convergence behavior and statistical guarantee of preconditioned GD is based on a type of {\it restricted approximate invertibility condition} (RAIC). For GD-type algorithms with target signal $\bu^\star$, the RAIC
 requires that the  update at the iterate $\bu^t$ well approximates the ideal descent step $\bu^t-\bu^\star$ in some restricted directions. RAIC was introduced in \cite{friedlander2021nbiht,matsumoto2024binary,chen2026optimal,chen2024one,matsumoto2025learning,chen2026finite} to analyze  one-bit sparse recovery and logistic regression. More recently, it was shown to be effective to general nonlinear observation models \cite{chen2025unified,abdalla2026uniform,chen2026instance}. While it remains valid for the present coherent imaging model, a few nontrivial adaptations are needed; see further discussions in Remarks \ref{rem:raicdifferent1} and \ref{rem:raicdifferent2}. Interestingly, beyond the role of a proof mechanism, the core spirit of RAIC also inspires our preconditioners, as we shall discuss in Section \ref{sec:main-results}.

 The remainder of the paper is organized as follows. In Section \ref{sec:main-results}, we present our main results and put them in perespective. Section \ref{sec:overview} provide a technical overview of our theoretical analysis. Experimental results are reported in Section \ref{sec:exp} to corroborate our theoretical findings. We close the paper in Section \ref{sec:conclusion} with concluding remarks. The detailed proofs for our theorems are relegated to the appendices. 
 

\section{Main Results}\label{sec:main-results}

We start with the model with $L$ looks in total. 
 Under the sensing matrices $(\bA_\ell)_{\ell=1}^L$, speckle noise vectors $(\bw_\ell)_{\ell=1}^L $ and additive noise vectors $(\bz_\ell)_{\ell=1}^L$, our observation model is given by (\ref{eq:model}). 
All Gaussian variables in $(\bw_\ell)_{\ell=1}^L$ and $(\bz_\ell)_{\ell=1}^L$ are
mutually independent. 

\begin{assumption} \label{assump:noise}
    The speckle noise vectors and additive noise vectors are independent Gaussian vectors:
    \[\bw_1,\bw_2,\cdots,\bw_L\stackrel{iid}{\sim} N(0,\bI_n),\qquad \bz_1,\bz_2,\cdots,\bz_L\stackrel{iid}{\sim} N(0,\sigma_z^2\bI_m),\]
    where $\sigma_z^2$ is known a priori. 
\end{assumption}

Our goal is to estimate the $n$-dimensional signal $\bx^\star$ from $(\bA_\ell, \by_\ell)_{\ell=1}^L$ optimally. As with most imaging problems, we assume that the entries of $\bx^\star$ are bounded away from $0$ and $\infty$. To fix ideas, we fix some $x_{\max}\ge x_{\min}>0$ throughout the paper, and assume $\bx^\star \in [x_{\min},x_{\max}]^n$. Moreover, we assume  
\(
 \bx^\star\in\cX 
\)
for some $\cX\subset[x_{\min},x_{\max}]^n$, which captures potential low-dimensional structure of $\bx^\star$.  
 For $\mathcal K\subset \mathbb{R}^n$, let $N(\mathcal K,\epsilon)$ denote the
smallest cardinality of a Euclidean $\epsilon$-net with centers belonging to
$\mathcal K$. Following 
\cite[Definition~2.1]{xing}, we shall capture the low complexity of $\cX$ (compared to $[x_{\min},x_{\max}]^n$) by covering number.

\begin{assumption}\label{assump:covering}
    Assume that 
    \(\bx\in\cX\subset [x_{\min},x_{\max}]^n\) 
    for some fixed $x_{\max}\ge x_{\min}>0$, where the compact set $\cX$ 
    satisfies 
\begin{equation}\label{eq:polynomial-complexity}
 N(\cX,\epsilon)
 \le\left(\frac{A_0n^p}{\epsilon}\right)^k,
 \quad \forall 0<\epsilon\le1,
\end{equation}
for some $k\ge 1$ and some $A_0,p\ge 1$ that are independent of $(m,n,k)$.
\end{assumption}

\begin{remark}
      As only $k$ appears in the exponent, (\ref{eq:polynomial-complexity}) roughly means that the ``effective dimension'' of $\cX$ is about $k$, which can be much smaller than the ambient dimension $n$. Note that this is known as covering dimension in the related area of compressed sensing (e.g., \cite{dirksen2016dimensionality,chen2023uniform}). 
\end{remark}

Since we will be mainly working with the squared-amplitude coordinates, we define  
\begin{equation}
 \bs^\star=(\bx^\star)^{\odot2},\quad
 \cS=\{\bx^{\odot2}:\bx\in\cX\}\subset[x_{\min}^2,x_{\max}^2]^n
\end{equation} 
where $\cdot^{\odot 2}$ takes element-wise square on vectors and matrices. 
Note that (\ref{eq:polynomial-complexity}) gives\,\footnote{To see this, note that 
\(
 \|\bx^{\odot2}-\by^{\odot2}\|_2
 \le2x_{\max}\|\bx-\by\|_2\) holds for any $\bx,\by\in[x_{\min},x_{\max}]^n$. Squaring the centers of an internal net of $\cX$ at radius
$\frac{\delta}{4\max\{1,x_{\max}\}}$ therefore gives an internal
$\delta$-net of $\cS$.} 
\begin{equation}\label{eq:s-entropy}
 N(\cS,\delta)\le\left(\frac{B_0n^p}{\delta}\right)^k,
 \qquad 0<\delta\le1,\qquad B_0=4A_0\max\{1,x_{\max}\};
\end{equation}

For $\bh\in\R^n$, we use the following notation, with square
brackets denoting evaluation of matrix-valued functions:\,\footnote{We write $\bM[\bs]$ (instead of $\bM(\bs)$) for the value of a matrix-valued function $\bM$ at $\bs$, using square brackets to distinguish function evaluation from matrix--vector multiplication.}
\begin{align}
 \bD_{\bh}&=\diag(\bh),\qquad
 \bB_\ell[\bh]=\bA_\ell\bD_{\bh}\bA_\ell^\top, \nonumber\\
 \boldsymbol{\Sigma}_\ell[\bs]
 &=\sigma_z^2\bI_m+\bB_\ell[\bs],\qquad
 \bP_\ell[\bs]=\boldsymbol{\Sigma}_\ell[\bs]^{-1}.
 \label{eq:covariance}
\end{align}
Conditionally on $\cA=(\bA_1,\ldots,\bA_L)$, in light of $\E(\by_\ell\by_\ell^\top) = \sigma_z^2\bI_ m + \bA_\ell \bD_{\bs^\star}\bA_\ell^\top$, we have that 
$\by_\ell$'s are independent Gaussian variables satisfying 
\begin{align}
    \label{yelldis}
    \by_\ell\sim N(0,\boldsymbol{\Sigma}_{\ell,\star}),\qquad\textrm{where}~\boldsymbol{\Sigma}_{\ell,\star}=\boldsymbol{\Sigma}_\ell[\bs^\star].
\end{align}
We minimize the negative
log-likelihood (up to a leading constant):
\begin{equation}\label{eq:likelihood}
 F(\bs)=\frac1L\sum_{\ell=1}^L
 \left\{\log\det\boldsymbol{\Sigma}_\ell[\bs]+\by_\ell^\top \bP_\ell[\bs]\by_\ell\right\}.
\end{equation}

For a fixed candidate $\bs$, we let the population gradient (conditioning on $(\bA_\ell)_{\ell=1}^L$) be $\gbar(\bs)=\E[\nabla F(\bs)]$, and direct calculation gives the
exact identity 
\begin{equation}\label{eq:mean-identity}
 \gbar(\bs)=\bM_{\cA}[\bs](\bs-\bs^\star),\qquad
 \bM_{\cA}[\bs]=\frac1L\sum_{\ell=1}^L
       \bigl(\bA_\ell^\top \bP_\ell[\bs]\bA_\ell\bigr)^{\odot2}.
\end{equation}
This formula, proved in Lemma \ref{lem:generalformulas1}, is the major inspiration for our study of preconditioned gradient descent algorithms. As for projected gradient descent with vanilla gradient, we are still able to establish some convergence results, but these results will exhibit some undesired limitations compared to the present paper. We plan to discuss this matter in a separate paper.

For $\boldsymbol{\Omega}\succ0$, we define
\begin{equation}\label{eq:metric-projection}
 \|\bh\|_{\boldsymbol{\Omega}}=(\bh^\top\boldsymbol{\Omega} \bh)^{1/2},\qquad
 \mathcal P_{\cS}^{\boldsymbol{\Omega}}(\bz)=\argmin_{\bs\in\cS}\|\bs-\bz\|_{\boldsymbol{\Omega}}^2.
\end{equation}
We simply write $\Ps$ for $\boldsymbol{\Omega}=\bI_n$, which denotes the  standard Euclidean projection.  



\subsection{Tall Regime}
We start with tall sensing matrices with more rows than columns (i.e., $m\ge n$). Our result in this tall regime requires that $(\bA_\ell)_{\ell=1}^L$ are near isometry over $\mathbb{R}^n$.   

\begin{assumption}[Near isometry]\label{assump:tall}
    The sensing matrices satisfy\,\footnote{Note that the coefficient $\frac{1}{64}$ is not optimized and in general can be replaced by any small enough constant. This is also the case for the explicit constants in Assumptions \ref{assump:fat1} and \ref{assump:fat}.}
    \[\bigg\|\frac{\bA_\ell^\top \bA_\ell}{m}-\bI_n\bigg\|_{\op}\le\frac{1}{64},\qquad \forall \ell\in[L].\]
\end{assumption}
\begin{remark} \label{rem:matrixAgram}
    For $\bA_\ell$ with i.i.d. sub-Gaussian entries with zero-mean and unit variance, one can show that (\ref{assump:tall}) holds with high probability in both the independent-matrix and fixed-matrix models under $m\ge Cn$ for some universal constant $C$.\,\footnote{For instance, an elementary approach is via Bernstein's inequality and covering argument \cite[Sections 2, 4]{vershynin2018high}.} In particular, Gaussian matrices and Rademacher matrices satisfy  Assumption \ref{assump:tall} with high probability. Moreover, if $\bA_\ell = \sqrt{m}\bO$ for some $m\times n$  matrix $\bO$ with orthonomal columns, then   
  $\frac{\bA_\ell^\top\bA_\ell}{m} =\bO^\top \bO = \bI_n$ and Assumption \ref{assump:tall} is satisfied. Specifically, the SORS-type matrices in Section~\ref{sec:exp} also satisfy  Assumption \ref{assump:tall}.
\end{remark}

We now construct the preconditioner for our projected gradient descent algorithm. Conditioning on $(\bA_{\ell})_{\ell=1}^L$,
recall that \eqref{eq:mean-identity} shows that the population gradient $\mathbb{E}[\nabla F(\bs)\mid (\bA_{\ell})_{\ell=1}^L]$ takes the form of $\bM_{\cA}[\bs](\bs-\bs^\star)$. Also, intuitively speaking, a good update in any iterative descent algorithm should  aim to approximate the ideal descent step $\bs-\bs^\star$.

Therefore, it is natural to use $\bM_{\cA}[\bs^t]^{-1}$ as the preconditioner at $\bs^t$. However, the inverse of a high-dimensional matrix is in general expensive to compute, and instead we will show that a simple diagonal preconditioner works well in the tall regime. Moreover, while $\bM_{\cA}[\bs^t]^{-1}$ does not even exist in the fat regime in Section \ref{sec:fat-results}, we are able to construct another simple preconditioner (see (\ref{eq:G})) to develop guaranteed algorithm as well; see Remark \ref{rem:fatinverse}. 


Here we shall propose a much simpler preconditioner based on the idea of approximating $\bM_{\cA}[\bs]^{-1}$. Under Assumption \ref{assump:tall}, $\frac{\bA_\ell^\top \bA_\ell}{m}$ accurately approximates $\bI_n$ under operator norm, which motivates us to examine the case of $\bA_\ell^\top \bA_\ell=m\bI_n$, i.e., when $\frac{\bA_\ell}{\sqrt{m}}$ has orthonormal columns. Surprisingly, $\bM_{\cA}[\bs]$ reduces to a diagonal matrix in this case.

\begin{lemma}
    If $\bA_\ell^\top \bA_\ell=m\bI_n$, then we have \( \bM_{\cA}[\bs] = \bD_{\bs + (\sigma_z^2/m)\one}^{-2},~\bM_{\cA}[\bs]^{-1} = \bD_{\bs + (\sigma_z^2/m)\one}^{2}.\) 
\end{lemma}
\begin{proof}
We first compute 
\(
 \boldsymbol{\Sigma}_\ell[\bs]\bA_\ell
 =\sigma_z^2\bA_\ell+\bA_\ell \bD_{\bs}\bA_\ell^\top \bA_\ell
 =m\bA_\ell\left(\bD_{\bs}+\frac{\sigma_z^2}{m}\bI_n\right).
\)
Since $\bP_\ell[\bs]=\boldsymbol{\Sigma}_\ell[\bs]^{-1}$, this implies
\begin{align*}
 \bP_\ell[\bs]\bA_\ell
 =\frac1m\bA_\ell\bigg(\bD_{\bs}+\frac{\sigma_z^2}{m}\bI_n\bigg)^{-1},\qquad
 \bA_\ell^\top \bP_\ell[\bs]\bA_\ell
 =\bigg(\bD_{\bs}+\frac{\sigma_z^2}{m}\bI_n\bigg)^{-1}=\bD_{\bs+(\sigma_z^2/m)\one}^{-1}.
\end{align*}
Substitution into \eqref{eq:mean-identity} yields the claim.
\end{proof}

As such, we shall use $\bH_{\bs^t}=\bD_{\bs^t + (\sigma_z^2/m)\one}^{2}$ as the preconditioner at $\bs^t$, and propose Algorithm \ref{alg:tall}.

\begin{algorithm}[H]
\caption{Preconditioned PGD under Tall Sensing Matrices}
\label{alg:tall}
\begin{algorithmic}[1]
\Statex \textbf{Input:} Observed data $(\bA_\ell,\by_\ell)_{\ell=1}^L$; known $\sigma_z^2>0$;
compact signal set $\cS$; initialization $\bs^0\in\cS$ 
\For{$t=0,\ldots,T-1$}
  \State Compute $\bH_{\bs^t}=\bD_{\bs^t + (\sigma_z^2/m)\one}^{2}$.
  \State Compute the gradient $\nabla F(\bs^t)$ for the loss in \eqref{eq:likelihood}; see (\ref{jthgradient}) for a formula. 
  \State Update \[\bs^{t+1}=\Ps\bigl(\bs^t-\bH_{\bs^t}\nabla F(\bs^t)\bigr).\] 
  \State Let $ \bx^t=\sqrt{\bs^t}$.
\EndFor
\Statex \textbf{Output:} $\{\bx^t\}_{t=0}^\infty$
\end{algorithmic}
\end{algorithm}


In the following we provide our first main result. It concerns the recovery guarantee of Algorithm \ref{alg:tall} under Assumptions \ref{assump:noise}--\ref{assump:tall}. 

\begin{theorem}[Guarantee under Assumption \ref{assump:tall}] \label{thm:tall}
Consider the model  (\ref{eq:model}), we assume that Assumptions \ref{assump:noise}, \ref{assump:covering} and \ref{assump:tall} hold.  Fix
$x_{\min},x_{\max},A_0,p$ and $\gamma\ge0$, and let $1\le L\le n^\gamma$.
There is a sufficiently large constant $C>0$ depending only on
$(x_{\min},x_{\max},A_0,p,\gamma)$ such that the following holds: for any fixed true signal $\bx^\star\in\cX$, with probability at
least $1-C(en)^{-3}$,  
Algorithm~\ref{alg:tall} with any $\bs^0\in\cS$ yields $\{\bx^t\}_{t=0}^\infty$ satisfying 
\begin{equation}\label{eq:tall-amplitude} 
 \frac{\|\bx^t-\bx^\star\|_2^2}{n}\le\frac{C4^{-t}}{n}\|\bs^0-\bs^\star\|_2^2 +\frac{C(m+\sigma_z^2)^2k\log(en)}{m^2nL},\qquad \forall t\ge 0. 
\end{equation}
\end{theorem}
\begin{proof}
We overview the techniques in Section \ref{sec:overtall} and relegate the complete proof to
Appendix~\ref{sec:tall-proof}.
\end{proof}
 The right-hand side of (\ref{eq:tall-amplitude}) consists of two terms, with the first term being an optimization term that converges to $0$ geometrically (linear convergence),  and the second term being a statistical term that characterizes the estimation error. It is therefore guaranteed that  the iterates of Algorithm \ref{alg:tall} linearly converge to a small neighborhood of $\bx^\star$.  Two remarks are in order. 
\begin{remark}[Global convergence]\label{rem:global}
 In spite of the speckle noise and the nonconvex loss function, we establish {\rm global convergence} since $\bs^0$ can be arbitrary point in $\cS$. In contrast, many results in the statistical nonconvex optimization literature under a moderately intricate model give local convergence only and require a warm initialization \cite{chi2019nonconvex}. Technically, the global convergence follows from    a global RAIC over $\cS$. 
\end{remark}

\begin{remark}[Minimax optimal estimation]\label{rem:optimal} Statistically,  $\hat{\bx}=\bx^t$ with suitably large $t$ achieves
\begin{align}\label{tallupper}
    \frac{\|\hat{\bx}-\bx^\star\|_2^2}{n} =  O_{x_{\min},x_{\max}}\bigg(\frac{(m+\sigma_z^2)^2k\log(en)}{m^2nL}\bigg).
\end{align}
Notably, this matches the minimax lower bounds in \cite[Theorem 2.8]{xing} for the independent-matrix model and in \cite[Theorem 2.15]{xing} for the fixed-matrix model, established under Gaussian sensing matrices.\footnote{As noted in Remark \ref{rem:matrixAgram}, these two models treated in \cite{xing} satisfy Assumption \ref{assump:tall} so long as $m\gtrsim n$.} Therefore, the proposed algorithm achieves minimax optimal estimation
 in general. 
\end{remark}

Our result gives another improvement over \cite{xing} that is of independent interest. 

\begin{remark}[Improved upper bound] \label{rem:improved}
    For the Gaussian fixed-matrix model,  the information-theoretic upper bound of \cite[Theorem 2.14]{xing} in the tall regime reads
    \begin{align}        \frac{\|\hat{\bx}_{mle}-\bx^\star\|_2^2}{n}= O_{x_{\min},x_{\max}}\bigg(\frac{(m+\sigma_z^2)^2k\log n}{m^2nL}+\frac{k\log m\log n}{m^2}\bigg),
    \end{align}
    involving an additional term $\tilde{O}(k/m^2)$ that does not decay with $L$. The authors also mentioned that the necessity of such additional term is unclear. Our upper bound (\ref{tallupper}) removes this term and therefore shows (at least for the tall regime) that this term is not fundamental but simply a proof artifact. 
\end{remark}

\subsection{Fat Regime}\label{sec:fat-results}
We next consider fat sensing matrices with $m\le n$. Our developments are mainly driven by (sub)Gaussian sensing matrices, we shall present them under some deterministic conditions   and believe they remain valid for a broader class of matrices.

Suppose that the entries of $\bA_\ell$ are i.i.d. sub-Gaussian with zero mean and unit variance, then whenever $n\gtrsim m$, a simple concentration argument shows that $\frac{\bm{\Sigma}_\ell[\bs]}{\tau(\bs)}=\frac{1}{\tau(\bs)}\big(\sigma_z^2\bI_m + \bA_\ell \bD_{\bs}\bA_\ell^\top\big)$ sharply concentrates about its expectation $ \bI_m$.  
By writing \(
 \tau(\bs):=\one^\top\bs+\sigma_z^2,~
 \taustar:=\one^\top\bs^\star+\sigma_z^2,\) 
and our first deterministic condition  is a uniform concentration bound. 

\begin{assumption}[Uniform Concentration] 
    \label{assump:fat1}
    The sensing matrices satisfy 
    \begin{equation}\label{eq:fat-covariance-condition}
 \bigg\|\frac{\boldsymbol{\Sigma}_\ell[\bs]}{\tau(\bs)}- \bI_m\bigg\|_{\op}
 \le\frac1{1024},\qquad \bs\in\cS,\ \ell\in[L]. 
\end{equation}
\end{assumption}

We now dictate the preconditioner. Recall that the population gradient is given in (\ref{eq:mean-identity}). In light of Assumption \ref{assump:fat1}, we have $\boldsymbol{\Sigma}_\ell[\bs]\approx \tau(\bs)\bI_m$ and therefore $\bP_\ell[\bs]=\boldsymbol{\Sigma}_\ell[\bs]^{-1}\approx\tau(\bs)^{-1}\bI_m$,  
\begin{align}
    \bM_{\cA}[\bs]\approx\frac{1}{\tau(\bs)^2L}
       \sum_{\ell=1}^L(\bA_\ell^\top\bA_\ell)^{\odot2}.\label{fatfirstappro}
\end{align}
For further reduction, we again consider $\bA_\ell$ with i.i.d. zero-mean entries $a_{ij}$ obeying $\E a_{ij}^2 =1$ and $\E a_{ij}^4 = \zeta$, under which some algebra finds  
\begin{align}
     \E(\bA_\ell^\top\bA_\ell)^{\odot2}
 =m\one\one^\top+m(m+\zeta-2)\bI_n
 =m(m+1)\bG_\zeta,\label{expectaAA}
\end{align}
where
\[
 \bG_\zeta
 :=\frac{m+\zeta-2}{m+1}\bI_n
   +\frac{\one\one^\top}{m+1},
 \qquad
 \bG_\zeta^{-1}
 =
 \frac{m+1}{m+\zeta-2}
 \bigg(
 \bI_n-\frac{\one\one^\top}{m+n+\zeta-2}
 \bigg).
\]
See Lemma~\ref{lem:squared-gram-fourth-moment}. It is interesting to note that the exact value of $\zeta$ has minimal impact on $\bG_{\zeta}$ and its inverse under large enough $m$. As such, (considering Gaussian matrices correspond to $\zeta=3$) we shall simply use 
\[\frac{\tau(\bs^t)^2}{m(m +1)}\bG_3^{-1}=\frac{\tau(\bs^t)^2}{m(m +1)}\bigg(\bI_n-\frac{\one\one^\top}{m+n+1}\bigg)\]
as preconditioner at $\bs^t$,  
in light of (\ref{fatfirstappro})--(\ref{expectaAA}).
For convenience, we set 
\begin{equation}\label{eq:G}
 \bG:=\bI_n+\frac{\one\one^\top}{m+1},
 \qquad
 \bG^{-1}=\bI_n-\frac{\one\one^\top}{m+n+1}.
\end{equation}
so that we use $\eta(\bs^t)\bG^{-1}$ where $\eta(\bs^t):=\frac{\tau(\bs^t)^2}{m(m+1)}$ for preconditioning the gradient at $\bs^t$. 

\begin{remark}
    \label{rem:fatinverse} 
We note that 
   $\rank (\bM_{\cA}[\bs])\le \frac{Lm(m+1)}{2}$, which can be tightened to $\rank (\bM_{\cA}[\bs])\le \frac{m(m+1)}{2}$ under $\bA_1=\cdots=\bA_L$.\,\footnote{For instance, this can be shown by examining the condition of $\bh^\top\bM_{\cA}[\bs]\bh =0$ using (\ref{eq:bilinear-Q}).} Therefore, the most natural preconditioner $\bM_{\cA}[\bs]^{-1}$ does not exist when $\frac{Lm(m+1)}{2}<n$ (e.g., covering $m\le\sqrt{n/L}$), or when $\frac{m(m+1)}{2}<n$ in the shared-$\bA_\ell$ model (e.g., covering  $m\le \sqrt{n}$). On the other hand, our much simpler preconditioner $\eta(\bs^t)\bG^{-1}$ also bypasses this issue, and our corresponding fat regime result handles the regime $m\le \sqrt{n}$  (see Theorem \ref{thm:fat-gaussian} with $k=O(1)$ for instance). 
\end{remark}

While a natural option, as with Algorithm \ref{alg:tall}, is to use   the Euclidean projection $\Ps$ to enforce the signal constraint after each preconditioned gradient descent step, we instead adopt a \emph{preconditioned} projection  $\Psg$ defined as in (\ref{eq:metric-projection}), yielding  \begin{align}
    \bs^{t+1}=\Psg\bigl(\bs^t-\eta(\bs^t)\bG^{-1}\nabla F(\bs^t)\bigr). \label{fatupdate}
\end{align} Here, we simply justify the use of $\Psg$ by noticing that it is the \emph{matching} projection for the preconditioned gradient, in the sense that (\ref{fatupdate}) is equivalent to running vanilla PGD (without any preconditioners on the gradient and projection) over the loss $\bar{F}(\bu) = F(\bG^{-1/2}\bu)$. More intuitively, in fat regime with $n\gg m$, the leading eigenvalue of $\bG$ (i.e., $1+\frac{n}{m+1}$ along the direction $\frac{\one}{\sqrt{n}}$) is much larger than the remaining eigenvalues (i.e., 1). Hence, in light of $\one^\top \bs = \one^\top \bx^{\odot 2}=\|\bx\|_2^2$, $\Psg$ further   penalizes the change in signal norm compared to $\Ps$. On the other hand, there is a deeper technical issue that inspires the use of    $\Psg$, as will be elucidated in Remark \ref{rem:preproject}.

We summarize our algorithm for fat sensing matrices in Algorithm \ref{alg:fat}.

\begin{algorithm}[H]
\caption{Preconditioned PGD under   Fat Sensing Matrices}
\label{alg:fat}
\begin{algorithmic}[1]
\Statex \textbf{Input:} Observed data $(\bA_\ell,\by_\ell)_{\ell=1}^L$; known $\sigma_z^2>0$; compact signal set $\cS$;
 initialization $\bs^0\in\cS$.
\State Form the fixed $\bG$ and $\bG^{-1}$ in \eqref{eq:G}.
\For{$t=0,\ldots,T-1$}
  \State Compute $\tau(\bs^t)=\one^\top \bs^t+\sigma_z^2$ and $\eta(\bs^t)=\frac{\tau(\bs^t)^2}{m(m+1)}$.
  \State Compute the gradient $\nabla F(\bs^t)$ for the loss in \eqref{eq:likelihood}; a formula is given in (\ref{grageneral1}). 
  \State Update \[\bs^{t+1}=\Psg\bigl(\bs^t-\eta(\bs^t)\bG^{-1}\nabla F(\bs^t)\bigr).\] 
  \State Let $\bx^t = \sqrt{\bs^t}$
\EndFor
\Statex \textbf{Output:} $\{\bx^t\}_{t=0}^\infty$ 
\end{algorithmic}
\end{algorithm}

We outline an additional deterministic condition on the design in the following.

\begin{assumption}[Quasi-RIP]\label{assump:fat} 
For a specified tolerance $\varepsilon_{\mathrm{des}}\ge0$, the sensing
matrices satisfy 
\begin{align}\label{eq:fat-distance-condition}
 \bigg|\frac1{Lm(m+1)}\sum_{\ell=1}^L
       \|\bB_\ell[\bs-\bt]\|_{\Fr}^2-\|\bs-\bt\|_{\bG}^2\bigg|\le\frac1{64}\|\bs-\bt\|_{\bG}^2
       +\varepsilon_{\mathrm{des}}^2,\qquad \forall\bs,\bt\in\cS.
\end{align} 
\end{assumption}

\begin{remark}[Interpretation of Assumption \ref{assump:fat}]
We note that Assumption \ref{assump:fat} can be interpreted as a restricted isometry property commonly used in compressed sensing \cite{Foucart2013AMI}. To see this, we define the liear map $\mathcal{M}: (\mathbb{R}^n;\rho_1(\cdot):=\|\cdot\|_{\bG})\to (\mathbb{R}^{m\times Lm};\rho_2(\cdot):=\frac{1}{\sqrt{Lm(m+1)}}\|\cdot\|_{\Fr})$ by $\mathcal{M}[\bv]:=[\bB_1[\bv],\bB_2[\bv],\cdots,\bB_{L}[\bv]]$, then (\ref{eq:fat-distance-condition}) can be written concisely as 
\[\Big|\rho_2\big(\mathcal{M}[\bv]\big)^2 - \rho_1(\bv)^2\Big|\le\frac{1}{64}\|\bv\|_{\bG}^2 +\varepsilon_{\mathrm{des}}^2,\qquad\forall \bv\in \cS-\cS.\]
Note that we allow for a constant distortion $\varepsilon_{\mathrm{des}}^2$. Moreover, we point out that the scaling in Assumption \ref{assump:fat} is tailored for $\bA_\ell$ with i.i.d.   zero-mean, unit-variance and bounded-kurtosis entries. Indeed, such matrices satisfy $\mathbb{E} \|\bB_\ell[\bs-\bt]\|_{\Fr}^2 =  (1+o(1))m(m+1)\|\bs-\bt\|_{\bG}^2$ (see Lemma \ref{lem:squared-gram-fourth-moment}), and therefore (\ref{eq:fat-distance-condition}) is essentially a uniform concentration bound. 
\end{remark}


\begin{theorem}[Guarantee under Assumptions \ref{assump:fat1}, \ref{assump:fat}]\label{thm:fat}
In the model \eqref{eq:model}, we assume that Assumptions~\ref{assump:noise}, \ref{assump:covering}, \ref{assump:fat1}, \ref{assump:fat} hold, and fix $x_{\min},x_{\max},A_0,p$ and $\gamma\ge0$,
and suppose $1\le m\le n$ and $1\le L\le n^\gamma$.
There is a constant $C>0$ depending only on
$(x_{\min},x_{\max},A_0,p,\gamma)$, such that the following holds.
For each fixed true signal $\bx^\star\in\cX$, with probability at least
$1-C(en)^{-3}$, the iterates $(\bx^t)_{t=0}^\infty$ obtained by running Algorithm~\ref{alg:fat} with any $\bs^0\in\cS$ satisfy
\begin{align}
 \frac{\|\bx^t-\bx^\star\|_2^2}{n}
 &\le\frac{C4^{-t}}{n}\|\bs^0-\bs^\star\|_{\bG}^2 +\frac{C(n+\sigma_z^2)^2k\log(en)}
                  {m^2nL}
       +\frac{C\varepsilon_{\mathrm{des}}^2}{x_{\min}^2n}.
 \label{eq:fat-amplitude}
\end{align}
\end{theorem}
\begin{proof}
We outline the techniques in Section \ref{sec:overfat} and relegate the detailed proofs to Appendix~\ref{sec:fat-proof}.
\end{proof}

Therefore, our result guarantees that the iterates of Algorithm \ref{alg:fat} globally and linearly converge to a small neighborhood of $\bx^\star$ of radius 
\begin{align}
\label{assump1} O_{x_{\min},x_{\max}}\left(\frac{(n+\sigma_z^2)^2k\log(en)}{m^2nL}+\frac{\varepsilon_{\mathrm{des}}^2}{n}\right)
\end{align} 
under mean squared Euclidean norm.

Given that Assumptions \ref{assump:fat1}, \ref{assump:fat} appear more intricate than Assumption \ref{assump:tall} for the tall regime, a natural question is what matrices provably obey the conditions. In the following, we show that a fat Gaussian matrix satisfies the conditions with high probability and small enough $\varepsilon_{\mathrm{des}}$ so that the distortion term $\frac{\varepsilon_{\mathrm{des}}^2}{n}$ is negligible in (\ref{assump1}). As such,   end-to-end guarantees for both Gaussian models studied in \cite{xing} follow immediately.

\begin{theorem}[Guarantee under fat Gaussian matrices]\label{thm:fat-gaussian}
Under \eqref{eq:model} and Assumptions~\ref{assump:noise}
and~\ref{assump:covering}, we fix $x_{\min},x_{\max},A_0,p$ and $\gamma\ge0$,
and let $1\le L\le n^\gamma$. We assume $\bA_\ell$'s have i.i.d. $N(0,1)$ entries and  are independent of $(\bw_\ell,\bz_\ell)_{\ell=1}^L$ and follow independent-matrix and fixed-matrix models:
\begin{enumerate}[label=(\roman*)]
 \item $\bA_1,\ldots,\bA_L$ are independent of each other;
 \item $\bA_1=\cdots=\bA_L=\bA$. 
\end{enumerate}
There are constants $C,c>0$, depending only on
$(x_{\min},x_{\max},A_0,p,\gamma)$, with $C$ sufficiently large and $c$ sufficiently small, such that if
\(
 Ck\log(en)\le m\le cn,\)
then, in either model, Assumptions~\ref{assump:fat1} and \ref{assump:fat} hold with
\(\varepsilon_{\mathrm{des}}=\frac{n}{m\sqrt L}\)
with probability at least $1-C(en)^{-3}$. 
Consequently, for each fixed true signal $\bx^\star\in\cX$, with  
probability at least $1-C(en)^{-3}$, the iterates $(\bx^t)_{t=0}^\infty$ obtained by running Algorithm~\ref{alg:fat} with any $\bs^0\in\cS$ satisfy 
\begin{align}
 \frac{\|\bx^t-\bx^\star\|_2^2}{n}
 &\le\frac{C4^{-t}}{x_{\min}^2n}\|\bs^0-\bs^\star\|_{\bG}^2+\frac{C(n+\sigma_z^2)^2k\log(en)}
                  {m^2nL}.
 \label{eq:fat-amplitude-gaussian}
\end{align}
\end{theorem}
\begin{proof}
We relegate the detailed proofs to Appendix~\ref{subsec:fat-gaussian-proof}. 
\end{proof}

\begin{remark}
    In the above two Gaussian models, our preconditioned gradient descent achieves mean sqaured $\ell_2$ error rate $O\big(\frac{(n+\sigma_z^2)^2k\log(en)}{m^2nL}\big)$, which is minimax optimal due to the matching lower bounds in \cite[Theorems 2.8, 2.15]{xing}. As with Remark \ref{rem:improved}, our result sharpens the MLE upper bound in \cite[Theorem 2.14]{xing} for the fixed-matrix model by removing the $L$-independent term.  
\end{remark}


\section{Technical Overview}\label{sec:overview}
In this section we overview the techniques in our theoretical proofs. Unless explicitly numerical, constants $C,c>0$ may depend only on $x_{\min},x_{\max},A_0,p,\gamma$ and may change between occurrences. 

\subsection{Proof of Theorem \ref{thm:tall}}\label{sec:overtall}
For design satisfying Assumption~\ref{assump:tall} and a
fixed $\bx^\star\in\cX$, our key observation is that it is enough to establish the following restricted approximate invertibility condition
(RAIC):
 \begin{align} \nonumber 
 &\left|\left\langle\bs'-\bs^\star,\,
       \bs-\bs^\star-\bH_{\bs}\nabla F(\bs)\right\rangle\right|\\
 &\le\frac14\|\bs'-\bs^\star\|_2\|\bs-\bs^\star\|_2+C\bigg(1+\frac{\sigma_z^2}{m}\bigg)
       \sqrt{\frac{k\log(en)}{L}}\|\bs'-\bs^\star\|_2\nonumber\\&+\frac{C(1+\sigma_z^2/m)^2k\log(en)}{L},
 \qquad\forall\bs,\bs'\in\cS. \label{raictallmain} \tag{RAIC-TALL}
 \end{align}
Indeed, the RAIC implies that each iteration is a contraction, as characterized in the following lemma.  

\begin{lemma}\label{lem:projection}
Fix $\bs^\star\in\cS$. Let $(\bH_{\bs})_{\bs\in\cS}$ be a
family of symmetric positive-definite matrices, let
$\bg:\cS\to\R^n$ and   $\beta\ge0$.
Suppose that 
\begin{align}
 &\left|\left\langle\bs'-\bs^\star,\,
       \bs-\bs^\star-\bH_{\bs}\bg(\bs)\right\rangle\right|\le\frac{1}{4}\|\bs'-\bs^\star\|_2\|\bs-\bs^\star\|_2
       +\beta\|\bs'-\bs^\star\|_2+\beta^2,\quad \forall \bs,\bs'\in\cS.
 \label{eq:general-raic}
\end{align}
Then every exact Euclidean projection
$\bs^+\in\Ps(\bs-\bH_{\bs}\bg(\bs))$ satisfies
\begin{equation*}
 \|\bs^+-\bs^\star\|_2
 \le\frac{1}{2}\|\bs-\bs^\star\|_2+(2+\sqrt2)\beta.
\end{equation*}
\end{lemma}
\begin{proof}
Using $\bs^\star$ as a feasible competitor gives
\(\|\bs^+-\bs+\bH_{\bs}\bg(\bs)\|_2^2
 \le\|\bs^\star-\bs+\bH_{\bs}\bg(\bs)\|_2^2.\)
Expanding yields
\(
 \|\bs^+-\bs^\star\|_2^2
 \le2\left\langle\bs^+-\bs^\star,\,
              \bs-\bs^\star-\bH_{\bs}\bg(\bs)\right\rangle.\)
The hypothesis therefore gives
\begin{align}
 \|\bs^+-\bs^\star\|_2^2
 &\le\left(\frac{1}{2}\|\bs-\bs^\star\|_2+2\beta\right)
       \|\bs^+-\bs^\star\|_2+2\beta^2. \nonumber
\end{align}
Solving this scalar quadratic inequality yields the claim. 
\end{proof}

We are now able to show that (\ref{raictallmain}) is sufficient. We shall
apply Lemma~\ref{lem:projection} with $\bg(\bs)=\nabla F(\bs)$, $\bH_{\bs}=\bD_{\bs+(\sigma_z^2/m)\one}^{\,2}$ and
\(
 \beta=C \big(1+\frac{\sigma_z^2}{m}\big)
                 \sqrt{\frac{k\log(en)}{L}},\) then we obtain
\[
 \|\bs^{t+1}-\bs^\star\|_2
 \le\frac12\|\bs^t-\bs^\star\|_2
       +C\bigg(1+\frac{\sigma_z^2}{m}\bigg)
                 \sqrt{\frac{k\log(en)}{L}}.
\]
Iteration   gives
\[
 \|\bs^t-\bs^\star\|_2
 \le2^{-t}\|\bs^0-\bs^\star\|_2
       +C\bigg(1+\frac{\sigma_z^2}{m}\bigg)
                 \sqrt{\frac{k\log(en)}{L}}.
\]
Further using the inequality 
\(
 |x^t_j-x^\star_j|
 =\frac{|s_j^t-s_j^\star|}{x^t_j+x^\star_j}
 \le\frac{|s_j^t-s_j^\star|}{2x_{\min}}\)
and $(a+b)^2\le2a^2+2b^2$ imply
\[
 \frac{\|\bx^t-\bx^\star\|_2^2}{n}
 \le\frac{C4^{-t}}{n}\|\bs^0-\bs^\star\|_2^2
       +\frac{C(m+\sigma_z^2)^2k\log(en)}{m^2nL}.
\]
This proves the guarantee in Theorem~\ref{thm:tall}.

\begin{remark} \label{rem:raicdifferent1}
    RAIC has been utilized in previous works \cite{friedlander2021nbiht,matsumoto2024binary,matsumoto2024robust,chen2026optimal,chen2025unified,chen2026instance,abdalla2026uniform} to analyze gradient descent type algorithms for the recovery of structured signals living in a cone or convex set. Specifically, for the recovery of $\bs^\star$ living in a cone $\cS$ via gradient-type update $\bG(\bs)$ at $\bs$, a particularly effective RAIC is given by (see, e.g., \cite[Appendix B]{chen2025unified}) 
    \begin{align}
        \sup_{\bu\in (\calS-\calS)\cap \mathbb{S}^{n -1}}|\langle \bu,\bs-\bs^\star-  \bG(\bs)\rangle|\le c\|\bs-\bs^\star\|_2 + \beta .
    \end{align}
    Our RAIC (\ref{eq:general-raic}) shares similar core spirit in the sense that it controls the discrepancy between the best descent step $\bs-\bs^\star$ and the actual descent step $\bH_{\bs}\bg(\bs)$ (i.e., the preconditioned gradient) along the directions $\cS-\bs^\star$. However,   to deal with general signal set $\cS$, our main modifications are   (i) to use the test direction $\bs'-\bs^\star \in \cS-\bs^\star$ without normalization and (ii) to include a constant error term $\beta^2$. In fact, unlike $\frac{\bs'-\bs^\star}{\|\bs'-\bs^\star\|_2}\in (\calS-\calS)\cap \mathbb{S}^{n -1}$ for $\bs'\in \cS$ and cone $\cS$, the normalization is a significant amplification for $\bs'-\bs^\star$ especially when $\bs'$ is close to $\bs^\star$. The role of the constant term $\beta^2$ is exactly to accommodate the case of  $\bs'$ being close to $\bs^\star$. Fortunately, the modified RAIC is still able to yield the desired convergence.
\end{remark}

All that remains is to establish (\ref{raictallmain}), and in the following we sketch some of the  techniques. In light of the population gradient formula $\gbar(\bs)=\E[\nabla F(\bs)]=\bM_{\cA}[\bs](\bs-\bs^\star)$ in (\ref{condgrageneral}), we start with the decomposition into a population deviation term and a concentration error term: 
\begin{align}\nonumber
    &|\langle \bs'-\bs^\star,\bs-\bs^\star-\bH_{\bs}\nabla F(\bs)\rangle|\\&\le \big|\big\langle \bs'-\bs^\star, (\bI_n - \bH_{\bs}\bM_{\cA}[\bs])(\bs-\bs^\star)\big\rangle\big| \label{deviationtall}\\
    &+ \big|\big\langle\bs'-\bs^\star, \bH_{\bs}[\nabla F(\bs)-\gbar(\bs)]\big\rangle\big|\label{concentrationtall}.
\end{align}
To control the population deviation term  (\ref{deviationtall}), we start with 
\[\big|\big\langle \bs'-\bs^\star, (\bI_n - \bH_{\bs}\bM_{\cA}[\bs])(\bs-\bs^\star)\big\rangle\big| \le\bigg\{\sup_{\bs\in[x_{\min}^2,x_{\max}^2]^n}\|\bI_n - \bH_{\bs}\bM_{\cA}[\bs]\|_{\op}\bigg\}\cdot\| \bs'-\bs^\star\|_2\|\bs-\bs^\star\|_2\]
and notice that the factor $\sup_{\bs\in[x_{\min}^2,x_{\max}^2]^n}\|\bI_n - \bH_{\bs}\bM_{\cA}[\bs]\|_{\op}$ is small enough under Assumption \ref{assump:tall}. Hence, the population deviation term contributes to $\frac{1}{4}\|\bs'-\bs^\star\|_2\|\bs-\bs^\star\|_2$ in (\ref{raictallmain}); see Appendix \ref{app:tall-popu}. Appendix \ref{app:concentall} then controls the concentration term (\ref{concentrationtall}) by a covering argument. The key technique is, nonetheless, to establish the {\it nonuniform} concentration bound for $\big|\big\langle\bs'-\bs^\star, \bH_{\bs}[\nabla F(\bs)-\gbar(\bs)]\big\rangle\big|$, concerning a fixed pair $(\bs',\bs)$. This is accomplished by whitening $\{\bu_\ell:=(\bA_\ell^\top\bA_\ell)^{-1}\bA_\ell^\top \by_\ell\}_{\ell=1}^L$, stacking these vectors together, and then applying Hanson-Wright inequality. (Similar techniques have been used in related works such as \cite{xing,liu2026fundamental}.) The covering argument for strengthening the nonuniform bound to a uniform one is straightforward\,\footnote{This is due to Assumption \ref{assump:covering} where the covering radius does not appear in the exponent.} and therefore relegated to Appendix \ref{app:tall-interpolation}.

\subsection{Proof of Theorem \ref{thm:fat}}\label{sec:overfat}
As before, the proof boils down to establishing the following RAIC: 
 \begin{align}
 &\left|\left\langle\bs'-\bs^\star,\,
       \bG(\bs-\bs^\star)-\eta(\bs)\nabla F(\bs)\right\rangle\right| \nonumber\\
 &\le\frac1{32}\left(
       \|\bs'-\bs^\star\|_{\bG}^2+\|\bs-\bs^\star\|_{\bG}^2\right)+C\frac{n+\sigma_z^2}{m}\sqrt{\frac{k\log(en)}{L}}\,
                   \|\bs'-\bs^\star\|_{\bG}\nonumber
                   \\&+\frac{C(n+\sigma_z^2)^2k\log(en)}{m^2L}
                   +C\varepsilon_{\mathrm{des}}^2,
 \qquad \forall \bs,\bs'\in\cS. \label{raicfatmain}\tag{RAIC-FAT}
\end{align}

 \begin{remark}\label{rem:raicdifferent2}
Compared to   (\ref{raictallmain}), the above (\ref{raicfatmain}) further exhibits two differences. First, in contrast to   $\bs-\bs^\star-\bH_{\bs}\bg(\bs)$ in  (\ref{raictallmain}), we instead control $   \bG(\bs-\bs^\star-\bG^{-1}\eta(\bs)\nabla F(\bs))$ in (\ref{raicfatmain}) along $\cS-\bs^\star$ by $\|\cdot\|_{\bG}$---such additional ``preconditioner'' $\bG$ comes from the preconditioned precondition $\Psg(\cdot)$ in Algorithm \ref{alg:fat}. Moreover, we also relax the term $\Theta(\|\bs'-\bs^\star\|_2\|\bs-\bs^\star\|_2)$ in (\ref{raictallmain}) to $\Theta(\|\bs'-\bs^\star\|_{\bG}^2+\|\bs-\bs^\star\|_{\bG}^2)$. This is important for the analysis of the fat regime and, as shown in the following lemma, preserves the convergence implication. 
\end{remark}

\begin{lemma}\label{lem:projection-fat}
Fix $\bG\succ0$ and $\bs^\star\in\cS$. Let $\bg:\cS\to\R^n$ and
$\beta,\epsilon\ge0$. Suppose that 
\begin{align*}
 &\left|\left\langle\bs'-\bs^\star,\,
             \bG(\bs-\bs^\star)-\bg(\bs)\right\rangle\right|\le\frac1{32}\left(
       \|\bs'-\bs^\star\|_{\bG}^2+\|\bs-\bs^\star\|_{\bG}^2\right)
       +\beta\|\bs'-\bs^\star\|_{\bG}+\beta^2+\epsilon^2,\quad \forall \bs,\bs'\in\cS.
\end{align*}
Then every exact projection
$\bs^+\in\Psg(\bs-\bG^{-1}\bg(\bs))$ satisfies 
\begin{equation*}
 \|\bs^+-\bs^\star\|_{\bG}^2
 \le\frac14\|\bs-\bs^\star\|_{\bG}^2+9\beta^2+3\epsilon^2.
\end{equation*}
\end{lemma}
\begin{proof}
Comparing with the feasible point $\bs^\star$ in the projection and
expanding gives
\(
 \|\bs^+-\bs^\star\|_{\bG}^2
 \le2\left\langle\bs^+-\bs^\star,\,\bG(\bs-\bs^\star)-\bg(\bs)\right\rangle.\)
Substituting the hypothesis yields
\begin{align}
 \|\bs^+-\bs^\star\|_{\bG}^2
 \le{}&\frac1{16}\left(
       \|\bs^+-\bs^\star\|_{\bG}^2+\|\bs-\bs^\star\|_{\bG}^2\right)+2\beta\|\bs^+-\bs^\star\|_{\bG}+2\beta^2+2\epsilon^2. \nonumber
\end{align}
Using the inequality
\(
 2\beta\|\bs^+-\bs^\star\|_{\bG}
 \le\frac14\|\bs^+-\bs^\star\|_{\bG}^2+4\beta^2\)
gives
\(
 \frac{11}{16}\|\bs^+-\bs^\star\|_{\bG}^2
 \le\frac1{16}\|\bs-\bs^\star\|_{\bG}^2+6\beta^2+2\epsilon^2.\)
Consequently, we have
\( 
 \|\bs^+-\bs^\star\|_{\bG}^2
 \le\frac1{11}\|\bs-\bs^\star\|_{\bG}^2
                     +\frac{96}{11}\beta^2+\frac{32}{11}\epsilon^2\le\frac14\|\bs-\bs^\star\|_{\bG}^2+9\beta^2+3\epsilon^2,\) 
as claimed. 
\end{proof}

We now apply Lemma~\ref{lem:projection-fat} with
\(
 \bg(\bs)=\eta(\bs)\nabla F(\bs),~
 \beta=C_1\frac{n+\sigma_z^2}{m}\sqrt{\frac{k\log(en)}{L}},~\epsilon=C_2\varepsilon_{\mathrm{des}}\),
  then the resulting
recursion is
\(
 \|\bs^{t+1}-\bs^\star\|_{\bG}^2
 \le\frac14\|\bs^t-\bs^\star\|_{\bG}^2+9\beta^2+3\epsilon^2.\)
Iteration gives
\begin{align}
 \|\bs^t-\bs^\star\|_{\bG}^2
 &\le{}4^{-t}\|\bs^0-\bs^\star\|_{\bG}^2+\frac{C(n+\sigma_z^2)^2k\log(en)}{m^2L}
       +C\varepsilon_{\mathrm{des}}^2. \nonumber
\end{align}
The   conversion from $\bx^t$ to $\bs^t$ and $\bG\succeq\bI_n$ then imply
\begin{align}
 \frac{\|\bx^t-\bx^\star\|_2^2}{n}
 &\le{}\frac{C4^{-t}}{n}\|\bs^0-\bs^\star\|_{\bG}^2+\frac{C(n+\sigma_z^2)^2k\log(en)}{m^2nL}
       +\frac{C\varepsilon_{\mathrm{des}}^2}{n}, \nonumber
\end{align}
thus proving Theorem~\ref{thm:fat}.

Therefore, it remains to establish (\ref{raicfatmain}). The high-level ideas remain analogous to the tall regime. Specifically, we start with the decomposition
\begin{align}\nonumber 
    &\left|\left\langle\bs'-\bs^\star,\,
             \bG(\bs-\bs^\star)-\eta(\bs)\nabla F(\bs)\right\rangle\right|\\
    &\le \left|\left\langle\bs'-\bs^\star,\,
             \bG(\bs-\bs^\star)-\eta(\bs)\gbar(\bs)\right\rangle\right|\label{fatdeviterm}\\\label{fatconcenterm}
             & + |\eta(\bs)|\left|\left\langle\bs'-\bs^\star,\, 
       \nabla F(\bs)- \gbar(\bs)\right\rangle\right|.
\end{align}
It turns out that, it is more amenable to use the population gradient formula in Lemma \ref{lem:generalformulas1} for the fat regime.
In Appendix \ref{app:fatdeviation}, we show that, under Assumptions \ref{assump:fat1}--\ref{assump:fat}, the deviation term (\ref{fatdeviterm}) is controlled by $\frac{1}{32}\big(\|\bs'-\bs^\star\|_{\bG}^2+\|\bs-\bs^\star\|_{\bG}^2\big)+C\varepsilon_{des}^2$.  Appendix \ref{app:fatconcentration} then controls the concentration term (\ref{fatconcenterm}) by Hanson-Wright inequality and a straightforward covering argument.

\begin{remark}\label{rem:preproject}
   We further explain why we adopt $\Psg$ (rather than $\Ps$) in the fat regime from a technical perspective. In fact, by argument analogous to Lemma \ref{lem:projection-fat}, the RAIC that yields the convergence of $\bs^{t+1}=\Ps(\bs^t-\eta(\bs^t)\bG^{-1}\nabla F(\bs^t))$ should control   $|\langle \bs'-\bs^\star,\bs-\bs^\star-\eta(\bs)\bG^{-1}\nabla F(\bs)\rangle|$ for any $\bs,\bs'\in\cS$. As such, we will have to bound the population term $\left|\left\langle\bs'-\bs^\star,\,
             \bs-\bs^\star-\eta(\bs)\bG^{-1}\gbar(\bs)\right\rangle\right|$. However, unlike the term in (\ref{fatdeviterm}) that can be   bounded by $\frac{1}{32}\big(\|\bs'-\bs^\star\|_{\bG}^2+\|\bs-\bs^\star\|_{\bG}^2\big)+C\varepsilon_{des}^2$, due to the ill-conditioned $\bG$ we are not able to control $\left|\left\langle\bs'-\bs^\star,\,
             \bs-\bs^\star-\eta(\bs)\bG^{-1}\gbar(\bs)\right\rangle\right|$ below a constant under Gaussian matrices. 
\end{remark}

\section{Experiments}\label{sec:exp}

In this section, we present numerical experiments to compare the convergence behavior of our proposed preconditioned PGD algorithms (Algorithms~\ref{alg:tall} and~\ref{alg:fat}) with vanilla PGD, and illustrate how their estimation error scales with the key problem parameters. Beyond Gaussian matrix, we also evaluate our methods on Rademacher and SORS-type structured sensing matrices~\cite{oymak2018isometric}, which are encompassed by our tall-regime theory (see Remark~\ref{rem:matrixAgram}) while go beyond our   theoretical guarantee in the fat regime.\footnote{All the codes are available online \href{https://github.com/HanyuYang37/GD_CoherentImaging.git}{here}.}

\subsection{Experiment setup}

Observations are generated from the multilook model~\eqref{eq:model} under the following setup:
\begin{enumerate}[label=(\roman*)]
    \item \emph{Signal model:} The ground-truth signal $\bx^\star$ belongs to a block-constant class $\mathcal{X}$ with $k$ contiguous, nearly equal-length blocks, where both the block partition and the amplitude bounds $[x_{\min}, x_{\max}] = [0.5, 1.5]$ are fixed and known a priori to all estimators. Since $\mathcal{X}$ is the intersection of a fixed $k$-dimensional subspace with $[x_{\min}, x_{\max}]^n$, it satisfies Assumption~\ref{assump:covering} with effective dimension $k$. Each block amplitude of $\bx^\star$ is drawn i.i.d.\ from $\mathrm{Unif}([x_{\min}, x_{\max}])$.
    \item \emph{Sensing matrices:} We examine three sensing ensembles for $\bA_\ell$: (a)~\emph{Gaussian matrices} with i.i.d.\ $N(0,1)$ entries; (b)~\emph{Rademacher matrices} with i.i.d.\ equiprobable $\pm 1$ entries; and (c)~\emph{SORS-type matrices}~\cite[Definition~3.2]{oymak2018isometric} of the form $\bA_\ell = \sqrt{\max\{m,n\}}\, \mathbf{U}_\ell \mathbf{R}_\ell$, where $\mathbf{U}_\ell$ is obtained by uniformly subsampling $m$ rows and $n$ columns without replacement from the $\max\{m,n\}\times \max\{m,n\}$ orthonormal discrete cosine transform (DCT) matrix, and $\mathbf{R}_\ell$ is a diagonal random sign matrix with i.i.d.\ equiprobable $\pm 1$ entries. 
    The matrices $\bA_\ell$ are drawn independently across looks $\ell \in [L]$, corresponding to the independent-matrix model in Section~\ref{sec:main-results}. 
\end{enumerate}

We compare Algorithm~\ref{alg:tall} (for the tall regime) and Algorithm~\ref{alg:fat} (for the fat regime) against vanilla PGD as a baseline. In squared-amplitude coordinates $\bs = \bx^{\odot 2}$, the vanilla PGD update reads
\[
\bs^{t+1} = \Ps\bigl(\bs^t - \alpha \nabla F(\bs^t)\bigr),
\]
where $\alpha > 0$ is a fixed stepsize tuned via grid search. 
 For the block-constant class $\mathcal{S} = \{\bx^{\odot 2} : \bx \in \mathcal{X}\}$, both the Euclidean projection $\Ps$ (used in Algorithm~\ref{alg:tall} and vanilla PGD) and the $\mathbf{G}$-projection $\Psg$ in~\eqref{eq:metric-projection}  (used in Algorithm~\ref{alg:fat}) admit exact blockwise implementations. Specifically, let $B_j \subset [n]$ denote the index set of the $j$-th block and $\bar{v}_j = |B_j|^{-1} \sum_{i \in B_j} v_i$ be the $j$-th block average for a given $\bv \in \mathbb{R}^n$:
\begin{enumerate}[label=(\roman*)]
    \item $\Ps$ for Algorithm \ref{alg:tall}: The projection onto $\mathcal{S}$ sets every entry in block $B_j$ to $\operatorname{clip}_{[x_{\min}^2, x_{\max}^2]}(\bar{v}_j)$, where $\operatorname{clip}_{[a, b]}(u):=\min\{b,\max\{a,u\}\}$.
    \item  $\Psg$ for Algorithm \ref{alg:fat}: Owing to the rank-one structure of $\mathbf{G} = \mathbf{I}_n + \frac{1}{m+1}\mathbf{1}\mathbf{1}^\top$ in~\eqref{eq:G}, the $\mathbf{G}$-projection reduces to a one-dimensional strictly monotone root-finding problem. Its value on block $B_j$ is constant and given by \(c_j = \operatorname{clip}_{[x_{\min}^2, x_{\max}^2]}(\bar{v}_j - \lambda)\), \((m+1)\lambda = \sum_{j=1}^k |B_j|(c_j - \bar{v}_j),\)  
    where the unique scalar dual variable $\lambda \in \mathbb{R}$ is computed to numerical precision via bisection.
\end{enumerate}

To examine global convergence from arbitrary feasible initializations, we evaluate four initializations in $\mathcal{S}$ for $\bs^0$: (i) $\bs^0=x_{\min}^2 \mathbf{1}$, (ii) $\bs^0=x_{\max}^2 \mathbf{1}$, (iii) $\bs^0=\frac{1}{2}(x_{\min}^2 + x_{\max}^2)\mathbf{1}$, (iv) random block constant vector with values in each block drawn from $\mathrm{Unif}([x_{\min}^2, x_{\max}^2])$.  
For iterate $\bx^t = \sqrt{\bs^t}$, estimation accuracy at iteration $t$ is measured by the normalized amplitude mean-squared error (MSE):
\(
\mathrm{MSE}(\bx^t, \bx^\star) := \frac{\|\bx^t - \bx^\star\|_2^2}{n}.
\)
All reported curves and error values are averaged over $100$ independent Monte Carlo trials and across all four initializations.

\subsection{Convergence Behavior}
\label{subsec:optimization}

Our first experiment compares the convergence trajectories of Algorithms~\ref{alg:tall} and~\ref{alg:fat} against vanilla PGD in their respective regimes across three sensing ensembles. We fix the problem parameters to $(n, k, L, \sigma_z^2) = (480, 24, 32, 16)$, and set the measurement dimension to $m = 1920$ ($m/n = 4$) for the tall regime and $m = 120$ ($m/n = 0.25$) for the fat regime. 

\begin{figure}[!t]
    \centering
    \includegraphics[width=0.9\textwidth]{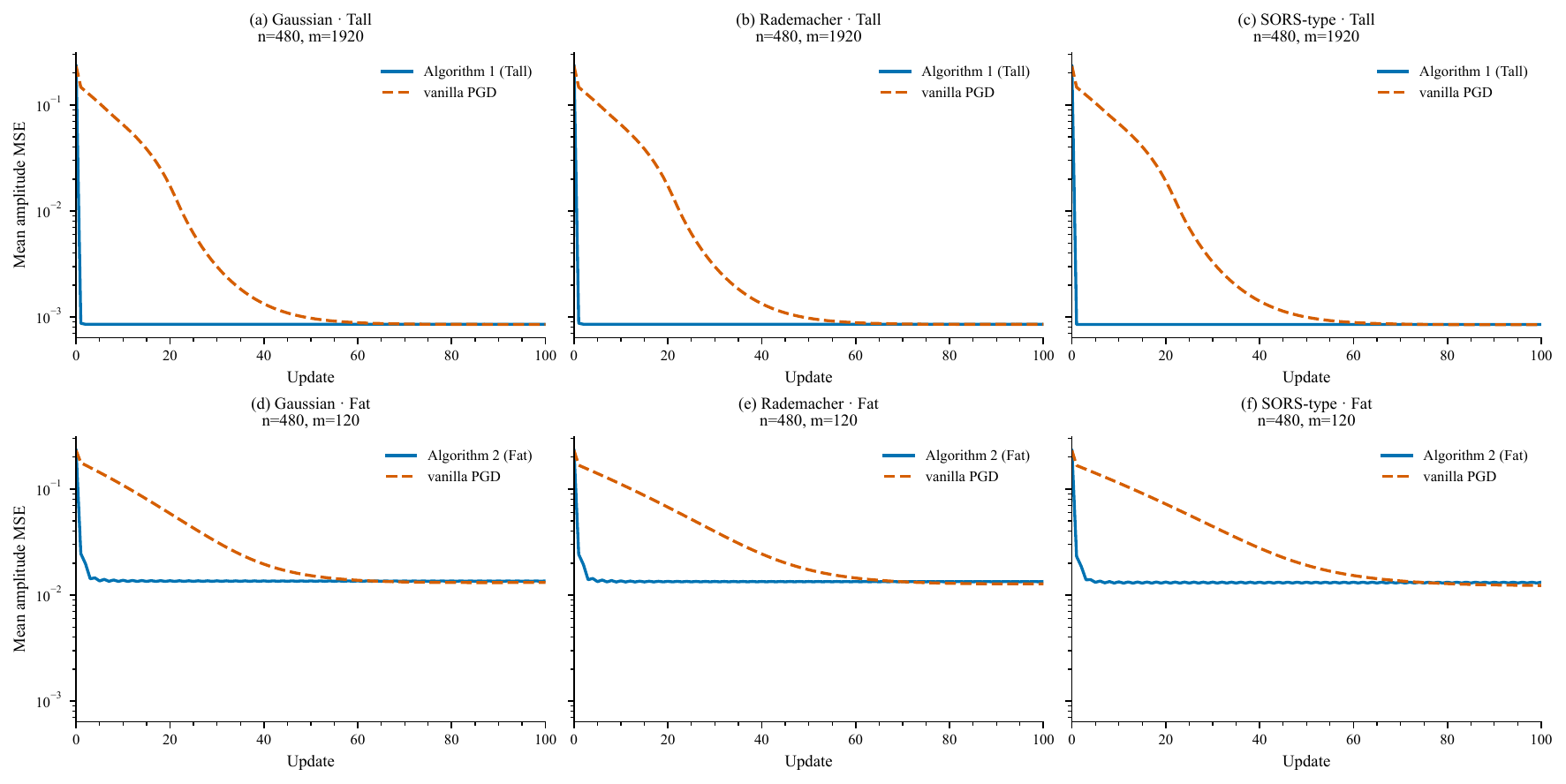}
    \caption{Convergence comparison under Gaussian, Rademacher, and SORS-type sensing. Columns correspond to the three sensing ensembles. The top row compares Algorithm~\ref{alg:tall} and PGD in the tall regime ($m=1920$), and the bottom row compares Algorithm~\ref{alg:fat} and PGD in the fat regime ($m=120$), with fixed parameters $(n,k,L,\sigma_z^2)=(480,24,32,16)$. Blue solid curves denote the proposed algorithms, and orange dashed curves denote tuned PGD. }
    \label{fig:optimization}
\end{figure}

As shown in Figure~\ref{fig:optimization}, Algorithms~\ref{alg:tall} and~\ref{alg:fat} drive the MSE to the steady-state floor within a few iterations in both regimes, whereas vanilla PGD converges much more slowly even with a tuned stepsize.
Interestingly, the convergence behaviors are nearly indistinguishable across all three sensing ensembles. Therefore, we expect that our fat-regime result extends to general sub-Gaussian matrices or even some structured sensing matrices. A theoretical justification is left for future work.

\subsection{Statistical Error Rates}

\begin{figure}[!t]
    \centering
    \includegraphics[width=\textwidth]{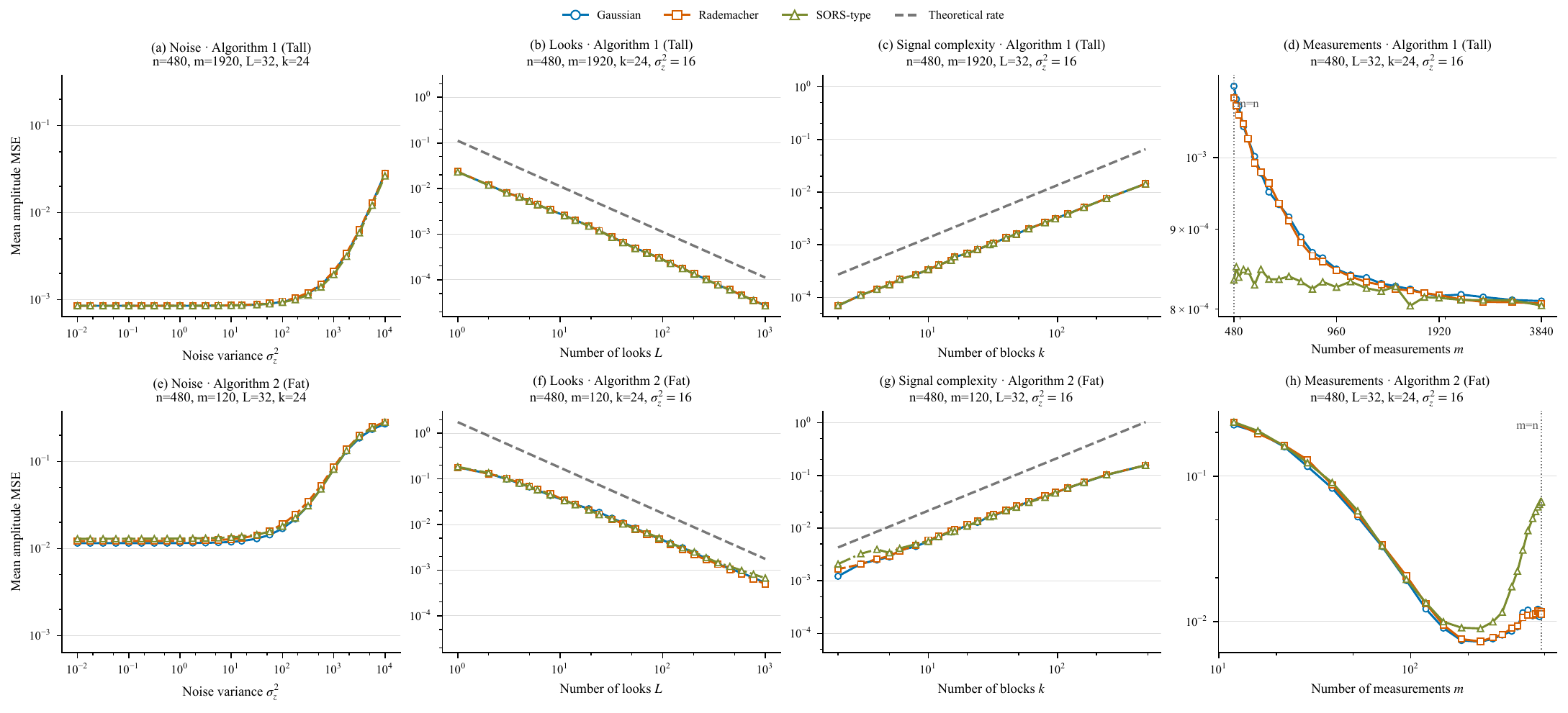}
    \caption{Dependence of reconstruction error on problem parameters across three matrix ensembles. The top and bottom rows show Algorithm~\ref{alg:tall} and Algorithm~\ref{alg:fat} respectively. Columns vary the additive-noise variance $\sigma_z^2$, number of looks $L$, number of signal blocks $k$, and measurements per look $m$. Gaussian, Rademacher, and SORS-type matrices are distinguished by color and marker. Unless varied, $(n,k,L,\sigma_z^2)=(480,24,32,16)$, with $m=1920$ in the top row and $m=120$ in the bottom row. Each point averages final-iteration amplitude MSE over four initializations and 100 independent trials.}
    \label{fig:parameter_sweeps}
\end{figure}

Our second experiment investigates how the steady-state estimation error scales with key problem parameters $(\sigma_z^2,L,k,m)$. Unless varied in the respective sweep, the baseline parameters are fixed to the same values as in Section~\ref{subsec:optimization}. Figure~\ref{fig:parameter_sweeps} summarizes the results, where the top and bottom rows correspond to Algorithm~\ref{alg:tall} in the tall regime and Algorithm~\ref{alg:fat} in the fat regime, respectively.

\emph{Dependence on $\sigma_z^2$.}
We first examine the impact of the additive noise variance $\sigma_z^2$ in Figures~\ref{fig:parameter_sweeps}(a) and~\ref{fig:parameter_sweeps}(e). In both regimes, the MSE remains flat at low noise levels and increases once $\sigma_z^2$ exceeds a regime-dependent threshold. These results are consistent with our statistical error rates that scale with $(m + \sigma_z^2)^2$ in the tall regime and $(n + \sigma_z^2)^2$ in the fat regime. 

\emph{Number of looks.}
Next, Figures~\ref{fig:parameter_sweeps}(b) and~\ref{fig:parameter_sweeps}(f) plot the estimation error against the number of looks $L$ under the independent-matrix model. Across both regimes and all sensing ensembles, the MSE decays at a $1/L$ rate (appearing as a slope of $-1$ on the log-log scale). As such, the empirical observations support the $O(1/L)$-dependence in our theoretical results. 

\emph{Signal complexity.}
Turning to the effective signal dimension $k$ in Figures~\ref{fig:parameter_sweeps}(c) and~\ref{fig:parameter_sweeps}(g), since the ambient dimension $n = 480$ is held fixed, the logarithmic factor $\log(en)$ remains constant and Theorems~\ref{thm:tall} and~\ref{thm:fat-gaussian} predict a linear $O(k)$ scaling of the MSE. Across both regimes and all three sensing ensembles, the empirical error closely follows this linear trend (slope $1$ on the log-log scale). 

\emph{Number of measurements.} 
Finally, Figures~\ref{fig:parameter_sweeps}(d) and~\ref{fig:parameter_sweeps}(h) study the effect of the measurement dimension $m$. In the tall regime, SORS-type matrices satisfy Assumption~\ref{assump:tall} (since $\bA_\ell^\top \bA_\ell = m\bI_n$) and exhibit a nearly flat curve. By contrast, Gaussian and Rademacher matrices may fail to satisfy Assumption~\ref{assump:tall} near $m = n$; as $m$ increases so that the assumption holds (Remark~\ref{rem:matrixAgram}), their error decreases and levels off, matching the $m$-independent $O\!\left(\frac{k\log(en)}{nL}\right)$ bound in Theorem~\ref{thm:tall} under $\sigma_z^2 \ll m$. In the fat regime, when $m \ll n$, all three ensembles follow the $O(1/m^2)$ scaling in Theorem~\ref{thm:fat-gaussian}, whereas as $m$ approaches $n$ and leaves the regime $m \le cn$ covered by our theory, the error increases across all matrices.

Overall, the empirical error rates match our minimax bounds within the theoretical regimes, with Rademacher and SORS-type matrices performing similarly to Gaussian matrices when $m \ll n$. Meanwhile, the degradation near $m = n$ highlights the remaining gap at moderate aspect ratios ($cn \le m \le Cn$), which we discuss further in Section~\ref{sec:conclusion}.

\section{Conclusion}\label{sec:conclusion}
In this paper, we propose preconditioned gradient descent algorithms for the signal estimation problems in multilook coherent imaging models with speckle noise, where the desired signal may live in a low-dimensional set in high dimensions. Under near-isometry tall sensing matrices (Assumption \ref{assump:tall}), or fat sensing matrices   satisfying a uniform covariance concentration bound (Assumption \ref{assump:fat1}) and a quasi-RIP condition (Assumption \ref{assump:fat}), our algorithms converge linearly from any initialization and achieve the minimax optimal estimation error rates (this is true at least under any tall matrices satisfying Assumption \ref{assump:tall} or under fat Gaussian matrices).

There are some open questions for future study. First, our numerical results in Figure \ref{fig:parameter_sweeps} suggest that our algorithms work well under Rademacher measurements and even some highly structured matrices. Yet our theoretical guarantees  for the fat regime  only cover the Gaussian matrices. Therefore, it is of interest to theoretically analyze the finite-sample performance of our algorithms under sub-Gaussian matrices or even some structured sensing matrices. We conjecture that our Assumptions \ref{assump:fat1}--\ref{assump:fat} are satisfied by sensing matrices with i.i.d. sub-Gaussian entries, and this can be shown by a concentration argument different from our Theorem \ref{thm:fat-gaussian}. On the other hand,   it might be substantially more challenging to analyze the SORS matrices, for instance, one might need to relax the deterministic assumptions first. Second,  under Gaussian matrices,   our results only cover the tall regime $m\ge Cn$ (for some large $C$) and the fat regime $m\le cn$ (for some small $c$), and as such it is open to develop gradient descent type algorithms that are minimax optimal in $cn\le m\le Cn$. Since the current preconditioners are tailored for tall or fat matrices, we believe that one may need to develop a different preconditioner which, ideally, smoothly bridges our fat preconditioner and tall preconditioner, and is cheap to compute as well. Finally, while this work is mainly of theoretical nature, we emphasize that there remain many practical problems worth further investigation,  e.g., the performance of the proposed algorithms in real applications and the practical implementation  of the projection onto $\cX$.

\subsubsection*{Acknowledgment}
The authors used ChatGPT Pro for routine calculation and assisting in some mathematical argument. All the AI-assisted arguments incorporated into the manuscript have been independently verified by the authors, who have carefully revised the material and take full responsibility for the results.

 \bibliographystyle{plainnat}
\bibliography{libr}

\newpage 

\appendix 

\bigskip
\bigskip

{\centering \huge \bf Appendix \par}

\section{(Population) Gradient}
\subsection{General Formulas}
\begin{lemma} \label{lem:generalformulas1}
 For a fixed   $\bs\in \cS$ we have
\begin{align} \label{grageneral1}
     [\nabla F(\bs)]_j=\frac1L\sum_{\ell=1}^L
 \{\ba_{\ell,j}^\top \bP_\ell[\bs]\ba_{\ell,j}
             -(\ba_{\ell,j}^\top \bP_\ell[\bs]\by_\ell)^2\},
\end{align}
Conditioning on $(\bA_\ell)_{\ell=1}^L$ and taking expectation over the randomness of $(\bw_\ell,\bz_\ell)_{\ell=1}^L$, $\gbar(\bs)=\E[\nabla F(\bs)]$ satisfies
\begin{align}
     \gbar(\bs)=\bM_{\cA}[\bs](\bs-\bs^\star),\qquad
 \bM_{\cA}[\bs]=\frac1L\sum_{\ell=1}^L
       \bigl(\bA_\ell^\top \bP_\ell[\bs]\bA_\ell\bigr)^{\odot2}.\label{condgrageneral}
\end{align}
\end{lemma}
\begin{proof}
For a scalar-/matrix-valued function $f$, write
\(
 Df(\bs)[\bh]
 :=
 \left.\frac{\mathrm d}{\mathrm dt}
 f(\bs+t\bh)\right|_{t=0}
\) 
for its directional derivative at $\bs$ along $\bh$.
Fix $\bs$ and $\bh$. We first establish
\begin{align}
     D\log\det\boldsymbol{\Sigma}_\ell[\bs][\bh]
 =\tr\bigl(\bP_\ell[\bs]\bB_\ell[\bh]\bigr),
 \qquad
 D\bP_\ell[\bs][\bh]
 =-\bP_\ell[\bs]\bB_\ell[\bh]\bP_\ell[\bs].\label{formula12}
\end{align}

For the first formula in (\ref{formula12}), the affine dependence of the covariance on $\bs$
and the identity
$\bP_\ell[\bs]=\boldsymbol{\Sigma}_\ell[\bs]^{-1}$ give
\begin{align}
 \boldsymbol{\Sigma}_\ell[\bs+t\bh]
 &=
 \boldsymbol{\Sigma}_\ell[\bs]+t\bB_\ell[\bh]=
 \boldsymbol{\Sigma}_\ell[\bs]^{1/2}
 \left[
 \bI_m+t\bP_\ell[\bs]^{1/2}
          \bB_\ell[\bh]\bP_\ell[\bs]^{1/2}
 \right]
 \boldsymbol{\Sigma}_\ell[\bs]^{1/2}. \nonumber
\end{align}
Let $\lambda_1,\ldots,\lambda_m$ be the eigenvalues of the symmetric matrix $\bP_\ell[\bs]^{1/2}\bB_\ell[\bh]\bP_\ell[\bs]^{1/2}$.
Note that for sufficiently small $|t|$, all $1+t\lambda_j$ are positive.
Hence, taking determinants and then logarithms yields $ \det\boldsymbol{\Sigma}_\ell[\bs+t\bh]
 =
 \det\boldsymbol{\Sigma}_\ell[\bs]
 \prod_{j=1}^m(1+t\lambda_j)$ and $\log\det\boldsymbol{\Sigma}_\ell[\bs+t\bh]
  =
 \log\det\boldsymbol{\Sigma}_\ell[\bs]
 +\sum_{j=1}^m\log(1+t\lambda_j)$ respectively. 
Since the $\lambda_j$ do not depend on $t$, differentiation at $t=0$ gives
\begin{align}
 D\log\det\boldsymbol{\Sigma}_\ell[\bs][\bh]
 &=
 \left.\sum_{j=1}^m
 \frac{\lambda_j}{1+t\lambda_j}\right|_{t=0}
 =\sum_{j=1}^m\lambda_j=
 \tr\bigl(
 \bP_\ell[\bs]^{1/2}\bB_\ell[\bh]\bP_\ell[\bs]^{1/2}
 \bigr)=
 \tr\bigl(\bP_\ell[\bs]\bB_\ell[\bh]\bigr). \nonumber
\end{align}

To show the second formula in (\ref{formula12}), we differentiate $\bI_m=\bm{\Sigma}_\ell[\bs]\bP_\ell[\bs]$ along direction $\bh$ to obtain 
\begin{align}
    \bm{0} = D\bm{\Sigma}_\ell[\bs][\bh]\bP_\ell[\bs] + \bm{\Sigma}_\ell[\bs]D\bP_\ell[\bs][\bh] = \bB_\ell[\bh]\bP_\ell[\bs] + \bm{\Sigma}_\ell[\bs]D\bP_\ell[\bs][\bh], 
\end{align}
then we multiply on the left by $\bP_\ell[\bs]$ to yield the equality.

Thus, let $\ba_{\ell,j}$ be the column $j$ of $\bA_\ell$, then the loss function $F(\bs)$ in (\ref{eq:likelihood}) satisfies  
\begin{align}
 DF(\bs)[\bh]&=\frac1L\sum_{\ell=1}^L
 \{\tr(\bP_\ell[\bs]\bB_\ell[\bh])-
          \by_\ell^\top \bP_\ell[\bs]\bB_\ell[\bh]\bP_\ell[\bs]\by_\ell\},
          \label{eq:directional-gradient}\\
 [\nabla F(\bs)]_j&=\frac1L\sum_{\ell=1}^L
 \{\ba_{\ell,j}^\top \bP_\ell[\bs]\ba_{\ell,j}
             -(\ba_{\ell,j}^\top \bP_\ell[\bs]\by_\ell)^2\},
             \label{eq:coordinate-gradient}
\end{align}
where we use $\bB_\ell[\be_j]=\ba_{\ell,j}\ba_{\ell,j}^\top$. (\ref{grageneral1}) follows.

To prove \eqref{condgrageneral}, in light of (\ref{yelldis}) we can replace $\by_\ell \by_\ell^\top$ in (\ref{eq:coordinate-gradient}) by
$\boldsymbol{\Sigma}_{\ell,\star}$, yielding
\begin{align*}
    &[\gbar(\bs)]_j=\E[\nabla F(\bs)]_j =\frac1L\sum_{\ell=1}^L
 \big\{\ba_{\ell,j}^\top \bP_\ell[\bs]\ba_{\ell,j}
             - \ba_{\ell,j}^\top \bP_\ell[\bs] \bm{\Sigma}_{\ell,*}\bP_\ell[\bs]\ba_{\ell,j}\big\}\\
    &= \frac1L\sum_{\ell=1}^L
   \ba_{\ell,j}^\top \bP_\ell[\bs] (\bm{\Sigma}_{\ell}[\bs]-\bm{\Sigma}_{\ell,*})\bP_\ell[\bs]\ba_{\ell,j} =\frac1L\sum_{\ell=1}^L
   \ba_{\ell,j}^\top \bP_\ell[\bs] \bB_\ell[\bs-\bs^\star]\bP_\ell[\bs]\ba_{\ell,j}.
\end{align*} 
Expanding
$\bB_\ell[\bs-\bs^\star]=\sum_{i=1}^n(s_i-s_i^\star)\ba_{\ell,i}\ba_{\ell,i}^\top$
 gives $[\gbar(\bs)]_j = \frac1L\sum_{\ell=1}^L \sum_{i=1}^n (s_i-s_i^\star)(\ba^\top_{\ell,j}\bP_{\ell}[\bs]\ba_{\ell,i})^2$,
which proves \eqref{condgrageneral}. 
\end{proof}
\subsection{Formulas for Tall Regime}

For a full-column-rank sensing matrix, define the reduced observation and
covariance by
\begin{equation}\label{eq:tall-reduction}
 \bu_\ell=(\bA_\ell^\top \bA_\ell)^{-1}\bA_\ell^\top \by_\ell,\qquad
 \bC_\ell[\bs]=\bD_{\bs}+\sigma_z^2(\bA_\ell^\top \bA_\ell)^{-1},\qquad \bQ_\ell[\bs]=\bC_\ell[\bs]^{-1}. 
\end{equation}  

\begin{lemma}\label{lem:tallformula}
    Under Assumption \ref{assump:tall}, we have 
\begin{gather} \label{jthgradient}
    [\nabla F(\bs)]_j = \frac{1}{L}\sum_{\ell=1}^L\big\{[\bQ_{\ell}[\bs]]_{jj} - ([\bQ_\ell[\bs]\bu_\ell]_j)^2\big\};\\
     \gbar(\bs)=\bM_{\cA}[\bs](\bs-\bs^\star),\qquad
 \bM_{\cA}[\bs]=\frac1L\sum_\ell \bQ_\ell[\bs]^{\odot2}.
 \label{eq:tall-mean}
\end{gather}
\end{lemma}
\begin{proof}We first prove (\ref{eq:tall-mean})  based on (\ref{eq:mean-identity}). Recall from (\ref{eq:covariance}) that 
\begin{align}
    \bP_\ell[\bs] = \bm{\Sigma}_\ell[\bs]^{-1},\qquad  \bm{\Sigma}_\ell[\bs]= \sigma_z^2\bI_m + \bA_\ell\bD_{\bs}\bA_\ell^
\top,\label{PSigmarecall}
\end{align}
and from (\ref{eq:tall-reduction}) that 
\begin{align}
    \bQ_{\ell}[\bs]= \bC_{\ell}[\bs]^{-1},\qquad \bC_{\ell}[\bs]=\bD_{\bs}+\sigma_z^2(\bA_\ell^\top\bA_\ell)^{-1}.\label{QCrecall}
\end{align}
It is enough to show 
\begin{align}\label{enough1}
    \bQ_{\ell}[\bs]= \bA_\ell^\top \bP_\ell[\bs]\bA_\ell,\qquad \forall \ell\in[L].
\end{align}
To establish \eqref{enough1}, fix $\ell\in[L]$ and use \eqref{PSigmarecall}-\eqref{QCrecall} to compute
\begin{align}
    \bm{\Sigma}_{\ell}[\bs]\bA_{\ell}(\bA_\ell^\top \bA_\ell)^{-1} &= \sigma_z^2 \bA_{\ell}(\bA_\ell^\top \bA_\ell)^{-1} +  \bA_\ell\bD_{\bs}\bA_\ell^
\top  \bA_{\ell}(\bA_\ell^\top \bA_\ell)^{-1} \\
& = \sigma_z^2 \bA_{\ell}(\bA_\ell^\top \bA_\ell)^{-1}  + \bA_\ell\bD_{\bs}= \bA_\ell \bC_\ell[\bs]. 
\end{align}
We then multiply $\bP_\ell[\bs]$ on the left and multiply $\bQ_{\ell}[\bs]$ on the right to obtain 
\[\bA_{\ell}(\bA_\ell^\top \bA_\ell)^{-1}\bQ_{\ell}[\bs]=\bP_\ell[\bs]\bA_\ell. \]
Further multiplying $\bA_\ell^\top$ on the left yields the desired (\ref{enough1}).

    We now prove (\ref{jthgradient}). Recall that we already established (\ref{eq:coordinate-gradient}) where $\ba_{\ell,j}$ denotes the $j$-th column of $\bA_\ell$. By (\ref{enough1}), we have 
\[\ba_{\ell,j}^\top\bP_\ell[\bs]\ba_{\ell,j}=[\bA_\ell^\top\bP_\ell[\bs]\bA_\ell]_{jj} =[\bQ_\ell[\bs]]_{jj},\]
and therefore we reach 
\[[\nabla F(\bs)]_j = \frac{1}{L}\sum_{\ell=1}^L \big\{[\bQ_\ell[\bs]]_{jj} - (\ba_{\ell,j}^\top \bP_\ell[\bs]\by_\ell)^2\big\}.\]
As such,  (to establish  (\ref{jthgradient})) all that remains is to show 
\begin{align}
    \label{enough22}
    [\bQ_\ell[\bs]\bu_\ell]_j = \ba_{\ell,j}^\top\bP_\ell[\bs]\by_\ell.
\end{align}
To this end, in view of (\ref{PSigmarecall})--(\ref{QCrecall}) we compute
\[(\bA_\ell^\top\bA_\ell)^{-1} \bA_\ell^\top \bm{\Sigma}_\ell[\bs] =\sigma_z^2 (\bA_\ell^\top\bA_\ell)^{-1} \bA_\ell^\top + \bD_{\bs}\bA_\ell^\top =\bC_{\ell}[\bs]\bA_\ell^\top.\]
We multiply $\bQ_\ell[\bs]$ on the left and multiply $\bP_{\ell}[\bs]$ on the right to reach 
\[\bQ_{\ell}[\bs](\bA_\ell^\top\bA_\ell)^{-1}\bA_\ell^\top = \bA_\ell^\top\bP_\ell[\bs].\]
Further multiplying $\by_\ell$ on the right yields 
\[\bQ_{\ell}[\bs]\bu_\ell = \bA_\ell^\top\bP_\ell[\bs] \by_\ell,\]
which implies (\ref{enough22}). 
\end{proof}

\section{Proof of Theorem~\ref{thm:tall} (Convergence under Tall Matrices)}
\label{sec:tall-proof}

We fix an arbitrary collection of sensing matrices satisfying
Assumption~\ref{assump:tall}, together with the true signal $\bx^\star\in\cX$.
Our goal is to establish the following \emph{restricted approximate invertibility
condition} (RAIC), uniformly over $\bs,\bs'\in\cS$:
\begin{align}
 &|\langle \bs'-\bs^\star,\bs-\bs^\star-\bH_{\bs}\nabla F(\bs)\rangle|
 \le\tfrac14\|\bs'-\bs^\star\|_2\|\bs-\bs^\star\|_2 \nonumber\\
 &\quad+C\left(1+\frac{\sigma_z^2}{m}\right)
 \sqrt{\frac{k\log(en)}{L}}\|\bs'-\bs^\star\|_2 +\frac{C(1+\sigma_z^2/m)^2k\log(en)}{L},
 \qquad\forall\bs,\bs'\in\cS.
 \label{eq:tall-raic}
\end{align}
 Conditioning on $(\bA_\ell)_{\ell=1}^L$ and using the randomness of $(\bw_\ell,\bz_\ell)_{\ell=1}^L$, the population gradient has been established in Lemma \ref{lem:tallformula}. Based on this, we start with the decomposition 
 \begin{align}\nonumber
     &|\langle \bs'-\bs^\star,\bs-\bs^\star-\bH_{\bs}\nabla F(\bs)\rangle|\\&\le |\langle \bs'-\bs^\star,\bs-\bs^\star-\bH_{\bs}\gbar(\bs)\rangle| \label{tall-popu}\\ \label{tall-concen}
     & + |\langle \bs'-\bs^\star,\bH_{\bs}[\gbar(\bs)-\nabla F(\bs)]\rangle|,
 \end{align}
 where, in terms of the noise randomness,  (\ref{tall-popu}) denotes a population deviation term and will be bounded in Appendix \ref{app:tall-popu}, whereas the concentration error term (\ref{tall-concen}) will be controlled in Appendix \ref{app:concentall}.

\subsection{Consequences of Assumption \ref{assump:tall}}
We first establish some useful consequences of Assumption \ref{assump:tall}.
 We set $\delta_{\rm gr}=\frac{1}{64}$ and define the perturbation
\begin{align}
    \boldsymbol{\Delta}_\ell:=\sigma_z^2\left[
 (\bA_\ell^\top \bA_\ell)^{-1}-\frac1m\bI_n\right].\label{Deltaelldefine}
\end{align}  By Assumption~\ref{assump:tall}, for any $\ell\in[L]$ we have
\[\lambda_{\min}\bigg(\frac{\bA_\ell^\top \bA_\ell}{m}\bigg)\ge 1- \bigg\|\bI_n - 
\frac{\bA_\ell^\top\bA_\ell}{m}\bigg\|_{\op} \ge 1-\delta_{\rm gr},\]
and therefore
\begin{align}\nonumber 
    \| \boldsymbol{\Delta}_\ell\|_{\op}&\le \sigma_z^2 \|(\bA_\ell^\top\bA_\ell)^{-1}\|_{\op}\bigg\|\bI_n - \frac{\bA_\ell^\top \bA_\ell}{m}\bigg\|_{\op}\\
    &= \frac{\sigma_z^2}{m\lambda_{\min}(\bA_\ell^\top\bA_\ell/m)}\bigg\|\bI_n - \frac{\bA_\ell^\top \bA_\ell}{m}\bigg\|_{\op} \le \frac{\delta_{\mathrm{gr}}}{1-\delta_{\mathrm{gr}}}\frac{\sigma_z^2}{m}=\frac{1}{63}\frac{\sigma_z^2}{m}. \label{deltaellbound} 
\end{align}
Moreover, for any $\bs\in [x_{\min}^2,x_{\max}^2]^n$ we have
\begin{align}\label{Cellopbound}
    \|\bC_{\ell}[\bs] \|_{\op}\le \|\bD_{\bs}\|_{\op}+ \sigma_z^2\|(\bA_\ell^\top \bA_\ell)^{-1}\|_{\op} \le x_{\max}^2 + \frac{\sigma_z^2}{m(1-\delta_{\rm gr})}\le 2\left(x_{\max}^2 + \frac{\sigma_z^2}{m}\right). 
\end{align}

We now control $\|\bD_{\bs+(\sigma_z^2/m)\one}\bQ_\ell[\bs]-\bI_n\|_{\op}$ uniformly over $\bs\in[x_{\min}^2,x_{\max}^2]^n$ for the fixed designs satisfying Assumption~\ref{assump:tall}. Noting that $\bD_{\bs+(\sigma_z^2/m)\one}\bQ_\ell[\bs]
 =\big(\bI_n+\boldsymbol{\Delta}_\ell
             \bD_{\bs+(\sigma_z^2/m)\one}^{-1}\big)^{-1}$, we can write 
    \begin{align}
        \bD_{\bs+(\sigma_z^2/m)\one}\bQ_\ell[\bs]-\bI_n =-\big(\bI_n+\boldsymbol{\Delta}_\ell
             \bD_{\bs+(\sigma_z^2/m)\one}^{-1}\big)^{-1} \boldsymbol{\Delta}_\ell
             \bD_{\bs+(\sigma_z^2/m)\one}^{-1}.\label{exp21}
    \end{align}
    Next, for any $\bs\in [x_{\min}^2,x_{\max}^2]^n$, we have $\|\bD_{\bs+(\sigma_z^2/m)\one}^{-1}\|_{\op}\le (x_{\min}^2+\frac{\sigma_z^2}{m})^{-1} \le \frac{m}{\sigma_z^2}$, and combining with (\ref{deltaellbound}) we obtain  
    \[\|\boldsymbol{\Delta}_\ell
             \bD_{\bs+(\sigma_z^2/m)\one}^{-1}\|_{\op}\le \|\boldsymbol{\Delta}_\ell\|_{\op}\|              \bD_{\bs+(\sigma_z^2/m)\one}^{-1}\|_{\op}\le \frac{\delta_{\rm gr}}{1-\delta_{\rm gr}}\]
    Continuing from (\ref{exp21}), we then obtain 
    \begin{align}\nonumber 
        \big\| \bD_{\bs+(\sigma_z^2/m)\one}\bQ_\ell[\bs]-\bI_n \big\|_{\op}&\le \big\|\big(\bI_n+\boldsymbol{\Delta}_\ell
             \bD_{\bs+(\sigma_z^2/m)\one}^{-1}\big)^{-1}\big\|_{\op}\big\|\boldsymbol{\Delta}_\ell
             \bD_{\bs+(\sigma_z^2/m)\one}^{-1}\big\|_{\op}\\
             &\le \frac{1}{1-\frac{\delta_{\rm gr}}{1-\delta_{\rm gr}}} \frac{\delta_{\rm gr}}{1-\delta_{\rm gr}}= \frac{\delta_{\mathrm{gr}}}{1-2\delta_{\mathrm{gr}}}.\label{eq:tall-R}
    \end{align}

\subsection{Population Deviation}\label{app:tall-popu}
Note that multiplication by $\bH_{\bs}=\bD_{\bs+(\sigma_z^2/m)\one}^{\,2}$ scales row $j$ of the mean operator $\bM_{\cA}[\bs]$ by $(s_j+\sigma_z^2/m)^2$. Combining this observation with (\ref{eq:tall-mean}), we obtain 
\begin{equation}\label{eq:tall-normalized-mean}
 \bH_{\bs}\bM_{\cA}[\bs]=\frac1L\sum_{\ell=1}^L
 \left(\bD_{\bs+(\sigma_z^2/m)\one}\bQ_\ell[\bs]\right)^{\odot2}.
\end{equation}
We note a useful inequality from Lemma \ref{lem:Jodot2}:
\begin{align}
    \|\bJ^{\odot2}\|_{\op}\le\|\bJ\|_{\op}^2,\qquad \forall \bJ\in \mathbb{R}^{n\times n}.\label{Jodot2bound}
\end{align}  Since
$(\bI_n+\bJ)^{\odot2}=\bI_n+2\bD_{\dvec(\bJ)}+\bJ^{\odot2}$ (where $\dvec$ denotes the diagonal vector), we use (\ref{eq:tall-normalized-mean}) to write 
\begin{align}&
    \bH_{\bs}\bM_{\cA}[\bs] - \bI_n  = \frac1L\sum_{\ell=1}^L\bigg(
 \left(\bD_{\bs+(\sigma_z^2/m)\one}\bQ_\ell[\bs]\right)^{\odot2} -\bI_n\bigg)\\
 & = \frac1L\sum_{\ell=1}^L \bigg(2\bD_{\dvec(\bD_{\bs+(\sigma_z^2/m)\one}\bQ_\ell[\bs]-\bI_n)}+ (\bD_{\bs+(\sigma_z^2/m)\one}\bQ_\ell[\bs]-\bI_n)^{\odot2}\bigg).
\end{align}
Using triangle inequality, (\ref{Jodot2bound}) and (\ref{eq:tall-R}), we obtain the following bound that holds uniformly for all $\bs\in[x_{\min}^2,x_{\max}^2]^n$: 
 \begin{align}
 &\|\bH_{\bs}\bM_{\cA}[\bs]-\bI_n\|_{\op}
 \\& \le \frac{1}{L}\sum_{\ell=1}^L \bigg(2\big\|\bD_{\bs+(\sigma_z^2/m)\one}\bQ_\ell[\bs]-\bI_n\big\|_{\op}+\big\|\bD_{\bs+(\sigma_z^2/m)\one}\bQ_\ell[\bs]-\bI_n\big\|_{\op}^2\bigg)\\
 &\le \frac{2\delta_{\mathrm{gr}}}{1-2\delta_{\mathrm{gr}}}+\bigg(\frac{\delta_{\mathrm{gr}}}{1-2\delta_{\mathrm{gr}}}\bigg)^2 < \frac{1}{8}.
 \label{eq:tall-ambient-mean}
 \end{align}   
 We now combine (\ref{eq:tall-mean}) and (\ref{eq:tall-ambient-mean}) to reach 
\begin{equation}\label{eq:tall-mean-raic}
 |\langle \bh,\bs-\bs^\star-\bH_{\bs}\gbar(\bs)\rangle|
 \le\tfrac18\|\bh\|_2\|\bs-\bs^\star\|_2,
 \qquad\forall\bs\in[x_{\min}^2,x_{\max}^2]^n,\ \bh\in\R^n.
\end{equation}

\subsection{Concentration Error}\label{app:concentall}
We define the concentration error of the gradient from the population gradient as 
\[
 \bZ(\bs):=\bH_{\bs}\bigl[\nabla F(\bs)-\gbar(\bs)\bigr].
\]
Then it remains to bound (\ref{tall-concen}), which can be written as $|\langle \bs'-\bs^\star,\bZ(\bs)\rangle|$.
 We accomplish this goal by using Hanson-Wright inequality and a covering argument in the following.


\begin{lemma}[Uniform tall gradient fluctuation]\label{prop:tall-noise} 
For the fixed sensing matrices satisfying Assumption~\ref{assump:tall},
with probability at least $1-C(en)^{-3}$ over
$(\bw_\ell,\bz_\ell)_{\ell=1}^L$, we have
\begin{align}
 |\langle \bs'-\bs^\star,\bZ(\bs)\rangle|
 &\le C\left(1+\frac{\sigma_z^2}{m}\right)
 \sqrt{\frac{k\log(en)}{L}}\|\bs'-\bs^\star\|_2 \nonumber\\
 &+\frac{C(1+\sigma_z^2/m)^2k\log(en)}{L}
 \qquad\forall\bs,\bs'\in\cS.
 \label{eq:tall-continuous-noise}
\end{align}
\end{lemma}
\begin{proof}  Conditioning on $(\bA_\ell)_{\ell=1}^L$ and using the randomness of $(\bw_\ell,\bz_\ell)_{\ell=1}^L$, some algebra yields 
\begin{align}
    &\langle \bs'-\bs^\star, \bZ(\bs) \rangle = \big\langle \bH_{\bs}(\bs'-\bs^\star), \nabla F(\bs)- \mathbb{E}[ \nabla F(\bs) ]\big\rangle\\
    & = - \frac{1}{L}\sum_{\ell=1}^L \bigg\langle  \bH_{\bs}(\bs'-\bs^\star),  [\bQ_\ell[\bs]\bu_\ell]^{\odot 2}  - \mathbb{E}\big[[\bQ_\ell[\bs]\bu_\ell]^{\odot 2}  \big]\bigg\rangle\\
    & = -\frac{1}{L}\sum_{\ell=1}^L \bigg( \bu_\ell^\top \bQ_\ell[\bs]\bD_{\bH_{\bs}(\bs'-\bs^\star)}\bQ_\ell[\bs] \bu_\ell - \mathbb{E}\bigg[\bu_\ell^\top \bQ_\ell[\bs]\bD_{\bH_{\bs}(\bs'-\bs^\star)}\bQ_\ell[\bs] \bu_\ell\bigg]\bigg). \label{expandZsterm}
\end{align}

We now identify the distribution of $\bu_\ell.$ In view of 
\[\bu_\ell = (\bA_\ell^\top \bA_\ell)^{-1}\bA_\ell^\top \by_\ell = \diag(\bx^\star) \bw_\ell +  (\bA_\ell^\top \bA_\ell)^{-1}\bA_\ell^\top  \bz_\ell,\]
we have that $\bu_\ell$ is a zero-mean Gaussian vector with covariance 
\[\diag((\bx^\star)^{\odot 2}) +\sigma_z^2 (\bA_\ell^\top \bA_\ell)^{-1} = \bC_{\ell}[\bs^\star] :=\bC_{\ell,\star}.\]
As such, conditioning on $(\bA_{\ell})_{\ell=1}^L$ we can write 
\[\bu_\ell=\bC_{\ell,\star}^{1/2}\boldsymbol{\xi}_\ell,\quad \textrm{where~~}(\boldsymbol{\xi}_\ell)_{\ell=1}^L\stackrel{iid}{\sim} N(0,\bI_n),\]
which then gives 
\[\bu_\ell^\top \bQ_\ell[\bs]\bD_{\bH_{\bs}(\bs'-\bs^\star)}\bQ_\ell[\bs] \bu_\ell = \boldsymbol{\xi}_\ell^\top \bC_{\ell,\star}^{1/2} \bQ_\ell[\bs]\bD_{\bs+(\sigma_z^2/m)\one} \bD_{\bs'-\bs^\star}\bD_{\bs+(\sigma_z^2/m)\one}\bQ_\ell[\bs] \bC_{\ell,\star}^{1/2}\boldsymbol{\xi}_\ell.\]
We now introduce 
\begin{equation}
 \bN_\ell[\bs,\bs'-\bs^\star]:
 =\bC_{\ell,\star}^{1/2}\bQ_\ell[\bs]
 \bD_{\bs+(\sigma_z^2/m)\one} \bD_{\bs'-\bs^\star}\bD_{\bs+(\sigma_z^2/m)\one}
 \bQ_\ell[\bs]\bC_{\ell,\star}^{1/2},
\end{equation}
then (\ref{expandZsterm}) can be written as
\begin{equation}\label{eq:tall-noise-representation}
 \langle \bs'-\bs^\star,\bZ(\bs)\rangle
 =-\frac1L\sum_{\ell=1}^L
 \{\boldsymbol{\xi}_\ell^\top \bN_\ell[\bs,\bs'-\bs^\star]\boldsymbol{\xi}_\ell
       -\tr \bN_\ell[\bs,\bs'-\bs^\star]\}. 
\end{equation} 
For these fixed designs, \eqref{Cellopbound} and \eqref{eq:tall-R} give
 \begin{align}
 \|\bC_{\ell,\star}\|_{\op}
 \le2(x_{\max}^2+\sigma_z^2/m),\quad 
 \|\bD_{\bs+(\sigma_z^2/m)\one}\bQ_\ell[\bs]\|_{\op}
 \le2.
 \end{align}
Thus we have  
 \begin{gather*}
 \|\bN_\ell[\bs,\bs'-\bs^\star]\|_{\Fr}\le \|\bC_{\ell,\star}\|_{\op}\|\bD_{\bs+(\sigma_z^2/m)\one}
 \bQ_\ell[\bs]\|_{\op}^2 \|\bD_{\bs'-\bs^\star}\|_{\Fr}  
 \le C\left(1+\frac{\sigma_z^2}{m}\right)\|\bs'-\bs^\star\|_2, 
 \\
 \|\bN_\ell[\bs,\bs'-\bs^\star]\|_{\op}
 \le \|\bC_{\ell,\star}\|_{\op}\|\bD_{\bs+(\sigma_z^2/m)\one}
 \bQ_\ell[\bs]\|_{\op}^2 \|\bD_{\bs'-\bs^\star}\|_{\op} \le C\left(1+\frac{\sigma_z^2}{m}\right)^2,
 \end{gather*} 
where we use $\|\bD_{\bs'-\bs^\star}\|_{\op}\le \|\bs'-\bs^\star\|_\infty\le x_{\max}^2 \le x_{\max}^2+\sigma_z^2/m$.

For fixed $\bs,\bs'\in\cS$, we stack the Gaussian vectors and define the
block-diagonal matrix
\begin{align}
 \boldsymbol{\xi}
 &:=
 (\boldsymbol{\xi}_1^\top,\ldots,
  \boldsymbol{\xi}_L^\top)^\top\in\R^{nL},\quad 
 \bT
 :=
 \frac1L\operatorname{blkdiag}\bigl(
 \bN_1[\bs,\bs'-\bs^\star],\ldots,
 \bN_L[\bs,\bs'-\bs^\star]\bigr), \nonumber
\end{align}
where $\operatorname{blkdiag}$ denotes the block-diagonal matrix
with the indicated blocks.
Conditional on the designs, $\boldsymbol{\xi}\sim N(0,\bI_{nL})$,
and $\bT$ is deterministic and symmetric.
By \eqref{eq:tall-noise-representation},
\[
 \langle \bs'-\bs^\star,\bZ(\bs)\rangle
 =
 -\bigl(\boldsymbol{\xi}^\top\bT\boldsymbol{\xi}-\tr\bT\bigr).
\]
The block-diagonal structure and the preceding bounds give
 \begin{gather}
 \|\bT\|_{\Fr}
 =
 \frac1L\left(
 \sum_{\ell=1}^L
 \|\bN_\ell[\bs,\bs'-\bs^\star]\|_{\Fr}^2
 \right)^{1/2}\le
 \frac{C(1+\sigma_z^2/m)}{\sqrt L}
 \|\bs'-\bs^\star\|_2,\\
 \|\bT\|_{\op}
 =
 \frac1L\max_{\ell\le L}
 \|\bN_\ell[\bs,\bs'-\bs^\star]\|_{\op}\le
 \frac{C(1+\sigma_z^2/m)^2}{L}.
\end{gather}
Applying Lemma~\ref{lem:quadratic} conditionally on the designs
therefore gives, for every $v\ge1$,
 \begin{align}\label{eq:tall-pointwise-noise}
 |\langle \bs'-\bs^\star,\bZ(\bs)\rangle|
 \le
 C\left(1+\frac{\sigma_z^2}{m}\right)
 \|\bs'-\bs^\star\|_2\sqrt{\frac vL} +
 C\left(1+\frac{\sigma_z^2}{m}\right)^2
 \frac vL,
 \end{align} 
except with conditional probability at most $2e^{-v}$.

For a deterministic radius $0<\delta_{\mathrm t}<1$, to be specified in Appendix~\ref{app:tall-interpolation},
we choose an internal Euclidean net $\cT\subset\cS$ with
\(
 |\cT|\le\big(\frac{B_0n^p}{\delta_{\mathrm t}}\big)^k
\)
by \eqref{eq:s-entropy}.
We apply \eqref{eq:tall-pointwise-noise} to each pair $(\bt,\bt')\in\cT\times\cT$ with
\(
 v=5k\log\big(\frac{B_0n^p}{\delta_{\mathrm t}}\big).\)
Since $B_0\ge4$, $p\ge1$, $k\ge1$ and $0<\delta_{\mathrm t}<1$, we have
\(
 k\log\big(\frac{B_0n^p}{\delta_{\mathrm t}}\big)\ge\log(en).\) 
A union bound over $\cT\times\cT$ therefore has failure probability at most
\(
 2|\cT|^2e^{-v}
 \le2\big(\frac{B_0n^p}{\delta_{\mathrm t}}\big)^{-3k}
 \le2(en)^{-3},\)
and yields
\begin{align}
 |\langle \bt'-\bs^\star,\bZ(\bt)\rangle|
 &\le C\left(1+\frac{\sigma_z^2}{m}\right)
 \sqrt{\frac{k\log(B_0n^p/\delta_{\mathrm t})}{L}}
 \|\bt'-\bs^\star\|_2 \nonumber\\
 &+\frac{C(1+\sigma_z^2/m)^2}{L}
 k\log(B_0n^p/\delta_{\mathrm t})
 \qquad\forall\bt,\bt'\in\cT.
 \label{eq:tall-net-noise}
\end{align}

Appendix~\ref{app:tall-interpolation} specifies
$\delta_{\mathrm t}$ and extends \eqref{eq:tall-net-noise}
from $\cT\times\cT$ to $\cS\times\cS$.
The extension and the entropy estimate established there yield
\eqref{eq:tall-continuous-noise}, with total conditional failure
probability at most $C(en)^{-3}$. 
\end{proof}

We are now in a position to complete the proof of Theorem~\ref{thm:tall}. 
\begin{proof}[Proof of Theorem~\ref{thm:tall}]
 Substituting
Equations~\eqref{eq:tall-mean-raic} and \eqref{eq:tall-continuous-noise} into (\ref{tall-popu})--(\ref{tall-concen}) 
give \eqref{eq:tall-raic}. The proof is then complete based on the discussion in Section \ref{sec:overtall}. 
\end{proof}


\subsection{Extending the Covering Bound}
\label{app:tall-interpolation}
 
We complete the extension step in Lemma~\ref{prop:tall-noise}.
For the fixed designs satisfying Assumption~\ref{assump:tall}, we put
\(
 \bV_\ell=\bu_\ell \bu_\ell^\top-\bC_{\ell,\star}.
\)
Taking the diagonal in the centered version of \eqref{jthgradient}
gives the exact formula 
\begin{equation}\label{eq:tall-noise-map}
 \bZ(\bs)=-\frac1L\sum_\ell
 \dvec\!\left(
 \bD_{\bs+(\sigma_z^2/m)\one}\bQ_\ell[\bs]\bV_\ell
 \left(\bD_{\bs+(\sigma_z^2/m)\one}\bQ_\ell[\bs]\right)^\top
 \right),
\end{equation}
where $\dvec(\bM)$ is the vector of diagonal entries of $\bM$.
By (\ref{Deltaelldefine}) we can write $\bC_\ell[\bs]=\bD_{\bs+\frac{\sigma_z^2}{m}\one}+\bm{\Delta}_\ell$, then using (\ref{deltaellbound})
   we obtain 
\[\bC_\ell[\bs]\succeq\bigg(x_{\min}^2 + \frac{\sigma_z^2}{m}-\|\bm{\Delta}_\ell\|_{\op}\bigg)\bI_n\succeq\left(x_{\min}^2+\frac{62\sigma_z^2}{63m}\right)\bI_n
\succeq\frac{62}{63}\left(x_{\min}^2+\frac{\sigma_z^2}{m}\right)\bI_n.\]

We next control the variation of
$\bD_{\bs+(\sigma_z^2/m)\one}\bQ_\ell[\bs]$.
Recall that
\(
 \bC_\ell[\bs]
 =
 \bD_{\bs+(\sigma_z^2/m)\one}
 +\boldsymbol{\Delta}_\ell,
 ~
 \bQ_\ell[\bs]=\bC_\ell[\bs]^{-1},
\)
where $\boldsymbol{\Delta}_\ell$ is independent of $\bs$.
Hence
$\bC_\ell[\bt]-\bC_\ell[\bs]=-\bD_{\bs-\bt}$.
The identity for the difference of two inverses gives
 \begin{align}
 \bQ_\ell[\bs]-\bQ_\ell[\bt]
 =
 \bQ_\ell[\bs]
 \bigl(\bC_\ell[\bt]-\bC_\ell[\bs]\bigr)
 \bQ_\ell[\bt]=
 -\bQ_\ell[\bs]\bD_{\bs-\bt}\bQ_\ell[\bt].\label{above11}
 \end{align}

To control the product with the diagonal factor, we use
$\bC_\ell[\bs]\bQ_\ell[\bs]=\bI_n$ to write
\(
 \bD_{\bs+(\sigma_z^2/m)\one}\bQ_\ell[\bs]
 =
 \bI_n-\boldsymbol{\Delta}_\ell\bQ_\ell[\bs].
\) 
Subtracting this identity at $\bs$ and $\bt$, and then applying
(\ref{above11}), yields
\begin{align}
 \bD_{\bs+(\sigma_z^2/m)\one}\bQ_\ell[\bs]
 -
 \bD_{\bt+(\sigma_z^2/m)\one}\bQ_\ell[\bt]&=
 -\boldsymbol{\Delta}_\ell
 \bigl(\bQ_\ell[\bs]-\bQ_\ell[\bt]\bigr)=
 \boldsymbol{\Delta}_\ell
 \bQ_\ell[\bs]\bD_{\bs-\bt}\bQ_\ell[\bt]. \nonumber
\end{align}

The preceding lower bound on the covariance matrices implies
\[
 \max\left\{
 \|\bQ_\ell[\bs]\|_{\op},
 \|\bQ_\ell[\bt]\|_{\op}
 \right\}
 \le
 \frac{2}{x_{\min}^2+\sigma_z^2/m}.
\]
Combining this with
$\|\boldsymbol{\Delta}_\ell\|_{\op}\le\sigma_z^2/(63m)$
and
$\|\bD_{\bs-\bt}\|_{\op}=\|\bs-\bt\|_\infty$,
we obtain
\begin{align}
 &\left\|
 \bD_{\bs+(\sigma_z^2/m)\one}\bQ_\ell[\bs]
 -
 \bD_{\bt+(\sigma_z^2/m)\one}\bQ_\ell[\bt]
 \right\|_{\op}
 \notag\\
 &\le
 \|\boldsymbol{\Delta}_\ell\|_{\op}
 \|\bQ_\ell[\bs]\|_{\op}
 \|\bD_{\bs-\bt}\|_{\op}
 \|\bQ_\ell[\bt]\|_{\op}
 \notag\\
 &\le
 \frac{4}{63}
 \frac{\sigma_z^2/m}
      {(x_{\min}^2+\sigma_z^2/m)^2}
 \|\bs-\bt\|_\infty
 \notag\\
 &\le
 \frac{C}{1+\sigma_z^2/m}
 \|\bs-\bt\|_2.
\end{align}
The last inequality uses $x_{\min}^2+\sigma_z^2/m \ge c[1+\sigma_z^2/m]$,
$\sigma_z^2/m\le x_{\min}^2+\sigma_z^2/m$
and $\|\bs-\bt\|_\infty\le\|\bs-\bt\|_2$.

Write $\bu_\ell=\bC_{\ell,\star}^{1/2}\boldsymbol{\xi}_\ell$. Apply
Lemma \ref{lem:chisquare} with its local tail parameter $v=3\log(en)$.
Since $L\ge1$ and $\log(en)\le n$, with failure probability at most
$2(en)^{-3}$ we have
\[
 \frac1L\sum_{\ell=1}^L\|\boldsymbol{\xi}_\ell\|_2^2
 \le C\left(n+\frac{3\log(en)}{L}\right)\le Cn.
\]
Consequently,
\begin{align}
 \frac1L\sum_\ell\|\bV_\ell\|_{\Fr}
 &\le C\left(1+\frac{\sigma_z^2}{m}\right)
 \left(\frac1L\sum_\ell\|\boldsymbol{\xi}_\ell\|_2^2+\sqrt n\right)\le C\left(1+\frac{\sigma_z^2}{m}\right)n.
 \label{eq:tall-V-size}
\end{align}
Here $\|\bu_\ell \bu_\ell^\top\|_{\Fr}=\|\bu_\ell\|_2^2
\le2(x_{\max}^2+\sigma_z^2/m)\|\boldsymbol{\xi}_\ell\|_2^2$ and
$\|\bC_{\ell,\star}\|_{\Fr}\le2(x_{\max}^2+\sigma_z^2/m)\sqrt n$.
Since $\|\dvec(\bM)\|_2\le\|\bM\|_{\Fr}$ and
$\sup_{\bs}\|\bD_{\bs+(\sigma_z^2/m)\one}\bQ_\ell[\bs]\|_{\op}\le2$, equations
\eqref{eq:tall-noise-map}--\eqref{eq:tall-V-size} give
\begin{align}
    \sup_{\bs}\|\bZ(\bs)\|_2\le C(1+\sigma_z^2/m)n.\label{defer1}
\end{align}
For the increment, expand for each $\ell$:
\begin{align}
 &\bD_{\bs+(\sigma_z^2/m)\one}\bQ_\ell[\bs]\bV_\ell
   \left(\bD_{\bs+(\sigma_z^2/m)\one}\bQ_\ell[\bs]\right)^\top \nonumber\\
 &\quad-\bD_{\bt+(\sigma_z^2/m)\one}\bQ_\ell[\bt]\bV_\ell
   \left(\bD_{\bt+(\sigma_z^2/m)\one}\bQ_\ell[\bt]\right)^\top \nonumber\\
 &=\left(\bD_{\bs+(\sigma_z^2/m)\one}\bQ_\ell[\bs]
        -\bD_{\bt+(\sigma_z^2/m)\one}\bQ_\ell[\bt]\right)\cdot\bV_\ell
   \left(\bD_{\bs+(\sigma_z^2/m)\one}\bQ_\ell[\bs]\right)^\top \nonumber\\
 &\quad+\bD_{\bt+(\sigma_z^2/m)\one}\bQ_\ell[\bt]\bV_\ell\cdot\left(\bD_{\bs+(\sigma_z^2/m)\one}\bQ_\ell[\bs]
              -\bD_{\bt+(\sigma_z^2/m)\one}\bQ_\ell[\bt]\right)^\top. \nonumber
\end{align}
The same estimates yield
\begin{align}
    \|\bZ(\bs)-\bZ(\bt)\|_2
 \le Cn\|\bs-\bt\|_2.\label{defer2}
\end{align}
Here the fixed bound
$(x_{\max}^2+\sigma_z^2/m)/(x_{\min}^2+\sigma_z^2/m)
\le x_{\max}^2/x_{\min}^2$ is absorbed into $C$.

Choose a fixed constant $c_0$, depending only on
$x_{\min},x_{\max}$, such that
\(
 0<c_0\le
 \min\{\frac12,\frac{x_{\min}^4}{x_{\max}^2}\},
\)
and set $\delta_{\mathrm t}:=\frac{c_0}{n^{3/2}L}$.
For this deterministic choice of radius, take the internal net
$\cT$ used in \eqref{eq:tall-net-noise}.
We assume that the events in \eqref{eq:tall-net-noise}, \eqref{defer1}, \eqref{defer2} simultaneously hold. 
Fix arbitrary $\bs,\bs'\in\cS$ and choose $\bt,\bt'\in\cT$ with
\(
 \|\bs-\bt\|_2\le\delta_{\mathrm t},~
 \|\bs'-\bt'\|_2\le\delta_{\mathrm t}.\)
Since $\cT\subset\cS$, we have
$\|\bt'-\bs^\star\|_2\le x_{\max}^2\sqrt n$. Moreover, note the decomposition 
 \begin{align}
 \langle\bs'-\bs^\star,\bZ(\bs)\rangle
 =\langle\bt'-\bs^\star,\bZ(\bt)\rangle+\langle\bs'-\bt',\bZ(\bs)\rangle+\langle\bt'-\bs^\star,\bZ(\bs)-\bZ(\bt)\rangle
 \end{align} Combining this decomposition with \eqref{defer1} and
\eqref{defer2}, we obtain
\begin{align}
 &\left|\langle\bs'-\bs^\star,\bZ(\bs)\rangle
        -\langle\bt'-\bs^\star,\bZ(\bt)\rangle\right|\notag\\
 &\le\|\bs'-\bt'\|_2\|\bZ(\bs)\|_2
       +\|\bt'-\bs^\star\|_2\|\bZ(\bs)-\bZ(\bt)\|_2\notag\\
 &\le C\delta_{\mathrm t}n
 \left(1+\frac{\sigma_z^2}{m}+\sqrt n\right)\notag\\
 &\le C
 \left(1+\frac{\sigma_z^2}{m}\right)
 n^{3/2}\delta_{\mathrm t}\notag\\
 &=\frac{Cc_0}{L}
 \left(1+\frac{\sigma_z^2}{m}\right)
 \le\frac{C(1+\sigma_z^2/m)^2}{L}\notag\\
 &\le\frac{C(1+\sigma_z^2/m)^2}{L}
 k\log\left(\frac{B_0n^p}{\delta_{\mathrm t}}\right).
 \label{eq:tall-off-net}
\end{align}
Here we used
$n^{3/2}\delta_{\mathrm t}=c_0/L$,
$c_0\le1/2$,
$1+\sigma_z^2/m\ge1$, and
$k\log(B_0n^p/\delta_{\mathrm t})\ge1$.
The final expression has the same form as the additive term
\(
 \frac{C(1+\sigma_z^2/m)^2}{L}
 k\log\!\left(\frac{B_0n^p}{\delta_{\mathrm t}}\right)
\)
on the right-hand side of \eqref{eq:tall-net-noise}.
Thus, the interpolation discrepancy is absorbed into that term
by increasing its constant. The inequality
\(
 \|\bt'-\bs^\star\|_2
 \le\|\bs'-\bs^\star\|_2+\delta_{\mathrm t}
\)
shows that replacing $\|\bt'-\bs^\star\|_2$ in (\ref{eq:tall-net-noise})  by $\|\bs'-\bs^\star\|_2$ adds at most  
\(
 C\left(1+\frac{\sigma_z^2}{m}\right)
 \sqrt{\frac{k\log(B_0n^p/\delta_{\mathrm t})}{L}}
 \delta_{\mathrm t}.\)
Moreover,
\[
 \delta_{\mathrm t}\le\frac{c_0}{L}
 \le\frac{1+\sigma_z^2/m}{L}
 \le\left(1+\frac{\sigma_z^2}{m}\right)
 \sqrt{\frac{k\log(B_0n^p/\delta_{\mathrm t})}{L}},
\]
because $L\ge1$ and $k\log(B_0n^p/\delta_{\mathrm t})\ge1$.
Thus this added term and the discrepancy in
\eqref{eq:tall-off-net} are absorbed into
\[
 \frac{C(1+\sigma_z^2/m)^2}{L}
 k\log\left(\frac{B_0n^p}{\delta_{\mathrm t}}\right).
\]
For this selected radius, $L\le n^\gamma$ gives
\begin{align}
 k\log\left(\frac{B_0n^p}{\delta_{\mathrm t}}\right)
 &=k\left[\log\left(\frac{B_0}{c_0}\right)
       +\left(p+\frac32\right)\log n+\log L\right] \le Ck\log(en).
 \label{eq:Qtall-poly}
\end{align}
Combining these bounds with \eqref{eq:tall-net-noise} and the local
entropy estimate \eqref{eq:Qtall-poly} proves
\eqref{eq:tall-continuous-noise} for every $\bs,\bs'\in\cS$ on the same event.
All probabilities concern the Gaussian observations for the fixed admissible
designs, and the required observation failures sum to at most $C(en)^{-3}$.

\section{Proof of Theorem~\ref{thm:fat} (Convergence under Fat Matrices)}
\label{sec:fat-proof}
Fix $(\bA_\ell)_{\ell=1}^L$ satisfying both
Assumptions~\ref{assump:fat1} and~\ref{assump:fat}
and a true signal $\bx^\star\in\cX$. 
Write
\(
 \delta_0=\frac1{1024},~\delta=\frac1{64}\)
for the fixed numerical constants in these assumptions. We note the following: 
\begin{align}
     c(n+\sigma_z^2)\le\tau(\bs)\le C(n+\sigma_z^2),
 \qquad\forall\bs\in[x_{\min}^2,x_{\max}^2]^n.
\end{align}
Continuing from Section \ref{sec:overfat}, all that remains is to establish the RAIC 
\begin{align}
 &|\langle\bs'-\bs^\star,\bG(\bs-\bs^\star)-\eta(\bs)\nabla F(\bs)\rangle|\le\frac1{32}\left(\|\bs'-\bs^\star\|_{\bG}^2
                         +\|\bs-\bs^\star\|_{\bG}^2\right) \nonumber\\
 &\qquad+C\frac{n+\sigma_z^2}{m}\sqrt{\frac{k\log(en)}L}
                   \|\bs'-\bs^\star\|_{\bG}
       +\frac{C(n+\sigma_z^2)^2k\log(en)}{m^2L}
       +C\varepsilon_{\mathrm{des}}^2,\qquad \forall\bs,\bs'\in\cS.
 \label{eq:fat-raic}
\end{align}
Similarly to the tall-regime analysis, we shall use the population gradient formula in Lemma \ref{lem:generalformulas1} and start with the decomposition in (\ref{fatconcenterm}). Under the noise randomness, we separately control the population deviation term (\ref{fatdeviterm}) and the concentration error term (\ref{fatconcenterm}).

\subsection{Population Deviation} 
\label{app:fatdeviation}
The explicit formula for $\bM_{\cA}[\bs]$ in
\eqref{eq:mean-identity} admits a useful trace representation.
To see this, let $\ba_{\ell,i}$ denote column $i$ of $\bA_\ell$.
For arbitrary $\bh,\bv\in\R^n$, we have
\(\
 \bB_\ell[\bh]
 =\sum_{i=1}^n h_i\ba_{\ell,i}\ba_{\ell,i}^\top,
 ~
 \bB_\ell[\bv]
 =\sum_{j=1}^n v_j\ba_{\ell,j}\ba_{\ell,j}^\top.
\)
Expanding the trace and using the symmetry of $\bP_\ell[\bs]$
therefore gives
\begin{align*}
 &\tr\bigl(
 \bP_\ell[\bs]\bB_\ell[\bh]
 \bP_\ell[\bs]\bB_\ell[\bv]
 \bigr)\\
 &\quad=
 \sum_{i,j=1}^n h_i v_j
 \tr\bigl(
 \bP_\ell[\bs]\ba_{\ell,i}\ba_{\ell,i}^\top
 \bP_\ell[\bs]\ba_{\ell,j}\ba_{\ell,j}^\top
 \bigr)\\
 &\quad=
 \sum_{i,j=1}^n h_i v_j
 \bigl(\ba_{\ell,i}^\top\bP_\ell[\bs]\ba_{\ell,j}\bigr)
 \bigl(\ba_{\ell,j}^\top\bP_\ell[\bs]\ba_{\ell,i}\bigr)\\
 &\quad=
 \sum_{i,j=1}^n h_i v_j
 \bigl(\ba_{\ell,i}^\top\bP_\ell[\bs]\ba_{\ell,j}\bigr)^2\\
 &\quad=
 \left\langle
 \bh,
 \bigl(\bA_\ell^\top\bP_\ell[\bs]\bA_\ell\bigr)^{\odot2}\bv
 \right\rangle.
\end{align*}
Here the second equality uses
$\tr(\bx\by^\top)=\by^\top\bx$, and the third uses
$\bP_\ell[\bs]^\top=\bP_\ell[\bs]$.
Averaging over $\ell$ and recalling the definition of
$\bM_{\cA}[\bs]$, we obtain
 \begin{align} \label{eq:bilinear-Q}
 Q_{\bs}(\bh,\bv)
 :=\frac1L\sum_{\ell=1}^L
 \tr\bigl(
 \bP_\ell[\bs]\bB_\ell[\bh]
 \bP_\ell[\bs]\bB_\ell[\bv]
 \bigr)=\langle\bh,\bM_{\cA}[\bs]\bv\rangle.
 \end{align} 
In particular, \eqref{eq:mean-identity} implies
\(\langle\bh,\gbar(\bs)\rangle
 =Q_{\bs}(\bh,\bs-\bs^\star).\)

Define the normalized squared-Gram matrix
\begin{equation}\label{eq:fat-K}
 \bK_{\cA}=\frac1{Lm(m+1)}\sum_{\ell=1}^L
                 (\bA_\ell^\top\bA_\ell)^{\odot2}.
\end{equation}
The same trace expansion without the inverse factors gives
\[
 \langle\bh,\bK_{\cA}\bv\rangle
 =\frac1{Lm(m+1)}\sum_{\ell=1}^L
                  \tr\bigl(\bB_\ell[\bh]\bB_\ell[\bv]\bigr).
\]
Thus \eqref{eq:fat-distance-condition} from Assumption \ref{assump:fat} reads
\begin{equation}\label{eq:fat-quadratic-condition}
 |\langle\bh,(\bK_{\cA}-\bG)\bh\rangle|
 \le\delta\|\bh\|_{\bG}^2+\varepsilon_{\mathrm{des}}^2,
 \qquad \forall\bh\in\cS-\cS.
\end{equation}
In particular, for every $\bs'\in\cS$,
\begin{equation}\label{eq:fat-averaged-difference}
 \frac1L\sum_{\ell=1}^L\|\bB_\ell[\bs'-\bs^\star]\|_{\Fr}^2
 \le m(m+1)\left[(1+\delta)\|\bs'-\bs^\star\|_{\bG}^2
                         +\varepsilon_{\mathrm{des}}^2\right].
\end{equation}

Fix $\bs,\bs'\in\cS$ and put
$\bh=\bs'-\bs^\star$ and $\bv=\bs-\bs^\star$. For each $\ell\in[L]$,
  \eqref{eq:fat-covariance-condition} from Assumption \ref{assump:fat1} gives
\begin{equation}\label{eq:fat-inverse-event}
 \|\bP_\ell[\bs]\|_{\op}\le\frac2{\tau(\bs)},\qquad
 \left\|\bP_\ell[\bs]-\tau(\bs)^{-1}\bI_m\right\|_{\op}
 \le\frac{2\delta_0}{\tau(\bs)}.
\end{equation}
We compare $\bP_\ell[\bs]\bB_\ell[\bh]\bP_\ell[\bs]$
with $\tau(\bs)^{-2}\bB_\ell[\bh]$ by replacing one inverse
factor at a time. Adding and subtracting
$\tau(\bs)^{-1}\bB_\ell[\bh]\bP_\ell[\bs]$ gives
\begin{align*}
 &\bP_\ell[\bs]\bB_\ell[\bh]\bP_\ell[\bs]
 -\tau(\bs)^{-2}\bB_\ell[\bh]\\
 &=
 \bigl(\bP_\ell[\bs]-\tau(\bs)^{-1}\bI_m\bigr)
 \bB_\ell[\bh]\bP_\ell[\bs]+
 \tau(\bs)^{-1}\bB_\ell[\bh]
 \bigl(\bP_\ell[\bs]-\tau(\bs)^{-1}\bI_m\bigr).
\end{align*}
The triangle inequality and the product norm inequalities
therefore imply
\begin{align*}
 &\left\|
 \bP_\ell[\bs]\bB_\ell[\bh]\bP_\ell[\bs]
 -\tau(\bs)^{-2}\bB_\ell[\bh]
 \right\|_{\Fr}\\
 &\quad\le
 \left\|\bP_\ell[\bs]-\tau(\bs)^{-1}\bI_m\right\|_{\op}
 \|\bB_\ell[\bh]\|_{\Fr}\|\bP_\ell[\bs]\|_{\op}\\
 &\qquad+
 \tau(\bs)^{-1}\|\bB_\ell[\bh]\|_{\Fr}
 \left\|\bP_\ell[\bs]-\tau(\bs)^{-1}\bI_m\right\|_{\op}\\
 &\quad\le
 \left(
 \frac{2\delta_0}{\tau(\bs)}\frac2{\tau(\bs)}
 +\frac1{\tau(\bs)}\frac{2\delta_0}{\tau(\bs)}
 \right)\|\bB_\ell[\bh]\|_{\Fr}\\
 &\quad=
 \frac{6\delta_0}{\tau(\bs)^2}\|\bB_\ell[\bh]\|_{\Fr}.
\end{align*}
Taking the trace against $\bB_\ell[\bv]$ and applying the
Cauchy--Schwarz inequality for the Frobenius inner product,
we obtain
\begin{align*}
 &\left|
 \tr\bigl(
 \bP_\ell[\bs]\bB_\ell[\bh]
 \bP_\ell[\bs]\bB_\ell[\bv]
 \bigr)
 -\tau(\bs)^{-2}
 \tr\bigl(\bB_\ell[\bh]\bB_\ell[\bv]\bigr)
 \right|\\
 &\quad\le
 \left\|
 \bP_\ell[\bs]\bB_\ell[\bh]\bP_\ell[\bs]
 -\tau(\bs)^{-2}\bB_\ell[\bh]
 \right\|_{\Fr}
 \|\bB_\ell[\bv]\|_{\Fr}\le
 \frac{6\delta_0}{\tau(\bs)^2}
 \|\bB_\ell[\bh]\|_{\Fr}\|\bB_\ell[\bv]\|_{\Fr}.
\end{align*}

Multiplying the preceding bound by $\eta(\bs)$, averaging, and applying
Cauchy--Schwarz across looks yields
\begin{align}
 |\eta(\bs)Q_{\bs}(\bh,\bv)-\langle\bh,\bK_{\cA}\bv\rangle|
 &\le\frac{6\delta_0}{Lm(m+1)}
       \sum_\ell\|\bB_\ell[\bh]\|_{\Fr}\|\bB_\ell[\bv]\|_{\Fr} \nonumber\\
 &\le6\delta_0
       \sqrt{\langle\bh,\bK_{\cA}\bh\rangle
             \langle\bv,\bK_{\cA}\bv\rangle} \nonumber\\
 &\le3\delta_0(1+\delta)
       \left(\|\bh\|_{\bG}^2+\|\bv\|_{\bG}^2\right)
       +6\delta_0\varepsilon_{\mathrm{des}}^2.
 \label{eq:fat-Q-approx}
\end{align}
Here the last line uses arithmetic--geometric mean and
\eqref{eq:fat-quadratic-condition}. Next, note that the vectors $\bh$, $\bv$, and
$\bh-\bv=\bs'-\bs$ all belong to $\cS-\cS$. The three-point identity
\begin{align}
 2\langle\bh,(\bK_{\cA}-\bG)\bv\rangle
 &=\langle\bh,(\bK_{\cA}-\bG)\bh\rangle
   +\langle\bv,(\bK_{\cA}-\bG)\bv\rangle-\langle\bh-\bv,(\bK_{\cA}-\bG)(\bh-\bv)\rangle \nonumber
\end{align}
therefore gives
\begin{align}
 |\langle\bh,(\bK_{\cA}-\bG)\bv\rangle|
 &\le\frac\delta2
       \left(\|\bh\|_{\bG}^2+\|\bv\|_{\bG}^2
                         +\|\bh-\bv\|_{\bG}^2\right)
       +\frac32\varepsilon_{\mathrm{des}}^2 \nonumber\\
 &\le\frac{3\delta}{2}
       \left(\|\bh\|_{\bG}^2+\|\bv\|_{\bG}^2\right)
       +\frac32\varepsilon_{\mathrm{des}}^2. \nonumber
\end{align}
Combining this with \eqref{eq:fat-Q-approx} and
$\langle\bh,\gbar(\bs)\rangle=Q_{\bs}(\bh,\bv)$ proves
\begin{align}
 &|\langle\bs'-\bs^\star,\bG(\bs-\bs^\star)-\eta(\bs)\gbar(\bs)\rangle| \nonumber\\
 &\quad\le\theta\left(\|\bs'-\bs^\star\|_{\bG}^2
                      +\|\bs-\bs^\star\|_{\bG}^2\right)
       +\left(\frac32+6\delta_0\right)\varepsilon_{\mathrm{des}}^2,
       \qquad \forall\bs,\bs'\in\cS,
\end{align}
where
\(
 \theta=\frac{3\delta}{2}+3\delta_0(1+\delta)<\frac1{32},
 ~\frac32+6\delta_0<2.
\)
\subsection{Concentration Error}
\label{app:fatconcentration}
For the fixed admissible designs and $\bs,\bs'\in\cS$, the directional formula
\eqref{eq:directional-gradient} shows that the deterministic
log-determinant contribution cancels upon centering:
\begin{align}
 &\eta(\bs)\langle\bs'-\bs^\star,\nabla F(\bs)-\gbar(\bs)\rangle=-\frac{\eta(\bs)}L\sum_\ell
 \tr\!\left[
 \bP_\ell[\bs]\bB_\ell[\bs'-\bs^\star]\bP_\ell[\bs]
 \left(\by_\ell\by_\ell^\top-\boldsymbol{\Sigma}_{\ell,\star}\right)
 \right]. \nonumber
\end{align}
Write $\by_\ell=\boldsymbol{\Sigma}_{\ell,\star}^{1/2}\boldsymbol{\xi}_\ell$.
Conditional on the designs, the vectors
$\boldsymbol{\xi}_\ell\sim N(0,\bI_m)$ are independent by
Assumption~\ref{assump:noise}. We now introduce
\begin{equation}
 \widetilde{\bN}_\ell[\bs,\bs'-\bs^\star]
 :=\eta(\bs)\boldsymbol{\Sigma}_{\ell,\star}^{1/2}\bP_\ell[\bs]
   \bB_\ell[\bs'-\bs^\star]\bP_\ell[\bs]\boldsymbol{\Sigma}_{\ell,\star}^{1/2},
\end{equation}
then we can write 
\begin{align}
 &\eta(\bs)\langle \bs'-\bs^\star,\nabla F(\bs)-\gbar(\bs)\rangle=-\frac1L\sum_\ell
 \{\boldsymbol{\xi}_\ell^\top\widetilde{\bN}_\ell[\bs,\bs'-\bs^\star]\boldsymbol{\xi}_\ell
                         -\tr\widetilde{\bN}_\ell[\bs,\bs'-\bs^\star]\}.
 \label{eq:fat-noise-representation}
\end{align}

By Assumption \ref{assump:fat1} and (\ref{eq:fat-inverse-event}), we have 
\begin{equation}\label{eq:fat-prefactor}
 \eta(\bs)\|\boldsymbol{\Sigma}_{\ell,\star}\|_{\op}\|\bP_\ell[\bs]\|_{\op}^2 
 \le \frac{\tau(\bs)^2}{m(m+1)} \frac{1025\taustar}{1024} \Big(\frac{2}{\tau(\bs)}\Big)^2\le \frac{C\taustar}{m^2}.
\end{equation}
For the operator norm, retain that $\bs'-\bs^\star$ is an actual difference:
\begin{equation}\label{eq:fat-actual-difference}
 \|\bB_\ell[\bs'-\bs^\star]\|_{\op}
 =\|\boldsymbol{\Sigma}_\ell[\bs']-\boldsymbol{\Sigma}_{\ell,\star}\|_{\op}
 \le(1+\delta_0)(\tau(\bs')+\taustar)
 \le C\taustar.
\end{equation}
For fixed candidates, define the stacked vector and block-diagonal matrix
\begin{align}
 \boldsymbol{\xi}
 &=(\boldsymbol{\xi}_1^\top,\ldots,\boldsymbol{\xi}_L^\top)^\top
 \in\R^{mL},\qquad 
 \bT=\frac1L\operatorname{blkdiag}\bigl(
 \widetilde{\bN}_1[\bs,\bs'-\bs^\star],\ldots,
 \widetilde{\bN}_L[\bs,\bs'-\bs^\star]\bigr). \nonumber
\end{align}
Conditional on the designs, $\boldsymbol{\xi}\sim N(0,\bI_{mL})$ and
$\bT$ is deterministic and symmetric. Equation~\eqref{eq:fat-noise-representation}
is therefore
\[
 \eta(\bs)\langle\bs'-\bs^\star,\nabla F(\bs)-\gbar(\bs)\rangle
 =-(\boldsymbol{\xi}^\top\bT\boldsymbol{\xi}-\tr\bT).
\]
Using \eqref{eq:fat-prefactor} and the averaged bound
\eqref{eq:fat-averaged-difference}, we obtain the stacked Frobenius bound
directly; \eqref{eq:fat-actual-difference} gives the operator bound:
\begin{align}
 \|\bT\|_{\Fr}^2
 &=\frac1{L^2}\sum_\ell
 \|\widetilde{\bN}_\ell[\bs,\bs'-\bs^\star]\|_{\Fr}^2 \nonumber\\
 &\le\frac{C\taustar^2}{m^4L^2}
 \sum_\ell\|\bB_\ell[\bs'-\bs^\star]\|_{\Fr}^2 \nonumber\\
 &\le\frac{C\taustar^2}{m^2L}
       \left(\|\bs'-\bs^\star\|_{\bG}^2
                       +\varepsilon_{\mathrm{des}}^2\right), \nonumber\\
 \|\bT\|_{\op}
 &=\frac1L\max_\ell\|\widetilde{\bN}_\ell[\bs,\bs'-\bs^\star]\|_{\op}
 \le\frac{C\taustar^2}{m^2L}.
\end{align}

Lemma~\ref{lem:quadratic} gives, for each fixed pair and every $v\ge1$,
\begin{align}
 \PP\bigg(\eta(\bs)|\langle\bs'-\bs^\star,\nabla F(\bs)-\gbar(\bs)\rangle|&\le C\frac{\taustar}{m}
       \left(\|\bs'-\bs^\star\|_{\bG}+\varepsilon_{\mathrm{des}}\right)
       \sqrt{\frac vL}+\frac{C\taustar^2v}{m^2L}\bigg)\ge 1-2e^{-v}.\label{eq:fat-pointwise-noise}
\end{align} 
Young's inequality absorbs the additional mixed term:
\[
 C\frac{\taustar}{m}\varepsilon_{\mathrm{des}}\sqrt{\frac vL}
 \le C\varepsilon_{\mathrm{des}}^2+\frac{C\taustar^2v}{m^2L}.
\]
Now fix a deterministic radius $0<\delta_{\mathrm f}<1$, to be specified
in Appendix~\ref{app:fat-covering}. By \eqref{eq:s-entropy}, we choose a
Euclidean $\delta_{\mathrm f}$-net $\cT$ with centers in $\cS$ such that
\(
 |\cT|\le\left(\frac{B_0n^p}{\delta_{\mathrm f}}\right)^k.
\)
Set $\cT_0=\cT\cup\{\bs^\star\}$, so that
\(
 |\cT_0|\le2\left(\frac{B_0n^p}{\delta_{\mathrm f}}\right)^k.
\)
Since $B_0\ge4$, $p,k\ge1$, and $\delta_{\mathrm f}<1$, we have
\(
 k\log\left(\frac{B_0n^p}{\delta_{\mathrm f}}\right)
 \ge \log(4n)\ge\log(en).\)
We apply the (\ref{eq:fat-pointwise-noise}) with
\(
 v=5k\log\big(\frac{B_0n^p}{\delta_{\mathrm f}}\big).\)
A union bound over $\cT_0\times\cT_0$ gives a total failure probability
of at most
\(
 2|\cT_0|^2e^{-v}
 \le
 8\left(\frac{B_0n^p}{\delta_{\mathrm f}}\right)^{-3k}
 \le 8(en)^{-3}.\)
Consequently, with probability at least $1-8(en)^{-3}$, the following
bound holds simultaneously for all $\bs,\bs'\in\cT_0$:
\begin{align}
 &\eta(\bs)|\langle \bs'-\bs^\star,\nabla F(\bs)-\gbar(\bs)\rangle| \nonumber\\
 &\le C\frac{\taustar}{m}\|\bs'-\bs^\star\|_{\bG}
       \sqrt{\frac{k\log(B_0n^p/\delta_{\mathrm f})}{L}}
       +\frac{C\taustar^2}{m^2L}k\log(B_0n^p/\delta_{\mathrm f})
       +C\varepsilon_{\mathrm{des}}^2,
 \qquad \forall\bs,\bs'\in\cT_0.
\end{align}

For the combined residual
\begin{equation}\label{eq:fat-residual}
 \boldsymbol{\mathcal V}(\bs)=\bG(\bs-\bs^\star)-\eta(\bs)\nabla F(\bs),
\end{equation}
adding the mean and noise bounds proves
\begin{align}
 &|\langle \bt'-\bs^\star,\boldsymbol{\mathcal V}(\bt)\rangle|
 \le\frac1{32}\left(\|\bt'-\bs^\star\|_{\bG}^2
                         +\|\bt-\bs^\star\|_{\bG}^2\right) \nonumber\\
 &\qquad+C\frac{\taustar}{m}
 \sqrt{\frac{k\log(B_0n^p/\delta_{\mathrm f})}{L}}
 \|\bt'-\bs^\star\|_{\bG}
 +\frac{C\taustar^2}{m^2L}k\log(B_0n^p/\delta_{\mathrm f})
 +C\varepsilon_{\mathrm{des}}^2,
 \quad \forall\bt,\bt'\in\cT_0.
 \label{eq:fat-net-raic}
\end{align}

 \subsection{Extending   the Covering Bound}
\label{app:fat-covering}
To support such an extension, we shall first establish two bounds on $\boldsymbol{\mathcal V}(\bs)$. For the fixed admissible sensing matrices, the following argument
produces an observation event of probability at least $1-C(en)^{-3}$ on which
the residual in \eqref{eq:fat-residual} satisfies, for all
$\bs,\bt\in[x_{\min}^2,x_{\max}^2]^n$,
\begin{align}
 \sup_{\bs\in[x_{\min}^2,x_{\max}^2]^n}
 \|\boldsymbol{\mathcal V}(\bs)\|_2
 &\le C\frac{\taustar^2n}{m^2},
 \label{eq:fat-residual-size}\\
 \|\boldsymbol{\mathcal V}(\bs)-\boldsymbol{\mathcal V}(\bt)\|_2
 &\le C\frac{\taustar^2n}{m^2}\|\bs-\bt\|_2.
 \label{eq:fat-residual-lipschitz}
\end{align}

\begin{proof}[Proof of (\ref{eq:fat-residual-size})--(\ref{eq:fat-residual-lipschitz})] 
Note that we have 
\[
 \frac{x_{\min}^2}{x_{\max}^2}\boldsymbol{\Sigma}_{\ell,\star}
 \preceq\boldsymbol{\Sigma}_\ell[\bs]
 \preceq\frac{x_{\max}^2}{x_{\min}^2}\boldsymbol{\Sigma}_{\ell,\star},\qquad \forall \bs\in[x_{\min}^2,x_{\max}^2]^n.
\]
Indeed, each coordinate obeys
$\frac{x_{\min}^2}{x_{\max}^2}s_j^\star\le s_j
\le\frac{x_{\max}^2}{x_{\min}^2}s_j^\star$, so the inequalities hold termwise
for the positive-semidefinite summands
$s_j\ba_{\ell,j}\ba_{\ell,j}^\top$. They also hold for the additive-noise
term because $\frac{x_{\min}^2}{x_{\max}^2}\le1\le \frac{x_{\max}^2}{x_{\min}^2}$.
The covariance assumption at $\bs^\star$ and the bounds
 \begin{align}
 nx_{\min}^2+\sigma_z^2 \le\tau(\bs)\le nx_{\max}^2+\sigma_z^2,\qquad
 \frac{x_{\min}^2}{x_{\max}^2}\taustar \le\tau(\bs)
 \le\frac{x_{\max}^2}{x_{\min}^2}\taustar
 \quad(\bs\in[x_{\min}^2,x_{\max}^2]^n). 
 \end{align} give
\begin{align}
 c\taustar \bI_m
 &\preceq\boldsymbol{\Sigma}_\ell[\bs]
 \preceq C\taustar \bI_m,\qquad 
 \|\bP_\ell[\bs]\|_{\op}\le C/\taustar,
 \qquad \|\bA_\ell\|_{\op}^2\le C\taustar.
 \label{eq:fat-global-covariance}
\end{align}
For the last inequality, we use
$x_{\min}^2\bA_\ell\bA_\ell^\top
\preceq\bB_\ell[\bs^\star]\preceq\boldsymbol{\Sigma}_{\ell,\star}$.

Conditioning on $(\bA_\ell)_{\ell=1}^L$, by (\ref{yelldis}) we can write $\by_\ell = \bm{\Sigma}_{\ell,\star}^{1/2}\bm{\xi}_{\ell}$ for i.i.d. $\bm{\xi}_\ell\sim N(0,\bI_m)$. Combining with $\|\bm{\Sigma}_{\ell,\star}\|_{\op}\le C\tau_\star$ from Assumption \ref{assump:fat1}, we have
\begin{align}
     \overline Y:=\frac1L\sum_{\ell=1}^L\|\by_\ell\|_2^2 \le C\tau_\star\frac1L\sum_{\ell=1}^L\|\bm{\xi}_\ell\|_2^2 
\end{align}
Then, Lemma~\ref{lem:chisquare} with   tail parameter
$v=3\log(en)$ gives, except with
conditional probability at most $2(en)^{-3}$,
\begin{equation}\label{eq:fat-observed-energy}
 \overline Y  \le C\taustar
       \left(m+\frac{3\log(en)}L\right)
 \le C\taustar n,
\end{equation}
where
the last inequality uses $m\le n$, $L\ge1$, and $\log(en)\le n$. 
We first record two matrix norm estimates that will be used to
control covariance differences and the gradient.
For $\bh\in\R^n$ and $\bV\in\R^{m\times m}$,
the bound $\|\bA_\ell\|_{\op}^2\le C\taustar$
in \eqref{eq:fat-global-covariance} gives
\begin{align}
 \|\bB_\ell[\bh]\|_{\Fr}
 &=
 \|\bA_\ell\bD_{\bh}\bA_\ell^\top\|_{\Fr} \nonumber\\
 &\le
 \|\bA_\ell\|_{\op}^2\|\bD_{\bh}\|_{\Fr}
 \le C\taustar\|\bh\|_2, \nonumber\\
 \|\dvec(\bA_\ell^\top\bV\bA_\ell)\|_2
 &\le
 \|\bA_\ell^\top\bV\bA_\ell\|_{\Fr} \nonumber\\
 &\le
 \|\bA_\ell\|_{\op}^2\|\bV\|_{\Fr}
 \le C\taustar\|\bV\|_{\Fr}.
 \label{eq:fat-ambient-operators}
\end{align}
Here we used
\[
 \|\bD_{\bh}\|_{\Fr}^2=\sum_j h_j^2=\|\bh\|_2^2,
 \qquad
 \|\dvec(\bM)\|_2^2
 =\sum_j M_{jj}^2
 \le\sum_{i,j}M_{ij}^2
 =\|\bM\|_{\Fr}^2.
\]

We next write the coordinate gradient formula
\eqref{grageneral1} in vector form.
Recall that $\ba_{\ell,j}$ denotes column $j$ of $\bA_\ell$.
Since $\bP_\ell[\bs]$ is symmetric,
\begin{align}
 &\ba_{\ell,j}^\top\bP_\ell[\bs]\ba_{\ell,j}
 -\bigl(\ba_{\ell,j}^\top\bP_\ell[\bs]\by_\ell\bigr)^2 \nonumber\\
 &\quad=
 \ba_{\ell,j}^\top
 \bigl[
 \bP_\ell[\bs]
 -\bP_\ell[\bs]\by_\ell\by_\ell^\top\bP_\ell[\bs]
 \bigr]
 \ba_{\ell,j} =
 \left[
 \bA_\ell^\top
 \bigl[
 \bP_\ell[\bs]
 -\bP_\ell[\bs]\by_\ell\by_\ell^\top\bP_\ell[\bs]
 \bigr]
 \bA_\ell
 \right]_{jj}. \nonumber
\end{align}
Collecting the coordinates in \eqref{grageneral1}, we obtain
\begin{equation}\label{eq:fat-adjoint-gradient}
 \nabla F(\bs)
 =
 \frac1L\sum_{\ell=1}^L
 \dvec\!\left(
 \bA_\ell^\top
 \bigl[
 \bP_\ell[\bs]
 -\bP_\ell[\bs]\by_\ell\by_\ell^\top\bP_\ell[\bs]
 \bigr]
 \bA_\ell
 \right).
\end{equation}
Therefore, for any $\bs \in [x_{\min}^2,x_{\max}^2]^n$, 
\begin{align}
 &\|\nabla F(\bs)\|_2 
 \le \frac{C\tau_\star}{L}\sum_{\ell=1}^L\Big(\|\bP_\ell[\bs]\|_{\Fr}+\|\bP_\ell[\bs]\by_\ell\by_\ell^\top \bP_\ell[\bs]\|_{\Fr}\Big) \nonumber \\
 &\le \frac{C\tau_\star}{L}\sum_{\ell=1}^L\Big(\sqrt{m}\|\bP_\ell[\bs]\|_{\op} + \|\bP_\ell[\bs]\|_{\op}^2\|\by_\ell\|_2^2\Big)  \stackrel{(\ref{eq:fat-inverse-event})}{\le} C\tau_\star \Big(\frac{\sqrt{m}}{\tau_\star}+\frac{\overline{Y}}{\tau_\star^2}\Big).
 \label{eq:fat-gradient-size}
\end{align} 
Since $\eta(\bs)\le \frac{C\taustar^2}{m^2}$, we have 
\begin{equation}\label{eq:fat-scaled-gradient-size}
 \sup_{\bs}\|\eta(\bs)\nabla F(\bs)\|_2
 \le C\frac{\taustar^2n}{m^2}.
\end{equation}
The matrix norm is
\begin{equation}
 \Lambda_{\bG}:=\|\bG\|_{\op}=1+\frac n{m+1}\le\frac{2n}m
 \qquad \forall 1\le m\le n.
\end{equation}
Thus $\|\bG(\bs-\bs^\star)\|_2\le\frac{2x_{\max}^2n^{3/2}}{m}$, which is absorbed by the
right side of \eqref{eq:fat-scaled-gradient-size}, because
$\taustar\ge x_{\min}^2n$ and $m\le n$. This proves
\eqref{eq:fat-residual-size}.

Using
$\bP_\ell[\bs]\boldsymbol{\Sigma}_\ell[\bs]=\bI_m$
and
$\boldsymbol{\Sigma}_\ell[\bt]\bP_\ell[\bt]=\bI_m$,
we obtain the inverse identity
\begin{align}
 \bP_\ell[\bs]-\bP_\ell[\bt]
 &=
 \bP_\ell[\bs]
 \bigl[
 \boldsymbol{\Sigma}_\ell[\bt]
 -\boldsymbol{\Sigma}_\ell[\bs]
 \bigr]
 \bP_\ell[\bt]=
 -\bP_\ell[\bs]\bB_\ell[\bs-\bt]\bP_\ell[\bt], \nonumber
\end{align}
where the last equality uses
\(
 \boldsymbol{\Sigma}_\ell[\bt]
 -\boldsymbol{\Sigma}_\ell[\bs]
 =
 \bA_\ell(\bD_{\bt}-\bD_{\bs})\bA_\ell^\top
 =
 -\bB_\ell[\bs-\bt].\)
Equations \eqref{eq:fat-global-covariance} and
\eqref{eq:fat-ambient-operators} imply
\begin{equation*}
 \|\bP_\ell[\bs]-\bP_\ell[\bt]\|_{\Fr}
 \le\frac{C}{\taustar}\|\bs-\bt\|_2.
\end{equation*}
With $\bP_{\bs}=\bP_\ell[\bs]$, $\bP_{\bt}=\bP_\ell[\bt]$ and $\by=\by_\ell$, we have
 \begin{align*}
 &\|\bP_{\bs}\by\by^\top \bP_{\bs}-\bP_{\bt}\by\by^\top \bP_{\bt}\|_{\Fr}\\&\le\|(\bP_{\bs}-\bP_{\bt})\by\by^\top \bP_{\bs}\|_{\Fr}
       +\|\bP_{\bt}\by\by^\top(\bP_{\bs}-\bP_{\bt})\|_{\Fr} \\
       & \le \big(\|\bP_{\bs}\|_{\op}+\|\bP_{\bt}\|_{\op}\big)\|\by\by^\top\|_{\op}\|\bP_{\bs}-\bP_{\bt}\|_{\Fr} \\
       &\le \frac{C\|\by\|_2^2}{\tau_\star}\|\bP_{\bs}-\bP_{\bt}\|_{\Fr} \\&\le \frac{C\|\by\|_2^2\|\bs-\bt\|_2}{\tau_\star^2} 
 \end{align*}
Subtracting \eqref{eq:fat-adjoint-gradient} at $\bs,\bt$, together with (\ref{eq:fat-ambient-operators}), gives
\begin{align}
 \|\nabla F(\bs)-\nabla F(\bt)\|_2
 &\le C
       \left(1+\frac{\overline Y}{\taustar}\right)\|\bs-\bt\|_2\le Cn\|\bs-\bt\|_2.
 \label{eq:fat-gradient-increment}
\end{align}

The stepsize has exact difference obeying
\begin{align}
 |\eta(\bs)-\eta(\bt)|
 &=\frac{(\tau(\bs)+\tau(\bt))|\one^\top(\bs-\bt)|}{m(m+1)}\le C\frac{\taustar\sqrt n}{m^2}\|\bs-\bt\|_2.
 \label{eq:eta-increment}
\end{align}
Consequently,
\begin{align*}
 \|\eta(\bs)\nabla F(\bs)-\eta(\bt)\nabla F(\bt)\|_2
 &\le\eta(\bs)\|\nabla F(\bs)-\nabla F(\bt)\|_2
             +|\eta(\bs)-\eta(\bt)|\|\nabla F(\bt)\|_2\\
 &\le C\left(\frac{\taustar^2n}{m^2}
                      +\frac{\taustar n^{3/2}}{m^2}\right)\|\bs-\bt\|_2
 \le C\frac{\taustar^2n}{m^2}\|\bs-\bt\|_2.
\end{align*}
Here \eqref{eq:fat-gradient-size}, \eqref{eq:fat-gradient-increment}, and
\eqref{eq:eta-increment} control the two separate terms. Adding
$\|\bG(\bs-\bt)\|_2\le\Lambda_{\bG}\|\bs-\bt\|_2$ and using
$\taustar\ge x_{\min}^2n$, $m\le n$ proves
\eqref{eq:fat-residual-lipschitz}. 
The only failure in
this deterministic-design argument is the observation-energy failure,
whose conditional probability is at most $C(en)^{-3}$.
\end{proof}

For the fixed deterministic radius $0<\delta_{\mathrm f}<1$ introduced
in the fluctuation argument, we use the same observation net.
On the same intersection of the center-RAIC event \eqref{eq:fat-net-raic}
and the residual-bound events, fix arbitrary $\bs,\bs'\in\cS$ and choose
$\bt,\bt'\in\cT\subset\cT_0$ with
\(
 \|\bs-\bt\|_2\le\delta_{\mathrm f},~
 \|\bs'-\bt'\|_2\le\delta_{\mathrm f}.
\)
Since $\cT\subset\cS$, we have
$\|\bt'-\bs^\star\|_2\le x_{\max}^2\sqrt n$. The exact decomposition is
\begin{align}
 \langle\bs'-\bs^\star,\boldsymbol{\mathcal V}(\bs)\rangle
 &=\langle\bt'-\bs^\star,\boldsymbol{\mathcal V}(\bt)\rangle+\langle\bs'-\bt',\boldsymbol{\mathcal V}(\bs)\rangle+\langle\bt'-\bs^\star,
       \boldsymbol{\mathcal V}(\bs)-\boldsymbol{\mathcal V}(\bt)\rangle. \nonumber
\end{align}
Thus \eqref{eq:fat-residual-size} and \eqref{eq:fat-residual-lipschitz}
bound the endpoint discrepancy by
\begin{align}
 \left|\langle\bs'-\bs^\star,\boldsymbol{\mathcal V}(\bs)\rangle
       -\langle\bt'-\bs^\star,\boldsymbol{\mathcal V}(\bt)\rangle\right|\le C
       \frac{\taustar^2n}{m^2}\sqrt n\,\delta_{\mathrm f}.
 \label{eq:fat-off-net}
\end{align}
To make this of order $\frac{\taustar^2}{m^2L}$, we choose a fixed proof constant
$c_0$, depending only on $x_{\min},x_{\max}$, with
$0<c_0\le\min\{\frac{1}{2},10^{-3}x_{\min}^2\}$, and set \( \delta_{\mathrm f}:=\frac{c_0}{n^{3/2}L}<1\). Using $L\le n^\gamma$,
the local entropy estimate is
\begin{align}
 k\log\left(\frac{B_0n^p}{\delta_{\mathrm f}}\right)
 &=k\left[\log\left(\frac{B_0}{c_0}\right)
      +\left(p+\frac32\right)\log n+\log L\right]\le Ck\log(en),
 \label{eq:Qfat-poly}
\end{align}
where $C$ may depend only on $x_{\min},x_{\max},A_0,p,\gamma$.
With $n^{3/2}L\delta_{\mathrm f}=c_0$, \eqref{eq:fat-off-net} is now at most
\( 
 C\frac{\taustar^2n^{3/2}\delta_{\mathrm f}}{m^2}
 =C\frac{c_0\taustar^2}{m^2L}
 \le C\frac{\taustar^2}{m^2L}.
\)

The center norms satisfy the triangle inequalities
\begin{align}
 \|\bt'-\bs^\star\|_{\bG}
 &\le\|\bs'-\bs^\star\|_{\bG}
       +\sqrt{\|\bG\|_{\op}}\,\delta_{\mathrm f}, \nonumber\\
 \|\bt-\bs^\star\|_{\bG}
 &\le\|\bs-\bs^\star\|_{\bG}
       +\sqrt{\|\bG\|_{\op}}\,\delta_{\mathrm f}. \nonumber
\end{align}
Both true endpoint differences have $\bG$-norm at most
$\sqrt{\|\bG\|_{\op}}\,x_{\max}^2\sqrt n$. Squaring and adding the two
inequalities therefore gives
\begin{align}
 \|\bt'-\bs^\star\|_{\bG}^2+\|\bt-\bs^\star\|_{\bG}^2
 &\le\|\bs'-\bs^\star\|_{\bG}^2+\|\bs-\bs^\star\|_{\bG}^2+4\|\bG\|_{\op}x_{\max}^2\sqrt n\,\delta_{\mathrm f}
       +2\|\bG\|_{\op}\delta_{\mathrm f}^2. \nonumber
\end{align}
Applying \eqref{eq:fat-net-raic} at $\bt,\bt'$ consequently adds to its
true-endpoint bound the discrepancy in \eqref{eq:fat-off-net}, the term
\(
 \frac1{32}\left(4\|\bG\|_{\op}x_{\max}^2\sqrt n\,\delta_{\mathrm f}
                  +2\|\bG\|_{\op}\delta_{\mathrm f}^2\right),\)
and the linear statistical coefficient times
$\sqrt{\|\bG\|_{\op}}\,\delta_{\mathrm f}$.
Using $\|\bG\|_{\op}\le2n/m$, the first weighted-mesh term obeys
\begin{align}
 \|\bG\|_{\op}x_{\max}^2\sqrt n\,\delta_{\mathrm f}
 &\le\frac{2x_{\max}^2c_0}{mL}\le C\frac{\taustar^2}{m^2L}
 k\log\left(\frac{B_0n^p}{\delta_{\mathrm f}}\right).
 \label{eq:fat-weighted-mesh-errors}
\end{align}
Also,
\begin{align}
 \sqrt{\|\bG\|_{\op}}\,\delta_{\mathrm f}
 &\le\frac{\sqrt2c_0}{n\sqrt m\,L}\le\frac{\taustar}{m}
 \sqrt{\frac{k\log(B_0n^p/\delta_{\mathrm f})}{L}}.
 \label{eq:fat-metric-mesh}
\end{align}
For the last inequality use $c_0\le10^{-3}x_{\min}^2$, $\taustar\ge x_{\min}^2n$, and
$1\le m\le n$, $L\ge1$, and $k\log(B_0n^p/\delta_{\mathrm f})\ge1$.
These facts also justify the second inequality in
\eqref{eq:fat-weighted-mesh-errors}.
Squaring \eqref{eq:fat-metric-mesh} controls
$\|\bG\|_{\op}\delta_{\mathrm f}^2$ by the quadratic statistical term
in \eqref{eq:fat-net-raic}. Multiplying \eqref{eq:fat-metric-mesh} by
the linear statistical coefficient gives
\[
 C\frac{\taustar}{m}
 \sqrt{\frac{k\log(B_0n^p/\delta_{\mathrm f})}{L}}
 \sqrt{\|\bG\|_{\op}}\,\delta_{\mathrm f}
 \le\frac{C\taustar^2}{m^2L}
 k\log\left(\frac{B_0n^p}{\delta_{\mathrm f}}\right).
\]
Together with \eqref{eq:fat-weighted-mesh-errors}, these bounds absorb
every added term into the existing quadratic statistical tolerance.
The term $C\varepsilon_{\mathrm{des}}^2$ in the center inequality is
independent of the net points and passes through unchanged.
Finally, \eqref{eq:Qfat-poly} bounds the radius-dependent logarithm by
$Ck\log(en)$, and $\taustar\le C(n+\sigma_z^2)$ gives the final statistical
scale. The coefficient of the two true-endpoint squares remains
$1/32$, so the stated \eqref{eq:fat-raic}, with its final $k\log(en)$
statistical terms, follows on $\cS\times\cS$ after enlarging only the
statistical constant. For the fixed admissible designs, the finite-net
observation event and the observation-energy event give probability at
least $1-C(en)^{-3}$ for the chosen radius.
This deterministic extension adds no failure event or union bound over
continuous candidates or iterations.

We are now ready to complete the proof of Theorem~\ref{thm:fat}.

\begin{proof}[Proof of Theorem~\ref{thm:fat}]
We fix sensing matrices $(\bA_\ell)_{\ell=1}^L$ satisfying
Assumptions~\ref{assump:fat1} and~\ref{assump:fat}, and a true signal
$\bx^\star\in\cX$.
The probability estimates for \eqref{eq:fat-net-raic} and
\eqref{eq:fat-observed-energy}, together with a union bound, show
that both inequalities hold simultaneously with conditional
probability at least $1-C(en)^{-3}$ over the observation noise. 
On this event, 
\eqref{eq:fat-observed-energy} implies the residual estimates
\eqref{eq:fat-residual-size} and
\eqref{eq:fat-residual-lipschitz}.
The extension argument in Appendix~\ref{app:fat-covering}
therefore strengthens the finite-net bound
\eqref{eq:fat-net-raic} to the uniform RAIC
\eqref{eq:fat-raic} for every $(\bs,\bs')\in\cS\times\cS$. Based on the discussion in Section~\ref{sec:overfat}, the proof is now complete. 
\end{proof}

\section{Proof of Theorem \ref{thm:fat-gaussian} (Gaussian Matrices Satisfy Assumptions \ref{assump:fat1}, \ref{assump:fat})}
\label{subsec:fat-gaussian-proof}
We verify both Assumptions~\ref{assump:fat1} and~\ref{assump:fat} with
$\delta_0=\frac{1}{1024}$, $\delta=\frac{1}{64}$, and
$\varepsilon_{\mathrm{des}}=\frac{n}{m\sqrt L}$. All design events constructed
below depend only on the sensing matrices and the class $\cS$, not on the
unknown true signal.

For fixed unit $\bv\in\R^m$, $\|\bA_\ell^\top\bv\|_2^2$ is chi-square
with $n$ degrees of freedom. The chi-square bounds of
\citet[equations~(4.3)--(4.4)]{laurent2000adaptive}, a $1/4$-sphere net (see, e.g., \cite[Section~4]{vershynin2018high}),
and a union bound over looks give the following: with failure probability at most $C(en)^{-3}$,
\begin{equation}
 \frac n2\bI_m\preceq\bA_\ell\bA_\ell^\top
              \preceq\frac{3n}{2}\bI_m\qquad(\ell\le L),
\end{equation}
provided
\begin{equation}\label{eq:fat-gaussian-row-dimensions}
 n\ge C_{\mathrm{rg}}[m+3\log(en)+\log L].
\end{equation}
These arguments are rather standard so  we omit further details.

\textit{Establishing Assumption \ref{assump:fat1}.}
For a fixed deterministic radius $0<r<1$, choose an internal Euclidean
net $\cT_{\mathrm{des}}\subset\cS$, independently of the sensing draws,
with
\(
 |\cT_{\mathrm{des}}|\le\big(\frac{B_0n^p}{r}\big)^k\)
by \eqref{eq:s-entropy}. 
For now, impose scaling requirements 
\begin{align}
 m&\ge C_\delta\left[k\log\left(\frac{B_0n^p}{r}\right)+\log L\right], \nonumber\\
 n&\ge C_{\delta_0}\left[m+k\log\left(\frac{B_0n^p}{r}\right)+\log L\right],
 \label{eq:fat-dimensions}
\end{align}
where the constants are sufficiently large and may depend on the fixed
amplitude bounds and the displayed numerical tolerances. We will choose
$r$ and verify these requirements from the theorem's dimensions below.

For fixed $\bs\in\cT_{\mathrm{des}}$, look $\ell$, and unit $\bv\in\R^m$, we note that $\xi_j:=\bv^\top \ba_{\ell,j}\sim N(0,1)$ and let $\bm{\xi}=(\xi_1,\cdots,\xi_n)^\top\sim N(0,\bI_n)$, and then can write 
\[
 \bv^\top(\bB_\ell[\bs]-(\one^\top\bs)\bI_m)\bv
 =\sum_j s_j\{(\bv^\top\ba_{\ell,j})^2-1\}= \bm{\xi}^\top\bD_{\bs}\bm{\xi}-\tr(\bD_{\bs}).
\]
We now apply
Lemma~\ref{lem:quadratic} to $\bD_{\bs}$, whose Frobenius and operator
norms are at most $x_{\max}^2\sqrt n$ and $x_{\max}^2$, respectively.
Using a $1/4$-sphere net of $\mathbb{S}^{m-1}$ to control $\|\bB_\ell[\bs]-(\one^\top\bs)\bI_m\|_{\op}$ (e.g., \cite[Section~4]{vershynin2018high}), with scalar tail parameter $m\log9+t$
before the sphere union, gives
\begin{equation}
 \PP\!\left\{\|\bB_\ell[\bs]-(\one^\top\bs)\bI_m\|_{\op}>
 C\bigl(\sqrt{n(m+t)}+m+t\bigr)\right\}\le2e^{-t}.
\end{equation}
We omit some standard technical details here. 
Choose the local tail level
\(
 t=4k\log\big(\frac{B_0n^p}{r}\big)+\log L.
\)
The second condition in \eqref{eq:fat-dimensions} makes the threshold $O(\sqrt{n(m+k\log(\frac{B_0n^p}{r})+\log L)}+m+k\log\frac{B_0n^p}{r}+\log L)$
at most $(\delta_0/2)nx_{\min}^2$, hence at most
$\frac{\delta_0\tau(\bs)}{2}$. A union bound over all looks and net centers
has failure probability at most
\(
 2L|\cT_{\mathrm{des}}|e^{-t}
 \le2\big(\frac{B_0n^p}{r}\big)^{-3k}\le2(en)^{-3}.\)
Here $B_0\ge4$, $p,k\ge1$, and $r<1$ imply
$k\log(B_0n^p/r)\ge\log(en)$.

On the row-Gram event, for $\bs\in\cS$ and a net center
$\bt\in\cT_{\mathrm{des}}$ with $\|\bs-\bt\|_2\le r$,
\begin{align*}
 &\|[\boldsymbol{\Sigma}_\ell[\bs]-\tau(\bs)\bI_m]
       -[\boldsymbol{\Sigma}_\ell[\bt]-\tau(\bt)\bI_m]\|_{\op}\le(\|\bA_\ell\|_{\op}^2+\sqrt n)\|\bs-\bt\|_2
 \le Cnr.
\end{align*}
Also $|\tau(\bs)-\tau(\bt)|\le\sqrt n\,r$. Consequently,
\begin{align}
 \|\boldsymbol{\Sigma}_\ell[\bs]-\tau(\bs)\bI_m\|_{\op}
 &\le\frac{\delta_0}{2}\tau(\bt)+Cnr\le\frac{\delta_0}{2}\tau(\bs)
       +\frac{\delta_0}{2}\sqrt n\,r+Cnr. \nonumber
\end{align}
Since $\tau(\bs)\ge x_{\min}^2n$, choosing $r\le c_{\mathrm g}$
with $c_{\mathrm g}>0$ sufficiently small makes this at most
$\delta_0\tau(\bs)$. Thus the covariance condition
\eqref{eq:fat-covariance-condition} holds uniformly on $\cS$.

\textit{Establishing Assumption \ref{assump:fat}.}
Recall $\bK_{\cA}$ from \eqref{eq:fat-K}. By the row-Gram upper bound
and Lemma~\ref{lem:Jodot2},
\[
 \|\bK_{\cA}\|_{\op}
 \le\frac1{Lm(m+1)}\sum_{\ell=1}^L
           \|\bA_\ell^\top\bA_\ell\|_{\op}^2
 \le\frac{Cn^2}{m^2}.
\]
Because $\|\bG\|_{\op}\le2n/m$ and $m\le n$, it follows that
$\|\bK_{\cA}-\bG\|_{\op}\le Cn^2/m^2$.
Apply Lemma~\ref{lem:single-look} to every nonzero ordinary difference
$\bh_0=\bt-\bt'$ with $\bt,\bt'\in\cT_{\mathrm{des}}$, and every look,
with relative tolerance $\delta/2$. Zero differences satisfy the
estimate identically. The   failure probability is at most
\(
 CL|\cT_{\mathrm{des}}|^2e^{-c\delta^2m}\le C(en)^{-3}\)
under the first condition in \eqref{eq:fat-dimensions}. More explicitly,
choose its constant so that
$c\delta^2m\ge5k\log(B_0n^p/r)+\log L$; the union is then bounded by
$C(B_0n^p/r)^{-3k}$. Dividing the single-look estimates by $m(m+1)$
and averaging gives
\begin{equation}\label{eq:fat-h-event}
 |\langle\bh_0,(\bK_{\cA}-\bG)\bh_0\rangle|
 \le\frac\delta2\|\bh_0\|_{\bG}^2,
 \qquad\bh_0=\bt-\bt',\quad\bt,\bt'\in\cT_{\mathrm{des}}.
\end{equation}

For arbitrary $\bh=\bs-\bs'$ with $\bs,\bs'\in\cS$, choose net
representatives $\bt,\bt'$ and put $\bh_0=\bt-\bt'$. Then
$\|\bh-\bh_0\|_2\le2r$ and
$\|\bh\|_2,\|\bh_0\|_2\le x_{\max}^2\sqrt n$. Therefore
\begin{align*}
 &|\langle\bh,(\bK_{\cA}-\bG)\bh\rangle
       -\langle\bh_0,(\bK_{\cA}-\bG)\bh_0\rangle|\le\|\bK_{\cA}-\bG\|_{\op}\|\bh-\bh_0\|_2
                         (\|\bh\|_2+\|\bh_0\|_2)
 \le\frac{Cn^{5/2}r}{m^2},\\
 &\bigl|\|\bh_0\|_{\bG}^2-\|\bh\|_{\bG}^2\bigr|
 \le\|\bG\|_{\op}\|\bh-\bh_0\|_2
                         (\|\bh\|_2+\|\bh_0\|_2)
 \le\frac{Cn^{3/2}r}{m}
 \le\frac{Cn^{5/2}r}{m^2}.
\end{align*}
Combining these estimates with \eqref{eq:fat-h-event} yields
\[
 |\langle\bh,(\bK_{\cA}-\bG)\bh\rangle|
 \le\frac\delta2\|\bh\|_{\bG}^2+\frac{Cn^{5/2}r}{m^2}.
\]
We now choose the deterministic design-net radius
\(
 r=\frac{c_{\mathrm g}}{\sqrt n\,L},~ 0<c_{\mathrm g}\le\frac12.\) 
Fix $c_{\mathrm g}$ small enough for the covariance extension and so
that the additive error is at most
\(
 \frac{Cc_{\mathrm g}n^2}{m^2L}
 \le\frac{n^2}{m^2L}=\varepsilon_{\mathrm{des}}^2.\) 
This proves \eqref{eq:fat-distance-condition} for all $\bs,\bs'\in\cS$.
In particular, this verification concerns all ordinary differences and
does not require a normalized-secant covering assumption.

After fixing $c_{\mathrm g}$, the design entropy satisfies
\begin{align*}
 k\log\left(\frac{B_0n^p}{r}\right)+\log L
 &=k\left[\log\left(\frac{B_0}{c_{\mathrm g}}\right)
      +\left(p+\frac12\right)\log n+\log L\right]+\log L\le C_*k\log(en),
\end{align*}
where $L\le n^\gamma$. The constant $C_*$ depends only on the fixed
amplitude bounds, $A_0,p,\gamma$, and the fixed numerical tolerances.
We choose the theorem's lower constant in $m\ge Ck\log(en)$ sufficiently
large that the first condition in \eqref{eq:fat-dimensions} holds and
the bracket there is at most $m$. Increase it if necessary so that
$3\log(en)+\log L\le m$. Then both the second condition in
\eqref{eq:fat-dimensions} and \eqref{eq:fat-gaussian-row-dimensions}
follow from $m\le cn$ when
\(
 c\le\min\{1,\,\frac{1}{2C_{\delta_0}},\,\frac{1}{2C_{\mathrm{rg}}}\}.
\) 
Thus all provisional requirements hold under the stated Gaussian
dimension range. 

\textit{Establishing Recovery Guarantees.} For each fixed $\bx^\star\in\cX$, we apply Theorem~\ref{thm:fat} on every
good design, and note that the overall failure probability is bounded by $C(en)^{-3}$. 
 Finally, we have 
\(
 \frac{\varepsilon_{\mathrm{des}}^2}{n}=\frac{n}{m^2L}
 \le\frac{(n+\sigma_z^2)^2k\log(en)}{m^2nL},
\)
since $n\le n+\sigma_z^2$ and $k\log(en)\ge1$.
The design term in \eqref{eq:fat-amplitude} is therefore absorbed into
its statistical term, after enlarging a constant depending only on
the permitted fixed parameters. This proves
\eqref{eq:fat-amplitude-gaussian} and completes the proof. 

\section{Technical Lemmas}
\begin{lemma}[Gaussian quadratic-form concentration]\label{lem:quadratic}
For $\boldsymbol{\xi}\sim N(0,\bI_N)$, deterministic symmetric $\bT\in\R^{N\times N}$,
and $v\ge1$,
\[
 \PP\{ |\boldsymbol{\xi}^\top \bT\boldsymbol{\xi}-\tr \bT|>
        C(\|\bT\|_{\Fr}\sqrt v+\|\bT\|_{\op}v)\}\le2e^{-v}.
\] 
\end{lemma}
\begin{proof}
This is the Gaussian specialization of Hanson--Wright
\citep[Theorem~6.2.1]{vershynin2018high}.
\end{proof}

\begin{proof}
See \citet[Corollary~4.2.13 and Exercise~4.4.3(b)]{vershynin2018high}
for the covering bound and the quadratic-form comparison.
\end{proof}
\begin{lemma}[Gaussian Poincar\'e]
For a standard Gaussian vector $\boldsymbol{\gamma}$ and a function with square-integrable
weak gradient,  
\begin{equation}\label{eq:poincare}
 \operatorname{Var}(f(\boldsymbol{\gamma}))\le\E\|\nabla f(\boldsymbol{\gamma})\|_2^2;
\end{equation}
\end{lemma}
\begin{proof}
See \citet[Corollary~2.27]{vanhandel}.    
\end{proof}

\begin{lemma}[Gaussian concentration]
For a standard Gaussian vector $\boldsymbol{\gamma}$, if $f$ is globally $K$-Lipschitz, then
\begin{equation}\label{eq:gaussian-concentration}
 \PP\{|f(\boldsymbol{\gamma})-\E f(\boldsymbol{\gamma})|>t\}
 \le2\exp\Big(-\frac{t^2}{2K^2}\Big),\qquad t\ge0.
\end{equation}
\end{lemma}
\begin{proof}
See \citet[Theorem~3.25]{vanhandel}.
\end{proof} 

\begin{lemma} \label{lem:chisquare}
    For $\boldsymbol{\xi}_\ell\overset{\mathrm{iid}}{\sim}N(0,\bI_d)$ and every $v\ge 1$, \[
 \frac1L\sum_{\ell=1}^L\|\boldsymbol{\xi}_\ell\|_2^2
 \le d+2\sqrt{\frac{dv}{L}}+\frac{2v}{L}
 \le C\left(d+\frac vL\right)
\]holds
with probability at least $1-2e^{-v}$.
\end{lemma}
\begin{proof}
   In light of \(
 \sum_{\ell=1}^L\|\boldsymbol{\xi}_\ell\|_2^2\sim\chi^2_{dL},\) the claim is a simple consequence of the concentration inequality for chi-square variables; see
\citet{laurent2000adaptive}.
\end{proof}

 \begin{lemma}
     \label{lem:Jodot2}
     For any $\bJ\in \mathbb{R}^{n\times n}$ we have \(\|\bJ^{\odot2}\|_{\op}\le\|\bJ\|_{\op}^2.\) 
 \end{lemma}
 \begin{proof}

For any real square matrix $\bJ\in\mathbb R^{n\times n}$ and any
$\bh\in\mathbb R^n$, writing $\bD_{\bh}=\operatorname{diag}(\bh)$, we have
\(
 \bJ^{\odot2}\bh
 =
 \operatorname{diagvec}\big(\bJ \bD_{\bh}\bJ^\top\big).
\)
To see this, the $i$-th diagonal entry on the right is
\(
 \big[\bJ \bD_{\bh}\bJ^\top\big]_{ii}
 =
 \sum_{j=1}^n J_{ij}h_jJ_{ij}
 =
 \sum_{j=1}^n J_{ij}^2h_j.\) 
Extracting the diagonal cannot increase the Frobenius norm, and
$\|\bA\bB\bC\|_{\Fr}\le
\|\bA\|_{\op}\|\bB\|_{\Fr}\|\bC\|_{\op}$.
Therefore,
\begin{align}
 \|\bJ^{\odot2}\bh\|_2
 &=
 \left\|
 \operatorname{diagvec}\big(\bJ \bD_{\bh}\bJ^\top\big)
 \right\|_2 \le
 \|\bJ \bD_{\bh}\bJ^\top\|_{\Fr} \le
 \|\bJ\|_{\op}^2\|\bD_{\bh}\|_{\Fr}=
 \|\bJ\|_{\op}^2\|\bh\|_2. \nonumber
\end{align}
Taking the supremum over $\|\bh\|_2=1$ yields
\(\|\bJ^{\odot2}\|_{\op}\le \|\bJ\|_{\op}^2.\)
 \end{proof}

 \begin{lemma}\label{lem:single-look}
Let $\bA\in\R^{m\times n}$ have independent standard Gaussian entries.
For every deterministic $\bh\ne0$, $0<\delta<1$, and $m\ge C\delta^{-2}$, 
 \begin{align*}
 &\PP\!\left\{\left|\|\bA\bD_{\bh}\bA^\top\|_{\Fr}^2
             -m(m+1)\|\bh\|_{\bG}^2\right|
             >\delta m(m+1)\|\bh\|_{\bG}^2\right\}\le C\exp(-c\delta^2m).
 \end{align*} 
\end{lemma}

\begin{proof}
We first compute a Gaussian moment: for $\bA\in\R^{m\times n}$ with independent standard Gaussian entries and
$\bh,\bv\in\R^n$, we have 
\begin{equation}\label{eq:moment}
 \E_{\bA}\tr\bigl[(\bA\bD_{\bh}\bA^\top)(\bA\bD_{\bv}\bA^\top)\bigr]
 =m(m+1)\langle \bh,\bv\rangle+m(\one^\top \bh)(\one^\top \bv).
\end{equation}
Here we give a brief derivation. For distinct row indices $i\ne j$, independence and centering give  
\[
 \E\left[\big(\sum_k h_kA_{ik}A_{jk}\big)\big(\sum_k v_kA_{ik}A_{jk}\big)\right]
 =\langle \bh,\bv\rangle.
\]
For a diagonal entry, $\E g^4=3$ and $\E g^2=1$ imply
\[
 \E\left[\big(\sum_k h_kA_{ik}^2\big)\big(\sum_k v_kA_{ik}^2\big)\right]
 =2\langle \bh,\bv\rangle+(\one^\top \bh)(\one^\top \bv).
\]
Summing the $m(m-1)$ off-diagonal and $m$ diagonal contributions proves
\eqref{eq:moment}. 

Taking $\bv=\bh$ in \eqref{eq:moment} gives
\begin{equation}
 \E\|\bA\bD_{\bh}\bA^\top\|_{\Fr}^2
 =m(m+1)\|\bh\|_{\bG}^2.
\end{equation}
Write $\bB[\bA]=\bA\bD_{\bh}\bA^\top$, $f(\bA)=\|\bB[\bA]\|_{\Fr}=\|\bA\bD_{\bh}\bA^\top\|_{\Fr}$.

 At $f(\bA)>0$, for any matrix direction $\bV$,
\[
 Df(\bA)[\bV]
 =\frac{\langle \bB[\bA],\bV\bD_{\bh}\bA^\top+\bA\bD_{\bh}\bV^\top\rangle_{\Fr}}{f(\bA)}
 =\frac{2\langle \bB[\bA]\bA\bD_{\bh},\bV\rangle_{\Fr}}{f(\bA)}.
\]
Therefore $\nabla_{\bA} f=2\bB[\bA]\bA\bD_{\bh}/f(\bA)$ and
$\|\nabla_{\bA} f\|_{\Fr}\le2\|\bA\bD_{\bh}\|_{\Fr}$.
At zeros, apply the calculation to $(f^2+\epsilon^2)^{1/2}$ and pass to the
limit in \eqref{eq:poincare}. Since $\E\|\bA\bD_{\bh}\|_{\Fr}^2=m\|\bh\|_2^2$, we have 
\begin{align}
 \operatorname{Var}(f)&\le4m\|\bh\|_2^2, \nonumber\\
 0\le\sqrt{m(m+1)}\|\bh\|_{\bG}-\E f(\bA)
 &=\frac{\operatorname{Var}(f)}{\sqrt{m(m+1)}\|\bh\|_{\bG}+\E f(\bA)}\le4\|\bh\|_2,
 \label{eq:single-variance}
\end{align}
where we use $m(m+1)\|\bh\|_{\bG}^2\ge m^2\|\bh\|_2^2$.

The function $\bA\mapsto\|\bA\bD_{\bh}\|_{\Fr}$ is $\|\bh\|_\infty$-Lipschitz, with mean at most $\sqrt m \|\bh\|_2$. Thus, by letting $ \mathcal K_{\bh}:=\{\bA:\|\bA\bD_{\bh}\|_{\Fr}\le2\sqrt m \|\bh\|_2\}$,   Gaussian concentration (see, e.g., Equation (\ref{eq:gaussian-concentration})) then gives 
\[ 
 \PP(\bA\in \mathcal K_{\bh}^c)
 \le\exp\left(-\frac{m\|\bh\|_2^2}{2\|\bh\|_\infty^2}\right)\le e^{-m/2}.
\]
For $\bA,\bA'\in\mathcal K_{\bh}$, we have 
\(\bA\bD_{\bh}\bA^\top-\bA'\bD_{\bh}\bA'^\top=(\bA-\bA')\bD_{\bh}\bA^\top+\bA'\bD_{\bh}(\bA-\bA')^\top,\) 
and therefore 
\begin{align*}
 |f(\bA)-f(\bA')|&\le\|\bA\bD_{\bh}\bA^\top-\bA'\bD_{\bh}\bA'^\top\|_{\Fr}
 \\&\le(\|\bA\bD_{\bh}\|_{\Fr}+\|\bA'\bD_{\bh}\|_{\Fr})\|\bA-\bA'\|_{\Fr}\\
 &\le 4\sqrt m \|\bh\|_2\|\bA-\bA'\|_{\Fr}:=K_{\bh}\|\bA-\bA'\|_{\Fr}.
\end{align*}

To apply Gaussian concentration, we extend the restriction of $f$ to
$\mathcal K_{\bh}$ to a globally $K_{\bh}$-Lipschitz function. Define
\[
 \widetilde f(\bA)
 :=
 \inf_{\bA'\in\mathcal K_{\bh}}
 \left\{f(\bA')+K_{\bh}\|\bA-\bA'\|_{\Fr}\right\},
 \qquad \bA\in\mathbb R^{m\times n}.
\]
Since $f\ge0$, $f(0)=0$, and $0\in\mathcal K_{\bh}$, choosing
$\bA'=0$ gives
\(0\le \widetilde f(\bA)
 \le K_{\bh}\|\bA\|_{\Fr}<\infty.\) To verify the global Lipschitz property, let $\bA_1,\bA_2$ be
arbitrary matrices in $\mathbb R^{m\times n}$. For every
$\bA'\in\mathcal K_{\bh}$, the triangle inequality gives
 \begin{align}
 f(\bA')+K_{\bh}\|\bA_1-\bA'\|_{\Fr}
 \le f(\bA')+K_{\bh}\|\bA_2-\bA'\|_{\Fr}+K_{\bh}\|\bA_1-\bA_2\|_{\Fr}.
 \end{align} 
Taking the infimum over $\bA'\in\mathcal K_{\bh}$ on both sides,
and noting that the last term is independent of $\bA'$, yields
\(
 \widetilde f(\bA_1)
 \le \widetilde f(\bA_2)
      +K_{\bh}\|\bA_1-\bA_2\|_{\Fr}.\)
Interchanging $\bA_1$ and $\bA_2$, we obtain
\(
 |\widetilde f(\bA_1)-\widetilde f(\bA_2)|
 \le K_{\bh}\|\bA_1-\bA_2\|_{\Fr}.\) 
We next check that $\widetilde f(\bA)=f(\bA)$ if $\bA\in\mathcal K_{\bh}$.
Fix $\bA\in\mathcal K_{\bh}$. The admissible choice
$\bA'=\bA$ gives $\widetilde f(\bA)\le f(\bA)$.
Conversely, the preceding Lipschitz bound for $f$ on
$\mathcal K_{\bh}$ implies
\[
 f(\bA')+K_{\bh}\|\bA-\bA'\|_{\Fr}
 \ge f(\bA),
 \qquad \bA'\in\mathcal K_{\bh}.
\]
Taking the infimum over $\bA'\in\mathcal K_{\bh}$ gives
$\widetilde f(\bA)\ge f(\bA)$. Hence
$\widetilde f(\bA)=f(\bA)$ for every $\bA\in\mathcal K_{\bh}$.

Chebyshev and \eqref{eq:single-variance} give \[\PP\{|f(\bA)-\E f(\bA)|>8\sqrt m \|\bh\|_2\}\le \frac{{\rm Var}(f(\bA))}{64m\|\bh\|_2^2}\le \frac{1}{16}.\] 
Gaussian concentration (see, e.g., Equation (\ref{eq:gaussian-concentration})) gives 
\[\PP\{|\widetilde f(\bA)-\E\widetilde f(\bA)|>16\sqrt m \|\bh\|_2\}\le2e^{-8}.\] 
For $m\ge2$, these two good events and $\mathcal K_{\bh}$ have positive-probability
intersection, since $1/16+2e^{-8}+e^{-m/2}<1$.

Since this intersection has positive probability, it is nonempty.
Choose a matrix $\bA_0$ in the intersection. Then 
\begin{align*}
 f(\bA_0)=\widetilde f(\bA_0), \qquad 
 |f(\bA_0)-\E f(\bA)|
 \le 8\sqrt m\,\|\bh\|_2, \qquad 
 |\widetilde f(\bA_0)-\E\widetilde f(\bA)|
 \le 16\sqrt m\,\|\bh\|_2. 
\end{align*}
Thus the two expectations are close to the same value
$f(\bA_0)=\widetilde f(\bA_0)$, and the triangle inequality gives
\begin{align}
 |\E\widetilde f(\bA)-\E f(\bA)|
 &\le
 |\E\widetilde f(\bA)-\widetilde f(\bA_0)|
 +|f(\bA_0)-\E f(\bA)|\le24\sqrt m\,\|\bh\|_2. \nonumber
\end{align}
Combining this bound with \eqref{eq:single-variance}, we obtain
\begin{align}
 \Big|
 \E\widetilde f(\bA)
 -\sqrt{m(m+1)}\|\bh\|_{\bG}
 \Big|
 &\le
 |\E\widetilde f(\bA)-\E f(\bA)|+
 \Big|
 \E f(\bA)-\sqrt{m(m+1)}\|\bh\|_{\bG}
 \Big|\nonumber\\
 &\le24\sqrt m\,\|\bh\|_2+4\|\bh\|_2 \le28\sqrt m\,\|\bh\|_2. \nonumber
\end{align}
When $m\ge C\delta^{-2}$, the last bound is at most
$\delta\sqrt{m(m+1)}\|\bh\|_{\bG}/8$. Concentrate $\widetilde f$ at threshold $\delta\sqrt{m(m+1)}\|\bh\|_{\bG}/8$ and add
$\PP(\mathcal K_{\bh}^c)$. It follows that
\begin{align*}
 &\PP\bigg\{|f-\sqrt{m(m+1)}\|\bh\|_{\bG}|
       >\frac{\delta\sqrt{m(m+1)}}4\|\bh\|_{\bG}\bigg\}\le e^{-m/2}+2\exp\bigg(-c\frac{\delta^2m(m+1)\|\bh\|_{\bG}^2}{m\|\bh\|_2^2}\bigg)
 \le Ce^{-c\delta^2m}.
\end{align*}
On the complementary event,
 \begin{align}
 |f^2-m(m+1)\|\bh\|_{\bG}^2|
 \le(\delta/2+\delta^2/16)m(m+1)\|\bh\|_{\bG}^2\le\delta m(m+1)\|\bh\|_{\bG}^2.
 \end{align}
 The proof is complete. 
\end{proof}
\begin{lemma}
\label{lem:squared-gram-fourth-moment}
Let $\bA_\ell\in\mathbb R^{m\times n}$ have iid entries distributed as a
real random variable $\xi$ satisfying
\(
 \E\xi=0,~ \E\xi^2=1,~ \E\xi^4=\zeta<\infty.\)
Write $\bA_\ell=[\ba_{\ell1},\ldots,\ba_{\ell n}]$, and define
\[
 \bG_\zeta
 :=\frac{m+\zeta-2}{m+1}\bI_n
   +\frac{\one\one^\top}{m+1},
 \qquad
 \bG_\zeta^{-1}
 =
 \frac{m+1}{m+\zeta-2}
 \left(
 \bI_n-\frac{\one\one^\top}{m+n+\zeta-2}
 \right).
\]
Then we have
\[
 \E(\bA_\ell^\top\bA_\ell)^{\odot2}
 =m\one\one^\top+m(m+\zeta-2)\bI_n
 =m(m+1)\bG_\zeta.
\]
Specifically, $\bG=\bG_3$ satisfies 
\[
 \bG^{-1}
 =\bI_n-\frac{\one\one^\top}{m+n+1},
 \qquad
 \bG_\zeta-\bG=\frac{\zeta-3}{m+1}\bI_n,
 \qquad
 \|\bG_\zeta-\bG\|_{\op}=\frac{|\zeta-3|}{m+1}.
\]
For every $\bh\in\mathbb R^n$, with
$\bD_{\bh}:=\operatorname{diag}(\bh)$, we have 
\[
 \frac{\E\|\bA_\ell\bD_{\bh}\bA_\ell^\top\|_{\Fr}^2}{m(m+1)}
 =\|\bh\|_{\bG}^2+\frac{\zeta-3}{m+1}\|\bh\|_2^2.
\]
In particular,
\[
 \bigg|
 \frac{\E\|\bA_\ell\bD_{\bh}\bA_\ell^\top\|_{\Fr}^2}{m(m+1)}
 -\|\bh\|_{\bG}^2
 \bigg|
 \le
 \frac{|\zeta-3|}{m+1}\|\bh\|_{\bG}^2.
\]
\end{lemma}

\begin{proof}
Fix $\ell$, and write $a_{ri}=[\bA_\ell]_{ri}$.
For distinct columns $i\ne j$, expanding the square gives
\begin{align*}
 \E\langle\ba_{\ell i},\ba_{\ell j}\rangle^2
 &=
 \sum_{r=1}^m \E(a_{ri}^2a_{rj}^2)
 +
 \sum_{\substack{r,q=1\\r\ne q}}^m
 \E(a_{ri}a_{rj}a_{qi}a_{qj}) =m.
\end{align*}
Indeed, independence and unit variance give
$\E(a_{ri}^2a_{rj}^2)=1$, while independence and zero mean make every
term in the second sum vanish.

For a single column, independence between different rows gives
\begin{align*}
 \E\|\ba_{\ell i}\|_2^4
 &=
 \E\left(\sum_{r=1}^m a_{ri}^2\right)^2=
 \sum_{r=1}^m \E a_{ri}^4
 +
 \sum_{\substack{r,q=1\\r\ne q}}^m
 \E(a_{ri}^2a_{qi}^2)=m\zeta+m(m-1)
 =m(m+\zeta-1).
\end{align*}
Since
\(
 [(\bA_\ell^\top\bA_\ell)^{\odot2}]_{ij}
 =\langle\ba_{\ell i},\ba_{\ell j}\rangle^2,\)
the expected squared Gram matrix has off-diagonal entries $m$ and
diagonal entries $m(m+\zeta-1)$. Therefore, we have
\(
 \E(\bA_\ell^\top\bA_\ell)^{\odot2}
 =m\one\one^\top+m(m+\zeta-2)\bI_n
 =m(m+1)\bG_\zeta.\)

The identity $(\one\one^\top)^2=n\one\one^\top$ implies
\(
 \big(\bI_n+\frac{\one\one^\top}{m+1}\big)
 \big(\bI_n-\frac{\one\one^\top}{m+n+1}\big)
 =\bI_n,
\)
which proves the formula for $\bG^{-1}$. The definitions also give
\(\bG_\zeta-\bG=\frac{\zeta-3}{m+1}\bI_n,\)
and hence
\(\|\bG_\zeta-\bG\|_{\op}=\frac{|\zeta-3|}{m+1}.\)

Finally, $\bA_\ell\bD_{\bh}\bA_\ell^\top$ is symmetric. Expanding the
trace of its square yields
\begin{align*}
 \|\bA_\ell\bD_{\bh}\bA_\ell^\top\|_{\Fr}^2
 &=
 \sum_{i,j=1}^n
 h_i h_j\langle\ba_{\ell i},\ba_{\ell j}\rangle^2=
 \bh^\top(\bA_\ell^\top\bA_\ell)^{\odot2}\bh.
\end{align*}
Taking expectations and using the matrix identity above gives
\begin{align*}
 \frac{\E\|\bA_\ell\bD_{\bh}\bA_\ell^\top\|_{\Fr}^2}{m(m+1)}
 =
 \bh^\top\bG_\zeta\bh =
 \|\bh\|_{\bG}^2+\frac{\zeta-3}{m+1}\|\bh\|_2^2.
\end{align*}
Since $\bG\succeq\bI_n$, we have $\|\bh\|_2^2\le\|\bh\|_{\bG}^2$,
and the final inequality follows.
\end{proof}
\end{document}